\documentclass[%
 reprint,
 amsmath,amssymb,
 aps,
]{revtex4-2}

\usepackage{graphicx}%
\usepackage{dcolumn}%
\usepackage{bm}%
\usepackage{xcolor}
\usepackage{hyperref}%
\usepackage{booktabs}
\usepackage{subcaption}
\usepackage{braket}

\begin{document}

\preprint{APS/123-QED}

\title{LISA time-frequency response for extreme-mass ratio inspirals}

\author{Saptarshi Ghosh$^{1,2}$}%
 \email{saptarshi.ghosh@apc.in2p3.fr}
\author{Ga\"{e}l Servignat$^1$}
\author{Quentin Baghi$^1$}%
\author{Alvin J. K. Chua$^{2,3}$}
\affiliation{
$^{1}$Universit\'e Paris Cit\'e, CNRS, Astroparticule et Cosmologie, F-75013 Paris, France
}%
\affiliation{$^{2}$Department of Physics, National University of Singapore, 21 Lower Kent Ridge Rd, Singapore 119077}
\affiliation{$^{3}$Department of Mathematics, National University of Singapore, Singapore 119076}

\date{\today}%

\begin{abstract}
Extreme-mass-ratio inspirals (EMRIs), the capture orbits of stellar-mass compact objects by massive black holes in galactic nuclei, are some of the most intriguing sources for space-based gravitational-wave detectors like LISA. Their astrophysical characteristics could be measured with unmatched precision, providing a powerful probe of galactic environments and enabling strong tests of general relativity. However, due to the complexity of the signal and the large parameter space, their detection and characterisation present a major challenge for astrophysicists. In particular, the computational expense of producing realistic EMRI waveforms with multiple harmonic modes is a major roadblock for Bayesian parameter estimation. To accelerate the likelihood by leveraging the sparsity of EMRI signals in the time-frequency plane, we develop a combined time-frequency representation of both the EMRI waveform and the LISA time-delay interferometry (TDI) response, and implement it in the open-source Python package \texttt{tfwaves}. It approximates the fiducial short-time Fourier transform (STFT) of a time-domain model by using only the amplitude and phase trajectories of the waveform, evaluating the STFT of each harmonic analytically, and applying the response only to the time-frequency pixels occupied by the retained harmonics. We apply this formalism to the eight EMRI sources of the Mojito Light simulated dataset, and demonstrate its accuracy by showing that Bayesian inference recovers the intrinsic parameters and sky positions of all eight sources, with the residual model error appearing mainly in the luminosity distance.
The overall computational cost of our approximation grows linearly with the number of retained harmonics and analysis windows, plus a small fixed overhead from obtaining the EMRI waveform trajectories. One template typically costs a fraction of a second on a single CPU core.

\end{abstract}

\maketitle

\section{\label{sec:intro}Introduction}
The observation of gravitational waves (GWs) by ground-based detectors has been providing new perspectives on the Universe \cite{PhysRevX.9.031040, Abbott_2020}. The next phase of gravitational-wave (GW) astronomy in the millihertz (mHz) band will be made possible by the Laser Interferometer Space Antenna (LISA) \cite{AmaroSeoane2017, AmaroSeoane2023}, which is scheduled for launch in the mid-2030s. Massive black hole binaries (MBHBs), stellar-origin black hole binaries (SOBHBs), and galactic white dwarfs (WDs) are some of the sources that populate this region of the spectrum.

Another key source class for LISA is extreme-mass-ratio inspirals (EMRIs) \cite{babak_science_2017, amaro-seoane_relativistic_2018}, which consist of a stellar compact object (CO) with a mass $m \sim 1-100 M_\odot$, such as a black hole, neutron star, or WD, that is captured by and spirals very slowly into a massive black hole (MBH) with a mass $M\sim 10^{4}-10^{7} M_\odot$ at the center of a galactic nucleus \cite{amaro-seoane_relativistic_2018, PhysRevD.103.103018}. The gravitational radiation emitted by these systems carries away energy and angular momentum over the course of millions of years, which leads to the orbits inevitably shrinking and circularizing, ultimately bringing them into the observational band of LISA for the final few years prior to the plunge \cite{PhysRevD.66.044002} with realistic signal-to-noise ratios (SNR) $\sim 20-100$. The compact object traces the space-time geometry with remarkable accuracy \cite{k15y-nq5f, PhysRevD.69.082005}, as it completes tens to hundreds of thousands of cycles through the extremely curved space-time of the MBH vicinity. Every cycle immediately imprints relativistic effects on the GW signal, including Lense-Thirring precession of the orbital plane and higher-order mode excitations. By deciphering these imprints, EMRIs offer a rare opportunity to test General Relativity in the strong-field regime \cite{Ryan:1997hg, PhysRevD.75.042003, Sopuerta:2009iy, Vigeland:2011ji, gair_testing_2013, Chua:2018yng, Barausse:2020rsu, Maselli:2020zgv, Piovano:2020ooe, Burke:2020vvk, Maselli:2021men, LISA:2022kgy, Barsanti:2022ana, Barsanti:2022vvl, Zi:2022hcc, Spiers:2023cva, DellaRocca:2024pnm, Speri:2024qak, Zou:2025fsg, Zi:2025lio}, investigate the population and evolution of massive black holes~\cite{Gair:2008bx, Gair:2010yu, Katz_2019, Chapman-Bird:2022tvu, Fan:2024nnp, Singh:2026sad}, comprehend the stellar dynamics and the astrophysical environments of galactic nuclei~\cite{Gair:2004iv, hopman_effect_2006, Yunes:2011ws, Kocsis:2011dr, Barausse:2014tra, Barack:2018yly, Speri:2022upm, Kejriwal:2023djc, Khalvati:2024tzz, Duque:2024mfw, Vicente:2025gsg}, and probe cosmology~\cite{Laghi:2021pqk, Liu:2025sgz}.

The very specifications that make EMRIs such potent astrophysical research tools also render their data analysis an overwhelming computational effort. The duration of a typical EMRI can be months to years, with a frequency range from about  $\sim 10^ {- 4}- 10^ {- 1} $ Hz. An observation of that duration provides a time series of $\sim 10^{7}\text{--}10^{8}$ points when sampled at the few-second cadence typical of LISA TDI data outputs. Furthermore, the orbit is generally eccentric and inclined, so the radiation is spread over a comb of harmonics of the fundamental orbital frequencies; the signal is long,
and the inspiral chirps faster as it approaches the plunge.
The EMRI parameter space has 14-17 dimensions, and a typical Bayesian inference will require millions of likelihood evaluations, in addition to the search that must first detect the signal. A fully coherent matched-filter search of a year-long inspiral would require $\sim10^{40}$ templates and is out of computational reach~\cite{Gair:2004iv}; semi-coherent searches, which combine shorter coherent segments at some cost in sensitivity, are far cheaper, and a semi-coherent time-frequency search for the dominant harmonic analyses one year of data in about one hour on a single GPU~\cite{Speri:2025ucn}.

The core idea that drives the current work is that EMRI signals, although they extend over every sample of a long time series, are sparse in the time-frequency (TF) plane, where their power is concentrated along narrow harmonic tracks \cite{Speri:2025ucn, Tenorio2025, Cornish:2020odn, Gair:2007bz, Gair:2008ec, Gair:2006nj, Wen:2006vi}. As a result, such representations are a natural setting for these kinds of signals. There is
a great opportunity for computational acceleration,
made possible by this sparsity. The noise-weighted inner
product, which underlies the likelihood calculation, can
be formulated as a double summation across all time and
frequency bins. The approximation of this summation is
feasible for a sparse signal by summing only over the pixels of the signal that have a
substantial amount of power
of the total TF plane that the signal occupies.

All of the thousands of harmonic modes in an EMRI do not contribute equally to SNR and do not contain the same scientific information. Only a subset of modes contributes significantly to the waveform amplitude and phase, while higher-order modes contribute at progressively smaller amplitudes. It turns out that the orbital parameters (chiefly the eccentricity and the semi-latus rectum) and harmonic indices $(\ell, m, n)$ have a major influence on the amplitude of the modes. This observation suggests an approximation where only the most significant modes are included in the analysis. Our framework evaluates the response only at the time-frequency bins where the signal carries significant power, so its cost grows with the number of harmonics included. We therefore restrict the analysis to the harmonics that matter, and keep the accuracy of this truncation under control by computing the relative contribution of each harmonic to the total signal-to-noise ratio, which has been described in Section \ref{subsec:sparse-mode-truncation} of this paper.

To this end, we leverage Fresnel-integral expressions to represent the LISA response in the time-frequency domain using an analytical approximation of its STFT with a rectangular window; we implement a full sparse time-frequency framework where TF strain can be constructed either from the time domain, or from the frequency domain as described in a companion paper {\cite{Servignat2026}}. Fresnel integrals also appear in two other treatments of long-duration signals. Bandopadhyay, Chapman-Bird and Vecchio~\cite{Bandopadhyay2025} write the signal in each time segment of a semi-coherent search for stellar-origin black hole binaries in LISA as a Fresnel kernel, with the TDI response entering through frequency-domain transfer functions that are held fixed within each segment~\cite{Marsat2018}. Tenorio et al.~\cite{Tenorio2025} express the short Fourier transform of a linearly chirping signal through Fresnel integrals to compute fast inner products for long-duration compact-binary signals, with binary neutron stars in third-generation ground-based detectors and massive black hole binaries in LISA as targets. In recent work using the Wilson--Daubechies--Meyer (WDM) time-frequency representation, Cornish~\cite{cornish2026timefrequencyanalysislisafast} builds sparse LISA templates for galactic binaries, massive black hole binaries and EMRIs and, in the ``TDI Tapestry'' construction, applies the TDI response locally in the time-frequency plane, while Kinowski and Moore~\cite{Kinowski2026, Moore2026} compute the response of the six one-way links directly from the WDM coefficients of the waveform, with a proof-of-concept second-generation TDI. More broadly, the WDM transform has attracted growing attention in gravitational-wave data analysis~\cite{Vajpeyi2026,Pearson2026,Cornish2026a,Johnson2026a, Johnson2026b}.

Our formalism was developed independently of these works; it derives Fresnel-type expressions for the many harmonics of an EMRI and combines them with a time-dependent LISA response and an approximate TDI evaluated pixel by pixel.
Three major achievements are integrated into our framework.
First, the STFT of each harmonic is computed analytically from its instantaneous amplitude, frequency, and chirp rate evaluated in each time window. Without ever building the complete time-domain waveform or its dense STFT representation, this expression, which is derived from a quadratic phase approximation, enables immediate computation of the complex STFT value at any specified time-frequency pixel within each rectangular time window.
Second, we adopt a sparse approach to develop a TDI response. The time-frequency grid is used to precompute the time-varying LISA response, taking into account slowly varying antenna patterns and the delay of the geometric sky position, which has been linearized over each analysis window.
Third, we compute a likelihood in the time-frequency domain. We calculate the noise-weighted inner product utilizing only the pixels where signal power is concentrated by combining the sparse model values with data and power spectral density values obtained at the same active pixels.

The paper is organized as follows. We briefly describe the Mojito Light~\cite{babak_lisa_2026} dataset from the LISA Data Challenges in Section~\ref{sec:mojito-data}. Then, in Section \ref{sec:EMRI-waveform-model}, we briefly explain the mathematics involved in creating an EMRI waveform in the detector frame. Section~\ref{sec:tf} derives the time-domain
STFT approximation for a multi-harmonic waveform and states its approximation
budget. Section~\ref{sec:tdi} applies it to the LISA single-link response and
the approximate TDI construction.
Section~\ref{sec:bayesianstudy} validates the model using Mojito Light EMRI
data and presents injection recovery, Bayesian parameter estimation, and computational cost numbers. We finally conclude in Section~\ref{sec:conclusion}.

\section{\label{sec:mojito-data}The Mojito Light EMRI dataset}

We develop and test the method on Mojito Light~\cite{babak_lisa_2026}, the first official common mock dataset of CNES' Distributed Data Processing Center, which provides simulated LISA data on which analysis methods, including the global fit, are developed and tested ahead of the mission. All data is provided in bricks, typically one per source, so that constructing data to analyse is simply done by performing linear combinations of the desired bricks. It contains eight EMRIs, simulated with the full harmonic content of the \texttt{FEW} waveforms~\cite{Chapman_Bird_2025, PhysRevD.104.064047, Chua_2021, speri_fast_2024} and a separate instrument chain, and provided as noiseless second-generation TDI streams in the $X, Y, Z$ and quasi-orthogonal $A, E, T$ combinations, which span $730.5$~days at a cadence $\Delta t = 2.5$~s (yielding a Nyquist frequency of $200$~mHz). A separate noise brick provides the noise covariance of $A$, $E$, and $T$ used in the inner product (Sec.~\ref{subsec:Bayes}).

The sources (Table~\ref{tab:cat_params}) were selected from the M1 population model of Ref.~\cite{babak_science_2017} and adjusted by hand to cover the intrinsic parameter space widely. The set of sources includes: MBH masses from $3.92\times10^{5}$ to $10^{7}\,M_\odot$, mass ratios from $10^{-6}$ to $1.5\times10^{-4}$, six rapidly ($a\geq0.95$) and two moderately spinning MBHs. They all have equatorial orbits with eccentricities from $0.015$ to $0.76$, and two of them are retrograde. Six sources plunge within the data, and two do not, and their SNRs range from about $33$ to $82$ (Table~\ref{tab:emri_validation}). Although it does not reproduce astrophysical rates, the set is therefore a demanding test of the representation as it requires from $2$ to $15$ retained harmonics (Fig.~\ref{fig:mode_selection}) and, for the plunging sources, reaches the fast-chirping end of the inspiral, where the model is least accurate. We introduce it here because its sources illustrate the method in the following sections.

\section{EMRI Waveform Model}
\label{sec:EMRI-waveform-model}
In the source frame, an EMRI waveform for an adiabatic Kerr eccentric model can be written as ~\cite{Drasco_2006}:
\begin{equation}
    \label{EMRI_starin}
    h(t) = \frac{\mu}{d_{L}}\sum_{\ell mn} A_{\ell m n}(t)_{-2}Y_{\ell m}(\theta, \phi)  e^{-i \Phi_{m n}(t)}.
\end{equation}
In the above equation, $t$ is the arrival time of GW at the solar system barycenter (SSB) frame, $\mu=\frac{m_1m_2}{m_1+m_2}$ is the reduced mass of the binary~\cite{Chapman_Bird_2025}, $d_{L}$ stands for the luminosity distance, and $A_{\ell m n}$ are the complex amplitudes connected to the Teukolsky mode amplitudes $Z^{\infty}_{\ell mn}$. The complex amplitudes can be expressed as $A_{\ell mn} = -2 Z^{\infty}_{\ell mn} / \omega_{mn}^2$, where $\omega_{mn}$ is the frequency of the modes and $Z^{\infty}_{\ell mn}$ can be obtained by solving the Teukolsky equation~\cite{Hughes_2021}. $Y_{\ell m}(\theta, \phi)$ \cite{Teukolsky:1973ha} refers to the standard -2 spin-weighted spherical harmonics. Negative-$m$ harmonics are obtained from the Kerr symmetry relation
$A_{\ell,-m,-n} = (-1)^{\ell} A^{*}_{\ell m n}$. The phase evolves as follows for an individual mode appearing in Eq.~\ref{EMRI_starin}:
\begin{equation}
    \label{EMRI_phase}
    \Phi_{m n}(t) = m \Phi_\phi(t) + n \Phi_r(t),
\end{equation}
with the azimuthal and radial phases being symbolized by $\Phi_\phi$, and $ \Phi_r$. As we focus on equatorial inspirals only, we ignore the polar phase $\Phi_{\theta}$ by setting the associated index $k$ to zero~\cite{Chapman_Bird_2025}. In this work, we use the adiabatic, flux-driven model of eccentric equatorial inspirals ($\texttt{KerrEccEqFlux}$) into a Kerr black hole implemented in the $\texttt{FEW}$ software~\cite{Chapman_Bird_2025, PhysRevD.104.064047, Chua_2021, speri_fast_2024}.

The conversion from the source frame to the SSB frame can be done using the polarization angle, which is the rotation angle between the source polarization basis vectors and the SSB polarization basis vectors when looking down the line of sight. Because the source frame has its $z$-axis along the MBH spin, $\psi$ depends on the spin direction and on the sky position of the source:
\begin{equation}
    \label{pol_ang}
    \psi = \frac{\cos \theta_S \sin \theta_K \cos \left(\phi_S-\phi_K\right)-\sin \theta_S \cos \theta_K}{\sin \theta_K \sin \left(\phi_S-\phi_K\right)}
\end{equation}
where $\theta_S$ and $\phi_S$ correspond to the polar and azimuthal sky location angles, and the azimuthal and polar angles that describe the direction of the spin-angular momentum vector of MBH are denoted by $\theta_K$ and $\phi_K$.

The source-frame waveform $h$ and the SSB frame waveform $h_{SSB}$ have a straightforward linear relationship via polarization angle:
\begin{equation}
    \label{eq:h_ssb}
    h_{\mathrm{SSB}}(t) = e^{-2i\psi} h(t)
\end{equation}
The conventions of the waveform generator determine the accurate computation of $\psi$, which needs to be done carefully.
\section{\label{sec:tf}Time-frequency strain derivation from time-domain}

\subsection{Analytical Time-frequency waveform in SSB frame}
\label{subsec:Analyt_model}
First, we consider that we observe a  GW signal $h(t)$ in the form of amplitude and phase in the time domain,
\begin{equation}
    \label{eq:amp-phase}
    h_{\ell mn}(t) = \mathcal{A}_{\ell mn}(t) e^{-i \Phi_{mn}(t)}.
\end{equation}
Here $\mathcal{A}_{\ell mn}$ is the complete complex amplitude of the harmonic, including the spherical harmonics. The short-time Fourier transform (STFT), which depends on time $\tau$ and frequency $f$, is the time-frequency representation of the signal we adopt and can be written as follows:
\begin{equation}
    \label{eq:stft}
    \mathcal{H}_{\ell mn}(\tau, f) \triangleq  \int_{-\infty}^{+\infty} w(t-\tau) h_{\ell mn}(t) e^{-2 i \pi f t} \mathrm{d}t,
\end{equation}
where $w(t-\tau)$ is  a rectangular window centered on some time $\tau$ with a width $T$,
\begin{equation}
\label{eq:window}
    w(t)=
    \begin{cases}
        1/T, & t\in[-T/2,T/2], \\
        0, & \text{otherwise},
    \end{cases}
\end{equation}
The rectangular window is chosen, as it makes every integral
below reducible to Fresnel functions in closed form.

If we concentrate on a data segment of length $T$ centered around time $\tau$, we write the Taylor expansion of the phase and amplitude around that time, given that, in general, the amplitude and the instantaneous frequency vary slowly on the scale of the window duration $T$:
\begin{equation}
    \label{eq:Taylor_phase}
    \Phi_{mn}(t) \approx \Phi_{mn}(\tau) + 2 \pi f_{mn}(\tau)(t-\tau) + \pi \dot{f}_{mn}(\tau)(t-\tau)^2
\end{equation}
\begin{equation}
    \label{eq:Taylor_amp}
    \mathcal{A}_{\ell mn}(t) \approx \mathcal{A}_{\ell m n}(\tau) + \mathcal{\dot{A}}_{\ell m n}(\tau)(t-\tau) + \frac{1}{2}\mathcal{\ddot{A}}_{\ell m n}(\tau)(t-\tau)^2
\end{equation}
We can assume that $\mathcal{A}_{\ell mn}(t) \approx \mathcal{A}_{\ell mn}(\tau)$ since it can be regarded as constant during $\Delta T$. The instantaneous frequency, which serves as the frequency radiated at time t, can be defined as
\begin{equation}
    \label{eq:inst-freq}
    f_{mn}(t) = \frac{1}{2\pi}\frac{d\Phi_{mn}}{dt}(t).
\end{equation}
We label the first derivative of the instantaneous frequency as $\dot{f}_{mn}$. It provides knowledge of the chirping rate, which can be measured by the time scale
\begin{equation}
    \label{eq:chirp-time-scale}
    \tilde{T}_f \triangleq \frac{1}{\sqrt{2\pi \dot f_{mn}}}.
\end{equation}
 Following a few standard transformations, the STFT yields
\begin{equation}
    \label{eq:STFT-signal}
    \mathcal{H}_{\ell mn}(\tau,f) \approx \mathcal{A}_{\ell mn}(\tau)\,e^{-i\Phi_{mn}(\tau)}\widehat K_0(\tau,f)\;
\end{equation}
where $\widehat K_0$ is involved with the \emph{time-domain windowed zeroth Fresnel moment} $J_0$ and can be written as
\begin{align}\label{eq:K0_J0_def}
    \widehat K_0 & \triangleq e^{-2i\pi f\tau}e^{\,i\pi\delta f^{2}/\dot{f}_{mn}}\,J_0 ,\nonumber \\
    J_0 & \triangleq \frac{1}{T}\int_{s_c-T/2}^{\,s_c+T/2} e^{-i\pi \dot{f}_{mn} u^{2}}\,d u .
\end{align}

In Eq. \eqref{eq:K0_J0_def} we introduced the frequency offset from the harmonic’s ridge as $\delta f = f + f_{mn}$ and the saddle-point time offset $s_c = \delta f/\dot{f}_{mn} $, which is basically
the instant inside the window where the instantaneous frequency of the harmonic passes through the analytical frequency $f$.
On the ridge ($\delta f = 0$) that instant is the window
centre and $J_0$ is large; as $|\delta f|$ grows, the interval
$[s_c-T/2,\,s_c+T/2]$ slides away from the stationary point, only
oscillatory tails remain, and $|J_0|$ falls off as $(\pi |\dot{f}_{mn}| |s_c|)^{-1}$. The
transition is smeared over the Fresnel scale $\Delta u \sim |\dot{f}_{mn}|^{-1/2}$. So, the
width of the ridge in frequency is
\begin{equation}
    \Delta f_{\rm ridge} \simeq \max\bigl(T^{-1},\ |\dot f_{mn}|\,T\bigr),
    \label{eq:ridge_width}
\end{equation}
which is also the Fourier resolution limit when the harmonic barely moves within a window
($|\dot f_{mn}| T^2 \ll 1$) and the band swept during the window when it moves a lot
($|\dot f_{mn}| T^2 \gg 1$).
Eq. ~\eqref{eq:ridge_width} establishes the window-duration trade-off for EMRIs and makes the sparse representation in Sec.~\ref{subsec:sparse-mode-truncation} legitimate because $\dot f_{mn}$ grows by orders of magnitude by the time it approaches plunge.

\subsection{Modulated and delayed harmonics}
\label{sec:mod_delay}
The single-link LISA response can be applied to each polarization with a slowly varying
modulation $F(t)$ and a slowly varying delay $d(t)$ as outlined in the foundation of Marsat \& Baker~\cite{Marsat2018}, in the combination
\begin{equation}
    y(t) = F(t)\,h\bigl(t + d(t)\bigr).
    \label{eq:mod_delay_form}
\end{equation}

Both can be linearized from their values at the edges of each window:
\begin{align}
    F(t) &\approx F_0 + F_1 t, \\
    d(t) &\approx d_0 + d_1 t,
\end{align}
where $F_0, F_1$ and $d_0, d_1$ are the coefficients of $F$ and $d$ respectively. For $|s|\le T/2$, where $s$ is the time measured from the window centre $\tau$,
\begin{equation}
    F(\tau+s) \approx \bar F + F_1\,s, \quad
    d(\tau+s) \approx \bar d + d_1\,s
    \label{eq:affine}
\end{equation}
where $\bar{F} = F(\tau) = F_0 + F_1\tau$, $\bar d = d(\tau) = d_0 + d_1 \tau$ and the right-hand sides are the straight lines through the values of $F$ and $d$ at the two window edges $\tau\pm T/2$.

The delay has two separate consequences. First, the delayed epoch $\tau_d = \tau + \bar d$ is employed to sample the waveform,
and second, due to the delay with a non-zero slope, the observed frequency and chirp rate are rescaled by the Doppler factor $\beta = 1+d_1$
such that one second of receiver time corresponds to $\beta$ seconds of
waveform time, so $f_{mn}^{(d)} \to \beta f_{mn}^{(d)}$ and $\dot f_{mn}^{(d)} \to \beta^2\dot f_{mn}^{(d)}$ where $f_{mn}^{(d)}=f_{mn}(\tau_d)$ is the frequency evaluted at the delayed epoch. As an alternative to directly evaluating the waveform functions at $\tau_d$, the implementation introduces a delayed frequency offset and a delayed saddle-point time offset as $\delta f_d = f + \beta f_{mn}^{(d)}$ and $s_c^d = \delta f_d/\beta^2\dot{f}_{mn}^{(d)}$  respectively, and extends them in the delay by approximately $\tau$ while maintaining the same order hierarchy as Eqs.~\eqref{eq:Taylor_phase}--\eqref{eq:Taylor_amp}. Finally, the STFT of one modulated and delayed harmonic is
\begin{equation}
    Y_{\ell mn}(\tau,f) \approx \mathcal{A}_{\ell mn}(\tau_{d})
      e^{-i\Phi^{(d)}_{mn}(\tau_d)}
       \Bigl[(\bar F - F_{1}s_c^d)\widehat{K_0} + F_1\widehat{K_1}\Bigr]
    \label{eq:master}
\end{equation}
where $\Phi^{(d)}_{mn}$ is the delayed phase and $\widehat K_1$ is involved with the \emph{time-domain windowed first Fresnel moment} $J_1$ such that
\begin{align}
\label{eq:K1_J1_def}
    \widehat K_1 & \triangleq e^{-2i\pi f\tau}e^{\,i\pi \delta f_d^{2}/\beta^{2}\dot{f}_{mn}^{(d)}}J_1, \nonumber \\
    {J_1} & \triangleq \frac{1}{T}\int_{s_c^d-T/2}^{\,s_c^d+T/2} u\,e^{-i\pi \dot{f}_{mn}^{(d)} u^{2}}\,\mathrm{d} u .
\end{align}
$\widehat{K_1}$ vanishes identically on the ridge and is confined by $1/(\pi \beta^{2}\dot f_{mn})$; whenever $F$ changes throughout the window, the modulation-slope correction is minimal.

\subsection{\label{subsec:sparse-mode-truncation}Sparse coverage and truncation of modes}
At every analysis instant $\tau_j$ and for each harmonic, the model is assessed solely inside the band of $2\Delta{D}+1$ frequency bins centered around the bin closest to $|f_{mn}(\tau_j)|$,
\begin{equation}
    \mathcal{S} = \bigl\{ (k,j) \ :\
      k = \lfloor T|f_{mn}(\tau_j)|\rfloor + p,\ \ |p| \le  \Delta{D} \bigr\},
    \label{eq:support}
\end{equation}
trimmed to the grid. Contributions that fall on the same pixel from several harmonics and from the bins trimmed to the same grid boundary are merged together. The results of this paper are all based on $\Delta{D} = 5$, or 11 bins per harmonic per time bin. Therefore, $N_{\rm pix} \lesssim N_{\rm modes}\,(2\Delta{D}+1)N_\tau$ is the number of stored pixels, which may be compared to the $N_f N_\tau$ pixels of the dense TF plane.

Although the aforementioned condition is expressed in bins, the retained half-bandwidth is what truly determines what the model perceives,
\begin{equation}
    \label{eq:bandwidth}
    \mathcal{B} \triangleq \frac{\Delta{D}}{T}=\Delta{D} \Delta f
\end{equation}
The two settings need to be stated and scanned simultaneously since changing $\Delta{D}$ at fixed $T$ and changing $T$ at fixed $\Delta{D}$ both alter $\mathcal{B}$. The configuration $\Delta{D} = 5$ and a window duration of 24 hours are used in all of the outcomes that we have shown below. The combination has been chosen from the scan of Sec. \ref{subsec:validity-regime}, which varies T at this fixed $\mathcal{B}$ for the eight
catalog sources (Fig. \ref{fig:mismatch_vs_T_fixedB}) such that six sources reach their smallest mismatch between $24$~h and $3$~d, source~5 at two weeks and source~0 at $9.6$~h, so a single $24$-h window serves the whole catalogue. It is the minimum for source~3, and within a factor of $3.4$ of the minimum of every other source except source~0, whose mismatch at $24$~h is $9.0$ times its minimum. Most of that excess comes from the last window of source~0 at $24$~h, a full window just before the one in which it plunges. Since the number of support pixels hardly changes along that scan, the choice has almost no effect on the cost.
At fixed time resolution, widening the band captures slightly more of the signal power, but the added pixels lie farther from the frequency ridge, where the model is less accurate, so the agreement with the data degrades. The band half-width is therefore a compromise between captured signal-to-noise ratio and model accuracy.

\begin{figure*}
    \centering
    \includegraphics[width=\textwidth]{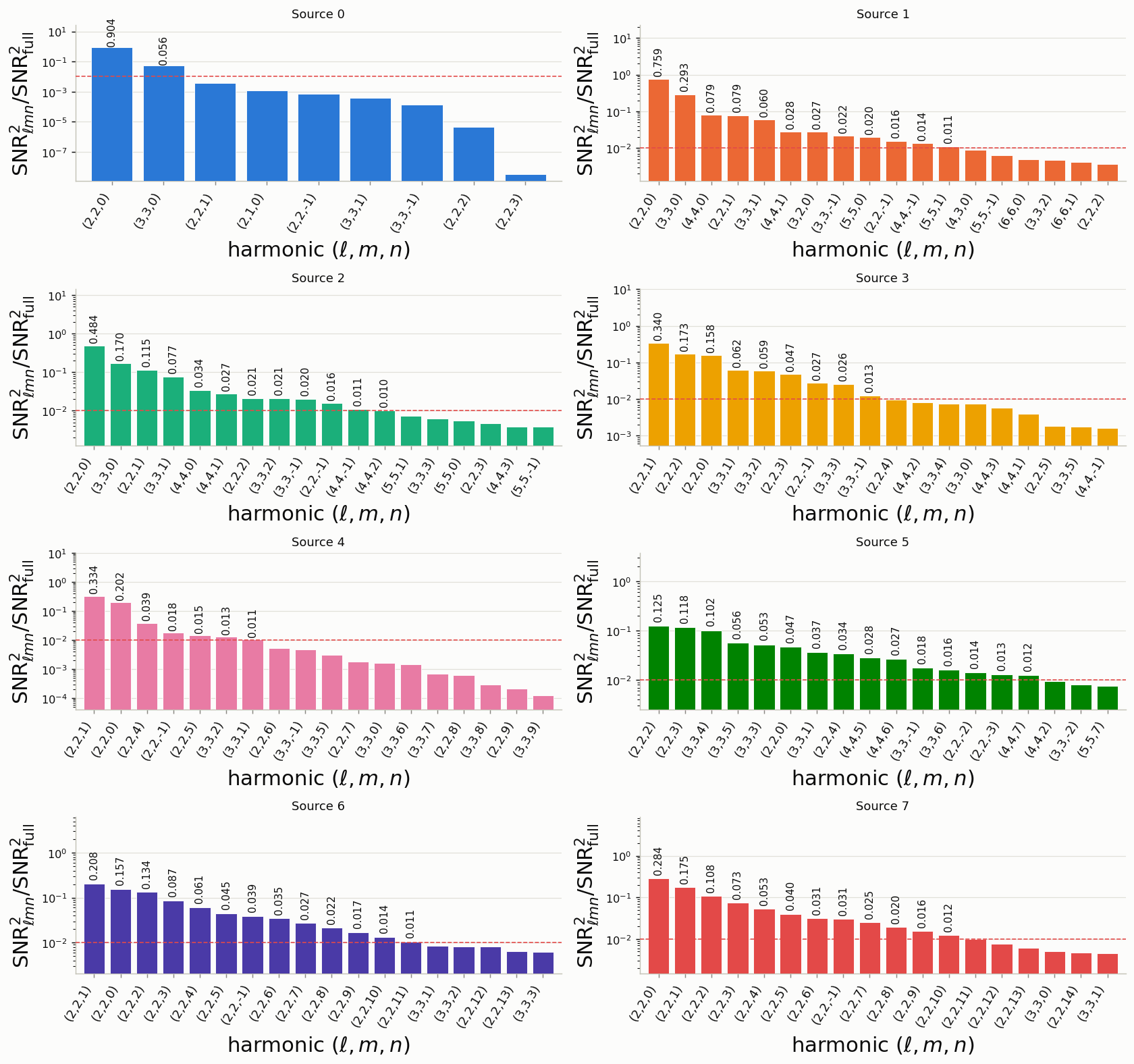}
    \caption{Per-harmonic contribution to the squared signal-to-noise ratio,
    $\mathrm{SNR}^2_{\ell mn}/\mathrm{SNR}^2_{\rm full}$, for the eight catalogue sources, one panel
    per source with
    $\mathrm{SNR}_{\rm full}$ computed from the full mode content at FEW's default selection
    threshold $10^{-5}$. Within each panel, the harmonics retained at
    $\epsilon = 10^{-2}$ are ordered by decreasing contribution and the leading ones are drawn. The vertical scale is logarithmic and set independently in each panel by its tallest
    bar. The dashed line marks $1\%$ of
    $\mathrm{SNR}^2_{\rm full}$: the harmonics lying above it, whose values are printed, are the ones
    carried into the analysis.
    }
    \label{fig:mode_selection}
\end{figure*}

The harmonic content in the template is also truncated. An eccentric EMRI radiates a comb of
$(\ell,m,n)$ harmonics whose amplitudes fall off slowly with $n$, and the number
retained controls both the cost and the accuracy of the model. We apply a
uniform criterion to all sources we analyze. FEW's mode selector \cite{Chapman_Bird_2025}, run at a threshold
$\epsilon = 10^{-2}$ common to the catalogue, works from a pool of $6993$
candidate harmonics such that at each step of the trajectory it orders them by
noise-weighted power and retains the smallest set whose cumulative power reaches
$1 - \epsilon$ of that step's total, the selected list being the union of those
per-step sets over the inspiral. The weighting is the LISA sky-averaged sensitivity
applied to $h_+$ and $h_\times$ without the TDI response.
Because $\epsilon$ bounds the discarded tail collectively and the union runs over the whole
inspiral, that set is large, and most of its members contribute individually a relatively small fraction of the total SNR. That is why we apply an additional thresholding that retains harmonics contributing to more than 1\% of the total squared SNR, shown above the dashed
line in Fig.~\ref{fig:mode_selection}. The resulting sets range from $2$ harmonics for the least eccentric source to $15$ for the most harmonic-rich.
Per-harmonic fractions do not sum to unity because the harmonics are not orthogonal under the
noise-weighted inner product and their time-frequency tracks interfere. The fraction is a
ranking statistic, so the selection is
certified by the overlap of the resulting sparse model
against the data, reported in Sec. \ref{subsec:catalogue signal}.

\section{\label{sec:tdi}LISA response including TDI}
\subsection{Response with a single link}
\begin{figure*}
    \centering
    \includegraphics[width=.9\textwidth]{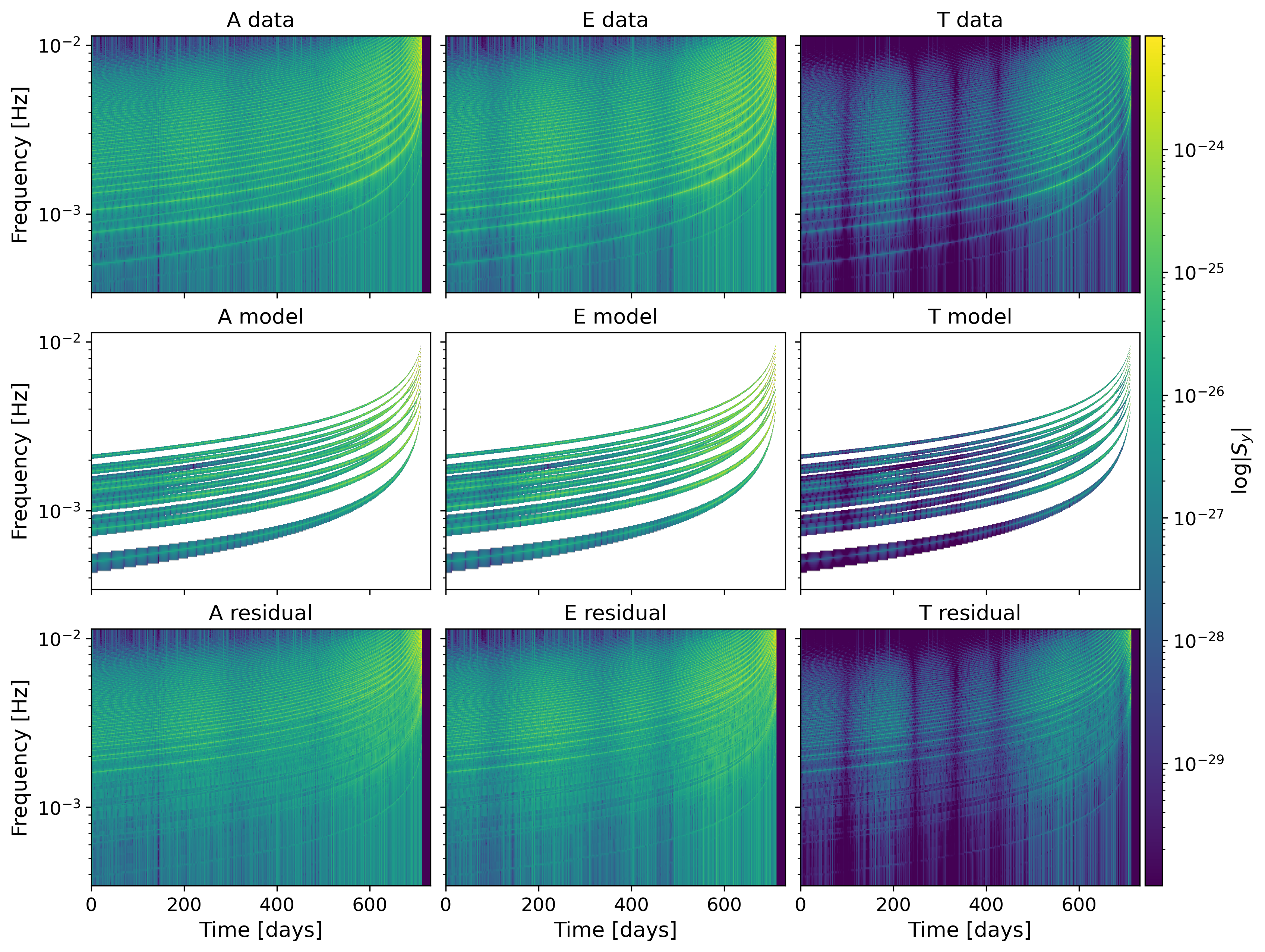}
    \caption{Spectrogram comparison of data in the time-frequency space for the Mojito Light EMRI signal of source number 2. Prior to the TDI duration of 730.5 days, this source plunges at 711.8 days. The model contains the $12$ retained harmonics, without the first and last windows of its support (as in Table~\ref{tab:emri_validation}), and occupies frequencies from $0.43$ to $9.81$~mHz.
    }
    \label{fig:spectrogram_tf_plane}
\end{figure*}

One-sided heterodyne interferometric links between pairs of free-falling test masses maintained in the three spacecraft serve as the foundation for the LISA measurement. The single-link response of the link from spacecraft $j$ to spacecraft $i$ for a gravitational wave travelling along direction $\hat{k}$ is provided in the time domain by \cite{PhysRevD.57.7089, PhysRevD.67.029905, Marsat2018, baghi_uncovering_2023}
\begin{equation}
    \begin{split}
    y_{ij}(t)  \approx \frac{1}{2\bigl(1-\hat{k}\cdot\hat{n}_{ij}\bigr)}
      \sum_{q=+,\times} \xi_{ij,q}(t)\,
      \Bigl[& h^{\rm SSB}_q\bigl(t + d^{\rm emi}_{ij}(t)\bigr)\\
            & - h^{\rm SSB}_q\bigl(t + d^{\rm rec}_{ij}(t)\bigr)\Bigr]
    \end{split}
    \label{eq:single_link}
\end{equation}
with the antenna pattern functions $\xi_{ij,q}(t)$ are defined in the linear (plus and cross) polarisation basis and encapsulate the gravitational wave tensor projection onto the link direction as
\begin{equation}
    \xi_{ij,+} = (\hat{n}_{ij}\cdot\hat{u})^2 - (\hat{n}_{ij}\cdot\hat{v})^2,
    \qquad
    \xi_{ij,\times} = 2(\hat{n}_{ij}\cdot\hat{u})(\hat{n}_{ij}\cdot\hat{v}),
    \label{eq:xi}
\end{equation}
where orthonormal vectors $\hat u$ and $\hat v$ that span the plane transverse to $\hat k$ and form the polarization frame, and $\hat n_{ij}(t)$ is the unit vector that corresponds to the direction from spacecraft $j$ to spacecraft $i$.
Also, the emission and reception delays can be defined as
\begin{equation}
    d^{\rm emi}_{ij}(t) = -\frac{L_{ij}(t)}{c} - \frac{\hat{k}\cdot\vec{x}_j(t)}{c},
    \quad
    d^{\rm rec}_{ij}(t) = -\frac{\hat{k}\cdot\vec{x}_i(t)}{c}.
\label{eq:delays}
\end{equation}
Here
$\vec{x}_j$ and $\vec{x}_i$ are the positions of the emitting and receiving spacecraft, and armlength denoted by $L_{ij}$, and $ c$ is the velocity of light, even though we will use $G=c=1$ for geometrised units.

As equation~\eqref{eq:single_link} is a combination of the different components of the form~\eqref{eq:mod_delay_form}, one per polarisation and per arm end, so
Eq.~\eqref{eq:master} applies term by term. And by expressing
$F_{ij,q} = \xi_{ij,q}/[2(1-\hat{k}\cdot\hat{n}_{ij})]$, the time-frequency-domain link
response becomes
\begin{equation}
    Y_{ij}(\tau,f) =\sum_{q=+,\times} \Bigl[
      \mathcal{H}^{\rm SSB}_{q, \mathrm{emi}}(\tau,f) - \mathcal{H}^{\rm SSB}_{q, \mathrm{rec}}(\tau,f)
    \Bigr],
    \label{eq:link_tf}
\end{equation}
each $\mathcal{H}$ being Eq.~\eqref{eq:master} with the corresponding delay and
with the combined modulation.
$\widehat K_0$ and $\widehat K_1$ are computed once per arm end and shared between the two polarisations as they only rely on the arm through the delay.
\subsection{TDI approximation in the time-frequency plane}
\label{subsec:TDI-approx}
The sparsity established in Sec. \ref{subsec:sparse-mode-truncation} has been maintained at every stage so far as the link response of Eq. \ref{eq:link_tf} occupies precisely the pixels of the harmonic tracks that produced it. Time-delay interferometry (TDI) does not break this sparsity, but evaluating it exactly would require additional evaluations of the link response. Each single-link measurement is combined with replicas of itself that have been delayed by up to seven light-travel times. This is the longest delay chain in the generation-2.0 \cite{baghi_uncovering_2023, PhysRevD.67.029905} Michelson variables, and a retardation is not a diagonal operation on a short-time transform. So, for a constant $\Delta t$, holding no approximation and leaving the overall phase, the STFT definition gives
\begin{equation}
    \mathrm{STFT}\bigl\{t\mapsto y(t+\Delta t)\bigr\}(\tau,f) = e^{2i\pi f\Delta t}\,Y(\tau+\Delta t,f).
    \label{eq:stft_shift}
\end{equation}
Therefore, a delay works in two different ways such that it multiplies the pixel by a phase, which is local and safe, and it displaces the time argument, which couples adjacent analysis windows and would smear the sparse support into a band of width $\Delta t$ around it. By substituting $Y(\tau+\Delta t,f)$ by $Y(\tau,f)$
we keep the first and neglect the second, i.e. we ignore the effect that couples neighboring windows.

What the retained factor includes and excludes determines how much that costs. The phase that a monochromatic tone at the analytical frequency would accumulate over $\Delta t$ is precisely $e^{2i\pi f\Delta t} $; a harmonic is neither monochromatic nor localised at $f$. The ratio of the precise pixel to the estimated one is what remains after expanding its phase to the same quadratic order employed throughout,
\begin{equation}
    \frac{Y(\tau+\Delta t,f)}{Y(\tau,f)}
    \simeq \exp\Bigl[-2i\pi\,\delta f\,\Delta t
                     + i\pi\,\dot {f}_{mn}\Delta t^{2}\Bigr].
\end{equation}
Using the retained support of Eq. \ref{eq:support}, which limits the offset to $|\delta f| \le \Delta{D}/T$, and requiring each term to remain far below a radian, two independent conditions are obtained:
\begin{equation}
    |\Delta t| \ll \frac{T}{2\pi     \Delta{D}}
    \quad\text{and}\qquad
    |\Delta t| \ll \bigl(\pi|\dot f_{mn}|\bigr)^{-1/2} .
    \label{eq:tdi_condition}
\end{equation}

The first is a requirement on the sparse representation itself and has no equivalent in an architecture whose sparsity resides along the time axis. It is determined by the width of a band maintained around each track. The second is the Fresnel time, which tightens in the direction of a plunge. Both are to be compared with the longest TDI delay, $7L/c$, of order a minute. At $T=24$~h and $\Delta{D}=5$, the first bound is $T/(2\pi\Delta{D})\simeq 46$~min, well above it.
For the second bound we evaluated, for every retained harmonic of the eight sources and in every analysis window, the term $\pi|\dot f_{mn}|\Delta t^{2}$ that the substitution drops, with $\Delta t=7L/c=59.1$~s for the longest light-travel time of the orbit file. At the window centers, where the model evaluates $\dot f_{mn}$, this term stays below $2\times10^{-3}$~rad for every source, against $2\pi\Delta D\,\Delta t/T=2.1\times10^{-2}$~rad for the first term the shortest Fresnel time, $1.38\times10^{3}$~s for the harmonic $(2,2,10)$ of source~7 at $81$~mHz in its last window, is $23$ times the longest delay. Within a window, however, $\dot f_{mn}$ grows without bound towards the plunge, and the condition is violated in the last window of source~6, which contains its plunge. Source~7 enters this regime only in the last $8$~min before its plunge, after the end of its last modeled window. Because the violation is confined to the final minute of a window that carries $8\times10^{-4}$ of the model $\mathrm{SNR}^2$ of source~6, it is negligible for the results of this paper; a different window duration would not remove it, since the second bound does not depend on $T$. The longest delay is also short compared with the timescale over which the LISA response itself varies, defined in Ref.~\cite{Speri:2026itd} as the ratio of the response to its time derivative, and replacing $Y(\tau+\Delta t,f)$ by $Y(\tau,f)$ neglects no appreciable evolution of the response either.

TDI becomes a map that acts on a single pixel at a time when the displacement is removed. We label the six one-way links of Eq.~\eqref{eq:link_tf} with a single index $z=1,\dots,6$, the link $z$ running from spacecraft $j(z)$ to spacecraft $i(z)$, and write $Y_z\equiv Y_{i(z)j(z)}$ and $L_q\equiv L_{i(z)j(z)}$. Then, for every pixel $(\tau_j,f_k)$ in the support,
\begin{equation}
    \bigl[\mathrm{TDI}\bigr]_c(\tau_j,f_k)
    = \sum_{z=1}^{6} M_{cz}(f_k,\tau_j)\, Y_z(\tau_j,f_k),
    \label{eq:tdi_matrix}
\end{equation}
where the elementary delay operators $e^{-2i\pi f L_{z}(\tau_j)}$ are used to form the $3\times6$ Michelson transfer matrix, $M$. Neither a rigid nor an equal-arm constellation is assumed since its arm lengths are interpolated from the orbit file at each analysis time; the entries of $M$ vary from one time bin to the next. The Michelson variables rotate continuously after the quasi-orthogonal combinations that have been used in this paper,
\begin{equation}
    A = \frac{Z-X}{\sqrt{2}}, \quad
    E = \frac{X-2Y+Z}{\sqrt{6}}, \quad
    T = \frac{X+Y+Z}{\sqrt{3}} ,
    \label{eq:aet}
\end{equation}
which is permanently absorbed into $M$. All results below use the second-generation TDI $AET$ basis. We use $AET$ because its three channels are nearly uncorrelated in noise, which allows the channel-diagonal inner product of Sec.~\ref{subsec:Bayes}; the decorrelation is exact only for equal arms and equal noise levels, and residual correlations remain near the zeros of the TDI transfer functions.

\subsection{\label{subsec:implementation}Implementation}
The framework is implemented in the open-source package \texttt{tfwaves}, and a plugin wraps  \texttt{FEW} \cite{Chapman_Bird_2025, PhysRevD.104.064047, Chua_2021, speri_fast_2024} to extract $\mathcal{A}_{\ell mn}(\tau)$ and $\Phi_{mn}$, and provides the waveform material.
For a sampler that makes $10^6$--$10^8$ calls, the difference between what is assembled once and what is rebuilt at each evaluation is important.

The orbit interpolants, the analysis grid, and—above all—the TDI transfer matrix $M$ of Eq. \eqref{eq:tdi_matrix} are constructed once and cached, and they rely solely on the orbits and the grid, not on the source parameters. The trajectory and its phase spline, the Teukolsky amplitude splines, the spin-weighted harmonics, the antenna patterns and delays, the affine fits of Eq. \eqref{eq:affine}, the sparse support of Eq. \eqref{eq:support}, and the Fresnel moments are all contained within the hot loop. As a result, the trajectory integration is a large share of the cost of a single-harmonic template, whereas for the retained mode sets the time-frequency response dominates for every source except the quasi-circular one with only two harmonics (Sec.~\ref{subsec:com-cost}).
One likelihood
evaluation proceeds as:

\begin{enumerate}
    \item Construct splines for the two fundamental phases and the Teukolsky amplitudes of the chosen harmonics by integrating the inspiral trajectory;
    \item At the window centers, assess $\mathcal{A}_{\ell mn}(\tau)$, $\Phi_{mn}$, $f_{mn}$, $\dot f_{mn}$, and locate the sparse support \ref{eq:support};
    \item At the window edges, compute the antenna patterns and delays and fit the affine models~\eqref{eq:affine};
    \item For each arm end, evaluate $\widehat K_0$ and $ \widehat K_1$ once and assemble Eq.~\eqref{eq:master} for the six links;
    \item Apply the AET rotation and the pixel-wise TDI map~\eqref{eq:tdi_matrix}, then assess the likelihood on the support.
\end{enumerate}

\section{\label{sec:bayesianstudy}Accuracy assessment on selected sources}

\begin{table*}[htbp]
    \centering
    \resizebox{\textwidth}{!}{%
    \begin{tabular}{lrrrrrrrr}
    \toprule
    Parameter & Source~0 & Source~1 & Source~2 & Source~3 & Source~4 & Source~5 & Source~6 & Source~7 \\
    \midrule
    MBH mass $M$ [$10^5M_{\odot}$]                    & $5.3467$ &  $27.989$ &  $35.428$   &  $15.770$   &  $3.9249$   &  $100$  &  $6.7215$  &  $3.9914$\\
    CO mass $m$ [$M_\odot$]                     &  9.5083   &  15.3944   &  80.0673   &  127.662   &  10.1560   &  10.00   &  98.4393  &  36.7297\\
    Spin  $a$                                   &  0.9880   &  0.9725  &  0.9500  &  0.2600  &  0.9821  &  0.9980 &  0.5000  &  0.9689\\
    Initial Semi-latus Rectum $p_0$             &  13.5738  &  4.8620  &  7.3890  &  12.3330 &  14.5070 &  2.1200 &  15.7116  &  16.8304\\
    Initial Eccentricity $e_0$                  &  0.0155   &  0.1402  &  0.3160  &  0.3000 &  0.4869 &  0.4250 &  0.7439&  0.7694\\
    Inclination $x_0$                           &  -1.0     &  1.0      &  1.0      &  -1.0     &  1.0      &  1.0      &  1.0     &  1.0    \\
    Distance $d_L$ [Gpc]                        &  1.0669 &  1.8685 &  4.8581&  2.8618 &   1.4143&   4.3131  &  4.7552 &  3.7141\\
    Polar Sky Angle $\theta_S$ [rad]            &  1.0706   &  1.4099   &  2.0420   &  1.6560  &   2.3900  &   0.6280  & 0.5905   & 2.2947\\
    Azimuthal Sky Angle $\phi_S$ [rad]      &  4.7078   &   5.2355 &   5.7872 &   0.7447 &  3.0970&  1.2560  &  3.5808 &  1.9652\\
    Polar Spin Angle $\theta_K$ [rad]           &   0.7247  &   2.8301  &   1.6633  &   2.1887  &   2.8061  &   2.700 &  1.1706 &  1.2353 \\
    Azimuthal Spin Angle $\phi_K$[rad]       &  4.0398  &  5.7135  &  1.7430  &  3.7020 &   4.3611  &   2.6200  &  3.8495  &  5.5017\\
    Initial Azimuthal Phase  $\Phi_{\phi0}$     &   2.1549 &   3.9359 &   2.4044 &   4.5941 &   3.9227  &   4.1163 &  3.1939  &  0.9670\\
    Initial Radial Phase  $\Phi_{r0}$           &   1.1248 &   4.8738 &   0.9742 &   4.3135 &   6.2085  &   0.9810  &  0.6038  &  1.2776 \\
    \bottomrule
    \end{tabular}%
    }
    \caption{Mojito Light EMRI parameters}
    \label{tab:cat_params}
\end{table*}

\subsection{\label{subsec:Bayes}Bayesian framework}
We use the time-frequency inner product: for two sets of data streams $\mathbf a$ and $\mathbf b$, here the three TDI channels $A$, $E$ and $T$ of Eq.~\eqref{eq:aet}, whose STFTs $\mathbf A(\tau,f)$ and $\mathbf B(\tau,f)$ are defined as in Eq.~\eqref{eq:stft},
\begin{equation}
    (\mathbf a|\mathbf b) \triangleq \frac{4}{\lVert w\rVert^{2}}\,\Re
       \iint \mathbf A(\tau,f)\cdot\mathbf C^{-1}(\tau,f)\cdot\mathbf B^{*}(\tau,f)\,\mathrm d\tau\,\mathrm df ,
    \label{eq:inner_tf}
\end{equation}
where the integrals run over the observation, of duration $T_{\rm obs}$ from $t_0$, and the analyzed band $[f_{\rm min},f_{\rm max}]$,
and $\mathbf C$ is the one-sided noise covariance density matrix of the three channels, which in general depends on time and frequency, and $\lVert w\rVert^{2}\triangleq\int w^{2}(t)\,\mathrm dt$. For noise that is stationary over the window duration, Eq.~\eqref{eq:inner_tf} coincides with the typical frequency-domain inner product $4\Re\int\tilde{\mathbf a}\cdot\mathbf C^{-1}\cdot\tilde{\mathbf b}^{*} \mathrm df$. This is because the prefactor $1/\lVert w\rVert^{2}$ compensates for the window normalization.

On the STFT grid the windows do not overlap, they are centered at the times $\tau_j$, spaced by $T$, and the frequency bins are $f_k=k\,\Delta f$ with $\Delta f=1/T$, so each pixel carries $\mathrm d\tau\,\mathrm df\to T\,\Delta f=1$. The inner product is evaluated on the model support $\mathcal S$ of Eq.~\eqref{eq:support}, and with $\mathbf C$ independent of time, as described below, so Eq.~\eqref{eq:inner_tf} becomes
\begin{equation}
    (\mathbf a|\mathbf b)_{\mathcal S}
    = 4T\,\Re\!\!\sum_{(k,j)\in\mathcal S}
      \mathbf A(\tau_j,f_k)\cdot\mathbf C^{-1}(f_k)\cdot\mathbf B^{*}(\tau_j,f_k) .
    \label{eq:inner_full}
\end{equation}
In this paper, the noise is treated as uncorrelated between pixels, while the correlations between channels are kept at each pixel. The noise model of Mojito Light provides the covariance of $A$, $E$ and $T$ as $731$ daily estimates, i.e.\ as a function of time, which Eq.~\eqref{eq:inner_tf} allows for; here we use their time average $\mathbf C(f)$, i.e.\ we treat the noise as stationary. The support is that of the model being compared, $\mathcal S=\mathcal S(\theta)$; in practice it is the set of pixels at which the model is non-zero in at least one channel. Summed instead over every pixel of the grid with $f_k>0$, the same expression gives the data SNR over the entire time-frequency plane used in Sec.~\ref{subsec:catalogue signal}.

\begin{figure*}
    \centering
    \includegraphics[width=.8\textwidth]{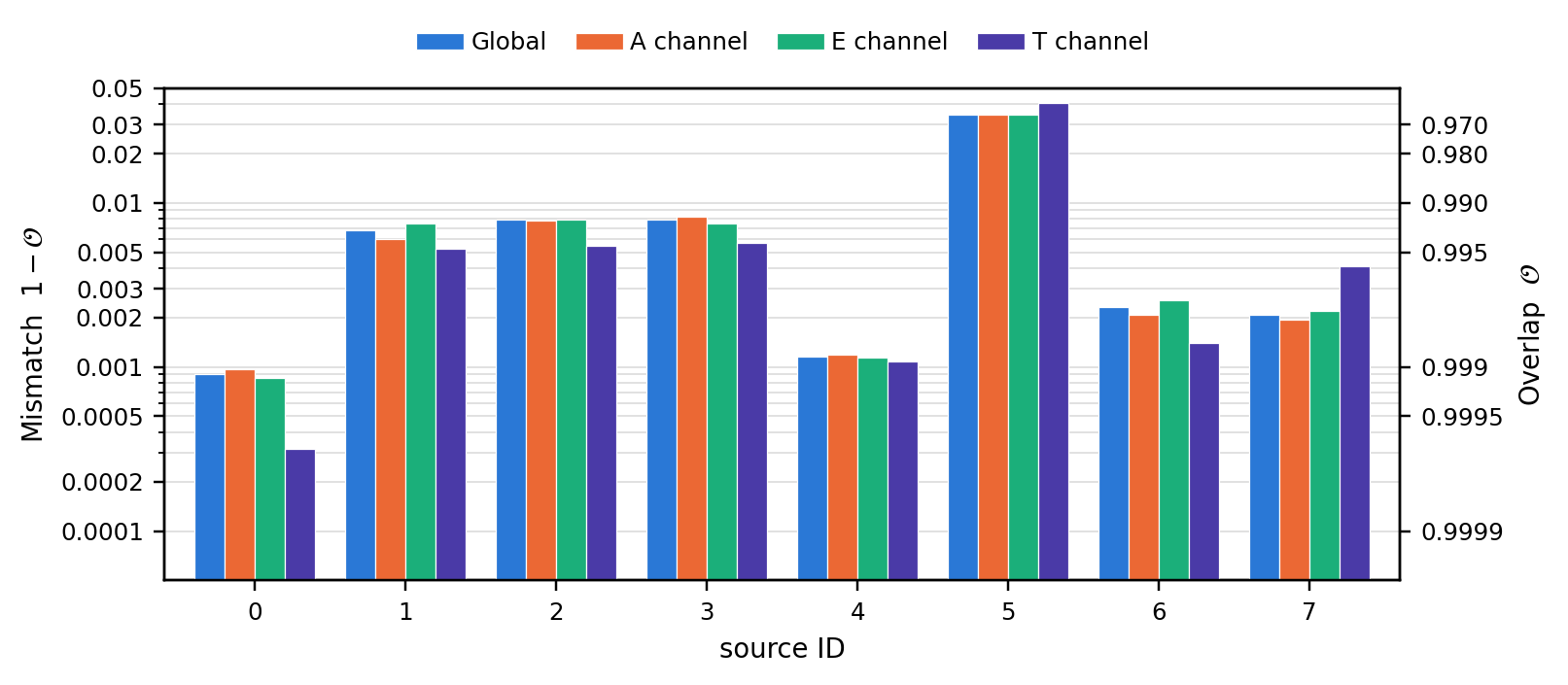}
    \caption{Bar plots represent the overlap and mismatch values between the Mojito Light data stream and the template built on an analytic time-frequency model for all the sources. Four bars for each source: the global bar, combining all three channels, and the other bars represent $A$, $E$, and $T$ individually. The left axis represents the mismatch estimated from Eq. \ref{eq:mismatc} on a logarithmic scale. The right axis labels the same logarithmic scale with the corresponding overlap $\mathcal O$ of Eq.~\ref{eq:overlap_def}, i.e.\ it is logarithmic in $1-\mathcal O$.
    }
    \label{fig:overlap_mismatch}
\end{figure*}

The channel-diagonal reduction of Eq.~\eqref{eq:inner_full} keeps only the diagonal of $\mathbf C^{-1}$,
\begin{equation}
    (\mathbf a|\mathbf b)^{\rm diag}_{\mathcal S}
    = 4T\,\Re\sum_{\substack{c\in\{A,E,T\}\\(k,j)\in\mathcal S}}
      w_c(f_k)\,A_c(\tau_j,f_k)\,B_c^{*}(\tau_j,f_k),
    \label{eq:inner_diag}
\end{equation}
where $w_c(f_k)\triangleq\bigl[\mathbf C^{-1}(f_k)\bigr]_{cc}$, real because $\mathbf C^{-1}$ is Hermitian, is the diagonal of the inverse covariance (not the inverse of the diagonal); the reduction drops the off-diagonal cross-spectral terms. The likelihood evaluates this reduction, and the overlap of a single channel in Fig.~\ref{fig:overlap_mismatch} is formed as in Eq.~\eqref{eq:overlap_def} from one term of the sum over $c$. The reduction is accurate for these data because the cross-spectral densities between the channels are small as between $0.1$ and $50$~mHz the coherence $|C_{cc'}|/(C_{cc}C_{c'c'})^{1/2}$ of the time-averaged covariance has a median of $2\times10^{-4}$ for $A$--$E$, $1\times10^{-2}$ for $A$--$T$ and $4\times10^{-2}$ for $E$--$T$, and exceeds $0.1$ only near $30$~mHz and, for $E$--$T$, below $1.1$~mHz. Replacing the full $\mathbf C^{-1}$ by its diagonal changes the overlaps of Table~\ref{tab:emri_validation} by at most $5\times10^{-6}$, the SNRs by at most $0.03\%$ {\cite{Karel2027}}.
If we denote $\mathbf{d}$ and $\mathbf{h}(\theta)$ as the data and model TDI vectors on the TF grid, the log-likelihood function can be defined by
\begin{equation}
    \ln\mathcal{L}(\theta) = -\tfrac{1}{2}
      \langle\mathbf{d}-\mathbf{h}(\theta)\,\bigl|\,\mathbf{d}-\mathbf{h}(\theta)\rangle_{\mathcal{S}(\theta)} ,
    \label{eq:loglike}
\end{equation}
where $\theta$ involves the set of physical parameters of the model.

As a figure of merit for the accuracy of the model we use, following \cite{Bandopadhyay2023, Bandopadhyay2024}, the normalized overlap, in which the modulus maximizes over a constant phase offset between data and model:
\begin{equation}
    \mathcal{O}(\mathbf d,\mathbf h)
    =
      \frac{\bigl\vert\langle \mathbf{d}\,\vert\,\mathbf {h} \rangle\bigr\vert}
           {\sqrt{\langle \mathbf{d} | \mathbf{d}\rangle \,\langle \mathbf{h}|\mathbf{h}\rangle}},
    \label{eq:overlap_def}
\end{equation}
Also, the mismatch becomes:
\begin{equation}
    \label{eq:mismatc}
    \mathcal{M}(\mathbf d,\mathbf h) = 1 - \mathcal{O}(\mathbf d,\mathbf h)
\end{equation}
The mismatch $\mathcal{M}$ lies between zero and one. It equals one when the data $\mathbf{d}$ and model $\mathbf{h}$ are orthogonal, and zero only when, on the support, $\mathbf{h}$ equals $\mathbf{d}$ up to a constant amplitude and phase factor.
\subsection{\label{subsec:catalogue signal}
Reproduction of the catalogue signal}
We essentially construct the TDI channels on an AET basis directly in the time-frequency domain using the catalogue parameters stated in Table~\ref {tab:cat_params}. The catalogue phases correspond to a time $t_{\rm ref}$, $850.5$~s before the start $t_0$ of the data stream; we refer the model to it by evaluating the waveform at $\tau+(t_0-t_{\rm ref})$, so that each window receives the phase, frequency, and amplitude the source has at that time.
A comparison has been made between the approximated analytical model presented in Sections ~\ref{subsec:Analyt_model},\ref{sec:tdi}, and the corresponding noiseless signal stream transformed via the numerical STFT by computing the overlap and mismatch between them. Although the $\texttt{FEW}$ package~\cite{Chapman_Bird_2025, PhysRevD.104.064047, Chua_2021, speri_fast_2024} is the waveform utilised in both Mojito Light data~\cite{babak_lisa_2026} production and our implementation, their mode content is the primary distinction. As explained in Section \ref{subsec:sparse-mode-truncation}, we build our waveform using only the amplitude and phase of the dominant modes, which capture about $\gtrsim$ 95\% of the signal's SNR. In contrast, the waveform utilised in Mojito Light data includes both dominant and subdominant modes.

The comparison is terminated at $\min(t_{\rm
plunge}, 730.5d)$ because six of the eight sources plunge inside the 730.5 day stream. In the comparisons with the data in this section and in Sec.~\ref{subsec:validity-regime} (Table~\ref{tab:emri_validation} and Figs.~\ref{fig:overlap_mismatch} and~\ref{fig:mismatch_vs_T_fixedB}), we drop the edge windows of the support that the signal fills only in part, since the model integrates the waveform over the whole window.

Fig.~\ref{fig:spectrogram_tf_plane} shows a visual comparison of one of the Mojito Light signals for source 2. We estimate the overlap and mismatch between the generated template and the data for each source presented in Fig.~\ref{fig:overlap_mismatch}, and we compare the SNR of the data with the template. These results are presented in Table \ref{tab:emri_validation}. For seven of the eight sources, the overlap exceeds $99\%$; the only exception is source~5, whose origin is identified below. The overlaps computed in each TDI channel separately stay close to the combined ones (Fig.~\ref{fig:overlap_mismatch});
the lowest single-channel value in the catalog is $95.95\%$, for the $T$ channel of source~5. In the fixed-$\mathcal B$ scan of Sec.~\ref{subsec:validity-regime} (Fig.~\ref{fig:mismatch_vs_T_fixedB}) the mismatch of source~5 decreases only slowly beyond $24$~h, to its smallest value over the scan, $2.9635\times10^{-2}$ at two weeks.

We compute the SNR of the injection and the analysis model in Table~\ref{tab:emri_validation}, which are both evaluated on the model support, i.e., on the part of the data the model is meant to reproduce. The model is quieter than the data for six sources, most markedly for source~5 ($30.100$ against $32.942$), and louder for source~1 ($61.978$ against $57.593$) and source~2 ($84.030$ against $81.949$). To understand the source of these differences, we simulated each source manually, generating the waveform with \texttt{FEW}, passing it through a time-domain TDI-2 response, and transforming it with the STFT applied to the data. This injection reproduces the data on the support with an SNR within $0.1\%$ of the data's and an overlap above $0.9998$ with all the harmonics that \texttt{FEW} keeps by default. Restricted to the harmonics of the retained mode set, this injection reproduces the model to within $0.4\%$.

The differences in the table thus arise from the harmonics excluded from the retained mode sets, primarily from those with the indices $(m,n)$ of a retained harmonic but a different $\ell$.
Such a harmonic has the same phase $\Phi_{mn}$ as the retained one, since Eq.~\eqref{EMRI_phase} does not depend on $\ell$, and therefore the same frequency at every instant, so the two fall on the same strip. Their complex amplitudes differ, however, so the data, which contain their sum, are louder than the retained harmonic alone when the two interfere constructively and can be quieter when they interfere destructively. On the support, the harmonics left out lower the SNR of the data for sources~1 and~2 and raise it for the other six.
The difference is present from the first windows on and follows the harmonics left-out window by window; its size changes along the inspiral
but, apart from isolated windows, its sign changes only for source~2. The harmonics left out always add their own power to the data, whereas their interference with the retained harmonics can lower its SNR, and does so for sources~1 and~2. For source~1, this interference dominates in every window, and the model is louder than the data throughout. For source~2 it is weaker, and during about the first year it is outweighed, mainly by the power of the left-out harmonic $(2,2,3)$, whose track then runs inside the strip of the retained $(4,4,0)$ without interfering appreciably with the retained harmonics: the model is quieter than the data during that time and louder afterward, when most of that source's SNR is accumulated.

The simulation described above, in which each source is generated with \texttt{FEW}, passed through a time-domain TDI-2 response and transformed with the STFT applied to the data, also shows why source~5 has the lowest overlap of the catalogue.
We simulate a restricted injection that contains only the same harmonics as the model's mode set.
The overlap between the restricted injection and the model is found to be $0.99671$ (instead of $0.96542$ with the data), bringing it back into the range of the other sources.
The signal of source~5 is also spread over more harmonics than that of any other source.

\begin{table}[htbp]
    \centering
    \begin{tabular}{c cccccccc}
        \toprule
        Source &
        Overlap & Mismatch & $\mathrm{SNR}_\mathrm{data}$ & $\mathrm{SNR}_\mathrm{model}$ \\
        \midrule
        0 & 0.99909 & 0.00091 & 58.950 & 57.980 \\
        1 & 0.99319 & 0.00681 & 57.593 & 61.978 \\
        2 & 0.99214 & 0.00786 & 81.949 & 84.030 \\
        3 & 0.99209 & 0.00791 & 70.661 & 69.050 \\
        4 & 0.99884 & 0.00116 & 38.709 & 38.336 \\
        5 & 0.96542 & 0.03458 & 32.942 & 30.100 \\
        6 & 0.99767 & 0.00233 & 77.482 & 75.836 \\
        7 & 0.99794 & 0.00206 & 53.384 & 52.031 \\
        \bottomrule
    \end{tabular}%
    \caption{EMRI validation summary: comparison of the analytic time-frequency model, built from the catalogue parameters of Table~\ref{tab:cat_params} with the retained harmonics of Sec.~\ref{subsec:sparse-mode-truncation}, with the noiseless Mojito Light TDI data, which contain all harmonics. $\mathrm{SNR}_\mathrm{data}$ is the signal-to-noise ratio of the data and $\mathrm{SNR}_\mathrm{model}$ that of the model.}
    \label{tab:emri_validation}
\end{table}

\subsection{\label{subsec:validity-regime}{Approximation hierarchy and validity regime}}
\begin{figure}[htbp]
    \centering
    \includegraphics[width=\columnwidth]{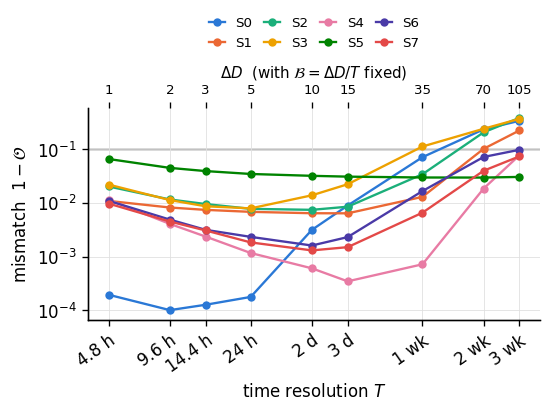}
    \caption{Mismatch $1-\mathcal O$ between the analytic model and the Mojito Light data on the model support $\mathcal S$ of Eq.~\eqref{eq:support}, as a function of the window duration $T$, for the eight sources, at fixed retained half-bandwidth $\mathcal B=\Delta D/T=5$ bins per $24$~h ($57.8704\,\mu$Hz). $\Delta D$ (top axis) grows with $T$, from $1$ at $T=4.8$~h to $105$ at $3$~weeks}
    \label{fig:mismatch_vs_T_fixedB}
\end{figure}

To locate where the approximations of Secs.~\ref{sec:tf} and~\ref{sec:tdi} stop holding, we repeat the comparison of Sec.~\ref{subsec:catalogue signal} at different window durations $T$. The window cannot be varied on its own, because at fixed $\Delta D$, a longer window also narrows the retained half-band $\mathcal B=\Delta D/T$ of Eq.~\eqref{eq:bandwidth}, so part of each harmonic's track would leave the support, where it no longer enters the mismatch. We therefore change $\Delta D$ and $T$ together and hold $\mathcal B$ at its production value, $5$ bins per $24$~h, i.e.\ $\mathcal B=57.87\,\mu$Hz. The band kept around each track then has the same width at every window, and only the time resolution changes. Since $\Delta D$ must be an integer, $\mathcal B$ is exact only at $T=\Delta D\times4.8$~h, and the scan uses nine windows, from $4.8$~h ($\Delta D=1$) to $3$~weeks ($\Delta D=105$); Fig.~\ref{fig:mismatch_vs_T_fixedB} shows the resulting mismatch on the model support. The mode sets, the noise covariance, and the phase alignment are those of Table~\ref{tab:emri_validation}, and at $T=24$~h, where $\Delta D=5$, the scan reproduces the mismatches of that table. These are validation settings, in which the window and $\Delta D$ are the same for every source while the mode set varies from source to source. Six of the eight sources have their minimum between $24$~h and one week, at $24$~h for source~3, $2$~days for sources~1, 2, 6 and~7, $3$~days for source~4, and two weeks for source~5. Source~0 has its minimum at the shortest window of the scan, $9.6$~h. Source~5, the heaviest system of Table~\ref{tab:cat_params}, is the least sensitive to the window; its mismatch changes little beyond $24$~h.

The approximations of Sec.~\ref{sec:tf} are expected to fail in the long-window side of the plot, which we observe. Comparing the ridge width of Eq.~\eqref{eq:ridge_width} with the retained half-band $\mathcal B$, the track of a harmonic stays inside its strip only while the band it sweeps during one window does not exceed it, which is translated by the condition $|\dot f_{mn}|\,T\lesssim\mathcal B$, i.e.\ $|\dot f_{mn}|\,T^{2}\lesssim\Delta D$. For the mildly eccentric, equatorial EMRIs searched in Ref.~\cite{Speri:2025ucn}, with primary masses of $5\times10^{5}$--$5\times10^{6}\,M_\odot$ and plunge times of $0.1$--$1$~yr, the frequency derivative of the dominant harmonic, taken over its full evolution up to the plunge, lies between $10^{-12}$ and $10^{-8}$~Hz\,s$^{-1}$, so that it spans four orders of magnitude across this population; its distribution is shown in Fig.~1 of Ref.~\cite{Speri:2025ucn}.
At fixed $\mathcal B$ this bound is crossed as $T$ grows, first by the fastest-chirping harmonics. In addition, the terms beyond second order dropped in the Taylor expansion of the phase in Eq.~\eqref{eq:Taylor_phase} also grow with $T$, and so does the curvature of $F$ and $d$ neglected in Eq.~\eqref{eq:affine}, on the time scale of the orbit. The scan shows this failure directly that beyond its minimum, the mismatch of every source but source 5 rises steeply. Because $\mathcal B$ is held fixed, this rise is not an artefact of a band that changes with the window, and it measures how well the model reproduces the data over one window.

On the short-window side the criteria above all relax, since each decreases with $T$. At $4.8$~h the mismatch lies between $1.9478\times10^{-4}$ (source~0) and $6.5663\times10^{-2}$ (source~5); it is above its $24$-h value for every sources.
The rise of the mismatch between the retained harmonics and the model comes instead from the part of each harmonic that falls in the strips of the other harmonics, which the model does not contain, and which accounts for almost all of that mismatch. The bins are $1/T$ wide, so harmonics a given frequency apart are separated by a number of bins proportional to $T$ that shorter the window, the fewer bins lie between them and the more of each harmonic falls in the strips of the others.

Along the scan the number of support pixels per channel grows slowly as the window shortens, mostly below $24$~h. Each strip has $2\Delta D+1$ bins per window, and its central bin weighs more as $\Delta D$ falls to $1$ at $4.8$~h.

\subsection{\label{subsec:com-cost}Computational cost}
In this section, we discuss the computational cost of building one template, including strain amplitude and phase and detector response computations, as the quantity of interest is the cost of one likelihood evaluation. One $(l,m, n)$ harmonic and its negative-frequency counterpart $(l,-m,-n)$ are included in the mode list item, and both are included in the given cost. The partner is not evaluated separately. Instead, the two are combined analytically into a single complex amplitude factor per entry through $K^{+/\times}_{\ell m}$ (see Appendix~\ref{app:h+hx}), and only the $m\geq 0$ Teukolsky amplitudes are evaluated, those for $m<0$ following from the symmetry relation. As a result, the analytical chirp kernel, arm response, and TDI are assessed once for each entry, and the cost of the harmonic pair is equal to that of a single harmonic.

\begin{figure*}[htbp]
    \centering
    \begin{minipage}[t]{0.8\textwidth}
        \centering
        \includegraphics[width=\linewidth]{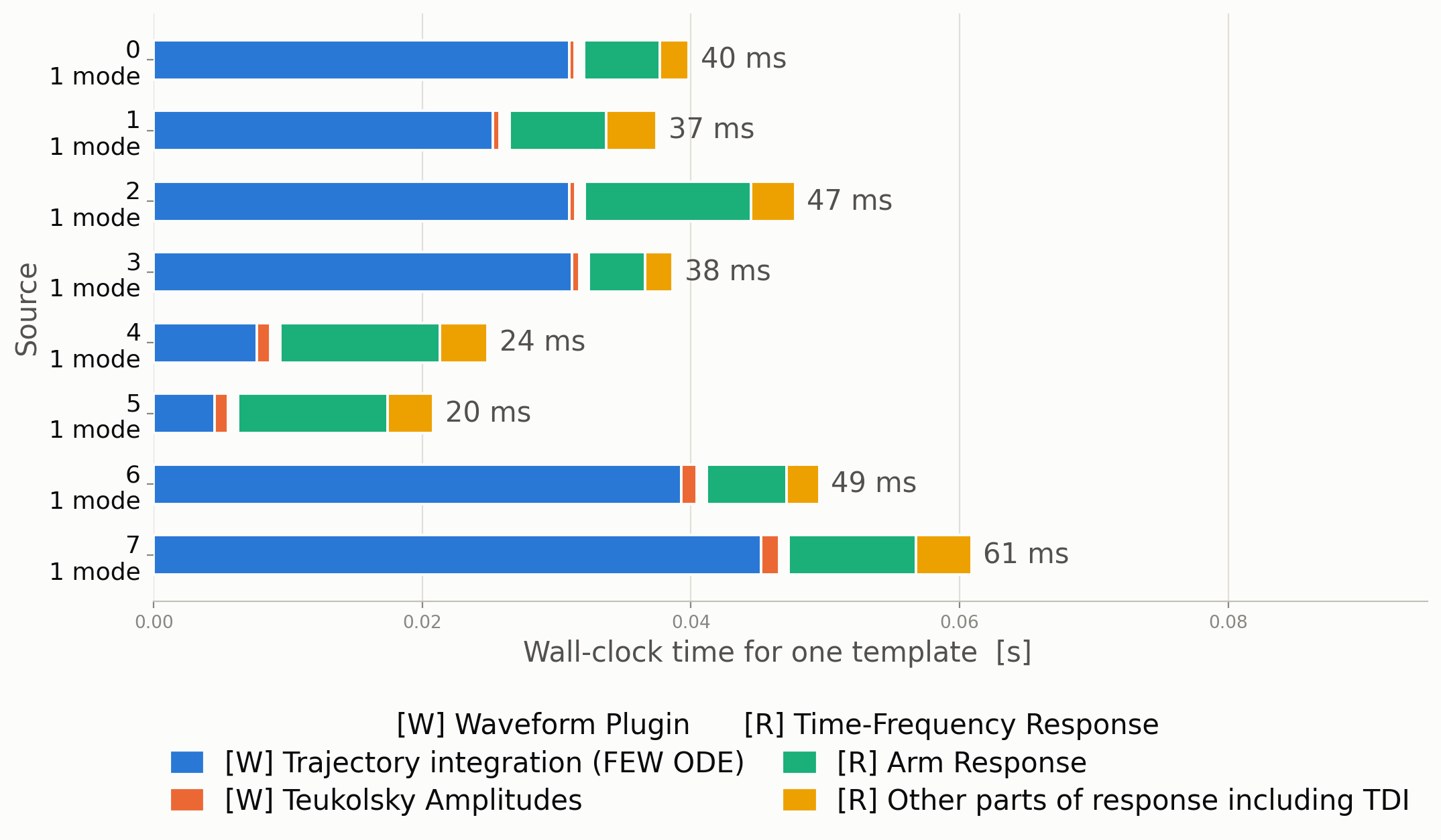}\\
    \end{minipage}
    \\
    \begin{minipage}[t]{0.8\textwidth}
        \centering
        \includegraphics[width=\linewidth]{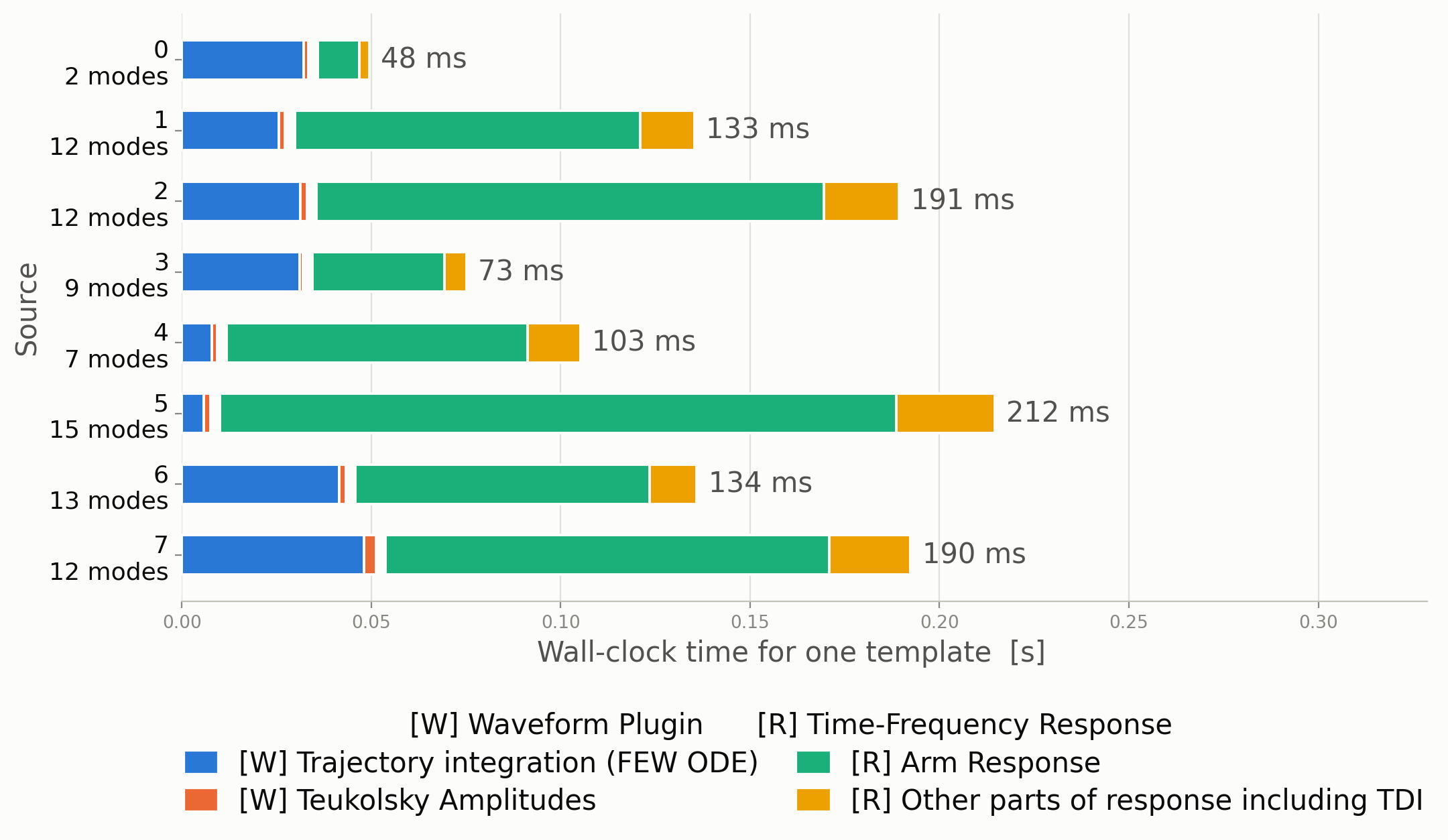}\\
    \end{minipage}
    \caption{Timing benchmarks of two types of templates. The upper panel represents the cost of one template carrying a single harmonic per source, and the bottom panel illustrates the cost of one template carrying retained harmonics discussed in Sec. \ref{subsec:sparse-mode-truncation} per source
    }
    \label{fig:cost_breakdown}
\end{figure*}

In order to separate the fixed overhead from the per-mode effort and provide the number that a single harmonic source can read off directly, the upper panel of Fig.~\ref{fig:cost_breakdown} represents one harmonic per source. The mode count is thus the same for every source, and the response cost differs between sources mainly through their observed span, i.e., the number of analysis windows.  The entire time-frequency response block accounts for 6–16~ms, i.e., 16–72\% of the total of 21–63 ms, because of the different plunge times of the sources reported in Table \ref{tab:plunge_timing}. Six of the eight sources plunge inside the TDI stream duration, resulting in a modelled span of 256 to 730 days.
This includes the arm response, which involves a chirp kernel and is represented by the green color of each bar for each source. The other components of the response, which are represented by the orange color of each bar for each source, are TDI timing plus the duplicate pixel merge when the modes cross each other, and spline build over window centers, etc. The FEW trajectory integration makes up the remaining portion, which at one harmonic accounts for 22\%–82\% of the entire template.
The time-frequency response cost in green and orange is therefore representative of any source described by a single harmonic, such as a galactic binary, analyzed with the same window configuration, duration, and sparse coverage settings (as specified in Section~\ref{subsec:Analyt_model}), using a second-generation TDI AET basis. The trajectory and amplitude column is unique to the EMRI inspiral and does not migrate for other sources.

The bottom panel of Fig.~\ref{fig:cost_breakdown} shows totals ranging from 48 ms for the two-harmonic source to 212 ms for the most harmonic-rich source using the retained dominant mode sets of Sec. \ref{subsec:sparse-mode-truncation}. The response now takes between 14 and 204~ms, as for the multiple-harmonic case the response computation scales as $N_{\rm modes} \times N_{\rm window}$. The number of analysis windows depends on the source: with 24-h windows, it is equal to min$(t_\mathrm{plunge}, 730.5 d)$, expressed in days (Table \ref{tab:plunge_timing}). Sources 2, 6 and 7, which retain 12, 13 and 12 harmonics, have response costs of 154, 90 and 139 ms over 712, 428 and 666 windows, since they plunge after $711.8$, $427.1$ and $665.7$ days; source~2 is the most costly of the three because it carries as many harmonics as source~7 over $46$ more windows, while source~6, with one more harmonic, has the fewest windows. The cost of a template, therefore, splits into three main parts that differ in how often they are computed. The trajectory integration (blue in Fig.~\ref{fig:cost_breakdown}) is done once per template, whatever the mode list. The configuration of the response (sky position, antenna patterns, light-travel times, and the splines over window centers) is computed once per analysis window and shared by all harmonics. Each retained harmonic then adds its own six-link arm response and analytic chirp kernel on the $2\Delta D+1$ stored bins of every window, together with its share of the pixel merge and the TDI. The Teukolsky amplitudes (red) are also evaluated for each retained harmonic, once per template along the trajectory.

On a CPU-only laptop with \texttt{FEW 2.0.0}, all timings are wall-clock and single-threaded. In order to assess a newly evaluated template, the production-realistic setting for a sampler step in each figure is the median of five timed repeats after a discarded warm-up, with the intrinsic parameters changed in between repeats. The timings above are those of \texttt{tfwaves} alone. Appendix~\ref{app:gpu-response} compares its response with that of the fiducial model computed in the time domain, with \texttt{fastlisaresponse} \cite{Katz_2022} and an STFT run on an NVIDIA A100 GPU.

\begin{table}[htbp]
    \centering
    \begin{tabular}{ccc}
        \toprule
        Source &
        Retained Harmonics &
        Plunge Time (days)\\
        \midrule
        0 & 2 & 346.9 \\
        1 & 12 & 518.3 \\
        2 & 12 & 711.8 \\
        3 & 9 & 256.0 \\
        4 & 7 & $>$731.5 \\
        5 & 15 & $>$731.5 \\
        6 & 13 & 427.1 \\
        7 & 12 & 665.7 \\
    \bottomrule
    \end{tabular}%
    \caption{Plunge Timing and number of retained harmonics of the different sources, with the exception of sources 4 and 5, which do not plunge during the observation time.}
    \label{tab:plunge_timing}
\end{table}

\subsection{\label{subsec:PE}Parameter estimation of Mojito Light dataset}
We perform parameter estimation to test the accuracy of the model more stringently than the overlap; it shows whether the residual model error biases the recovered parameters relative to their statistical uncertainties, which a single overlap value cannot reveal. We obtain the posteriors by performing Bayesian parameter estimation using the \texttt{Eryn} \cite{Karnesis:2023ras,michael_katz_2023_7705496,2013PASP..125..306F} MCMC ensemble sampler, which uses a StretchMove proposal. To propose the new positions, it uses the positions of the other walkers, making it affine-invariant. Since new positions are drawn along lines joining pairs of walkers, the walkers must not coincide; the aim is to validate the model; we start them at the injection parameters with a small random perturbation, so that the ensemble spans the parameter space. Out of fourteen parameters of an EMRI, twelve have been sampled in the analysis, and the priors of those parameters are summarized in Table \ref{tab:prior_ranges}, holding the inclination parameter to $\pm$ 1 and the initial polar phase $\Phi_{\theta0}$ fixed for equatorial orbits. We consider priors to be uniform with small fractional boxes around the injected values for the intrinsic parameters and the luminosity distance, and the entire range for the angles and phases. For the likelihood evaluation in Eq. \ref{eq:loglike}, we employ the $AET$ TDI basis. The inner product it utilises, denoted by Eq. \ref{eq:inner_diag},
weights each channel by the diagonal of the inverse of the time-averaged noise covariance of the Mojito Light dataset, $w_c=[\mathbf C^{-1}]_{cc}$ (Sec.~\ref{subsec:Bayes}).
We sample and report the sky position as the ecliptic colatitude $\theta_S$ and longitude $\phi_S$ (Table \ref{tab:cat_params}) while the response is governed by equatorial declination and right ascension.

\begin{figure*}[htbp]
    \centering
    \includegraphics[scale=0.50]
    {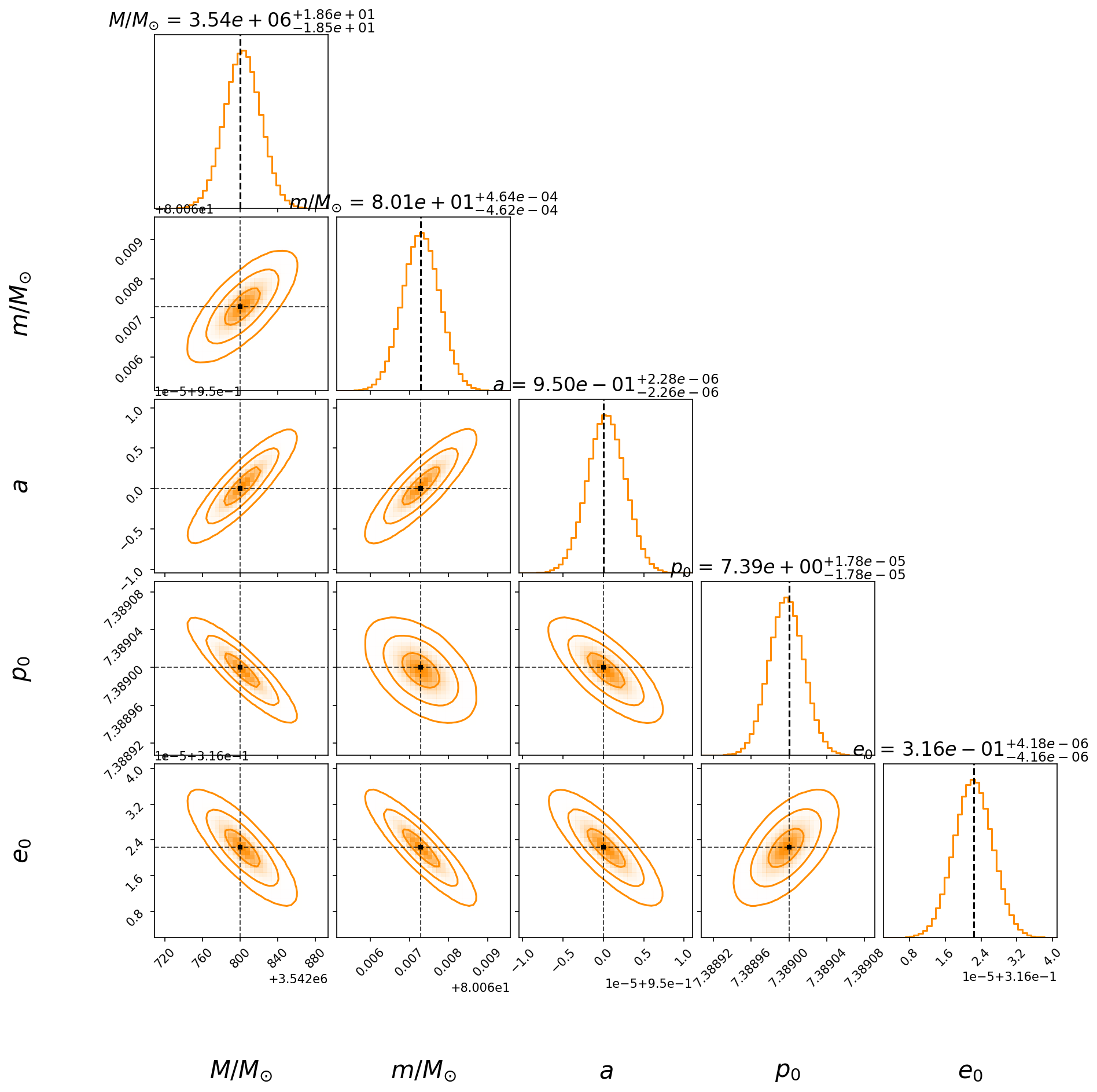}
    \caption{%
    Corner plot of posterior distributions of the intrinsic parameters of source 2 for noiseless data. Table \ref{tab:cat_params} provides the parameters. The orange contours enclose $39.3\%$, $86.5\%$ and $98.9\%$ of the posterior samples, i.e.\ the $1\sigma$, $2\sigma$ and $3\sigma$ levels of a two-dimensional Gaussian, whereas the black dashed lines represent the injected parameter values. The titles give the median and the $68\%$ credible interval of each one-dimensional marginal. Fig.~\ref{fig:12D-corner} with all the parameters is included in Appendix \ref{app:12D-posterior}.
    }
    \label{fig:5D-corner}
\end{figure*}

We find that the intrinsic parameters are recovered for every source. In all eight runs the injected $M$, $m$, $a$, $p_0$ and $e_0$ lie inside the $68\%$ credible interval. The corner plot of source~2 (Fig.~\ref{fig:5D-corner}) shows the typical structure of the posterior, in which intrinsic parameters are strongly correlated, most of all $M$ with $p_0$, $m$ with $e_0$, and $M$ with $a$. For six of the eight sources, $M$, $a$ and $p_0$ are almost perfectly correlated, so that the posterior is close to a one-dimensional ridge along which the three parameters change together. The ridge is the direction that leaves the orbital frequencies at the start of the observation unchanged. The phase of every harmonic is set by the azimuthal and radial frequencies of the Kerr geodesic, $f_\phi$ and $f_r$, which scale as $1/M$ and depend on $p_0$ and, through frame dragging, on $a$; a change of $M$ can therefore be compensated by changes of $p_0$ and $a$ that keep the initial $f_\phi$ and $f_r$ fixed, and these two constraints on three parameters leave one free direction. Evaluated on the posterior samples of these six sources, the initial $f_\phi$ and $f_r$ indeed vary by a considerably smaller fraction of their values than $M$ does.

\begin{figure*}[htbp]
    \centering
    \includegraphics[width=0.9\textwidth]{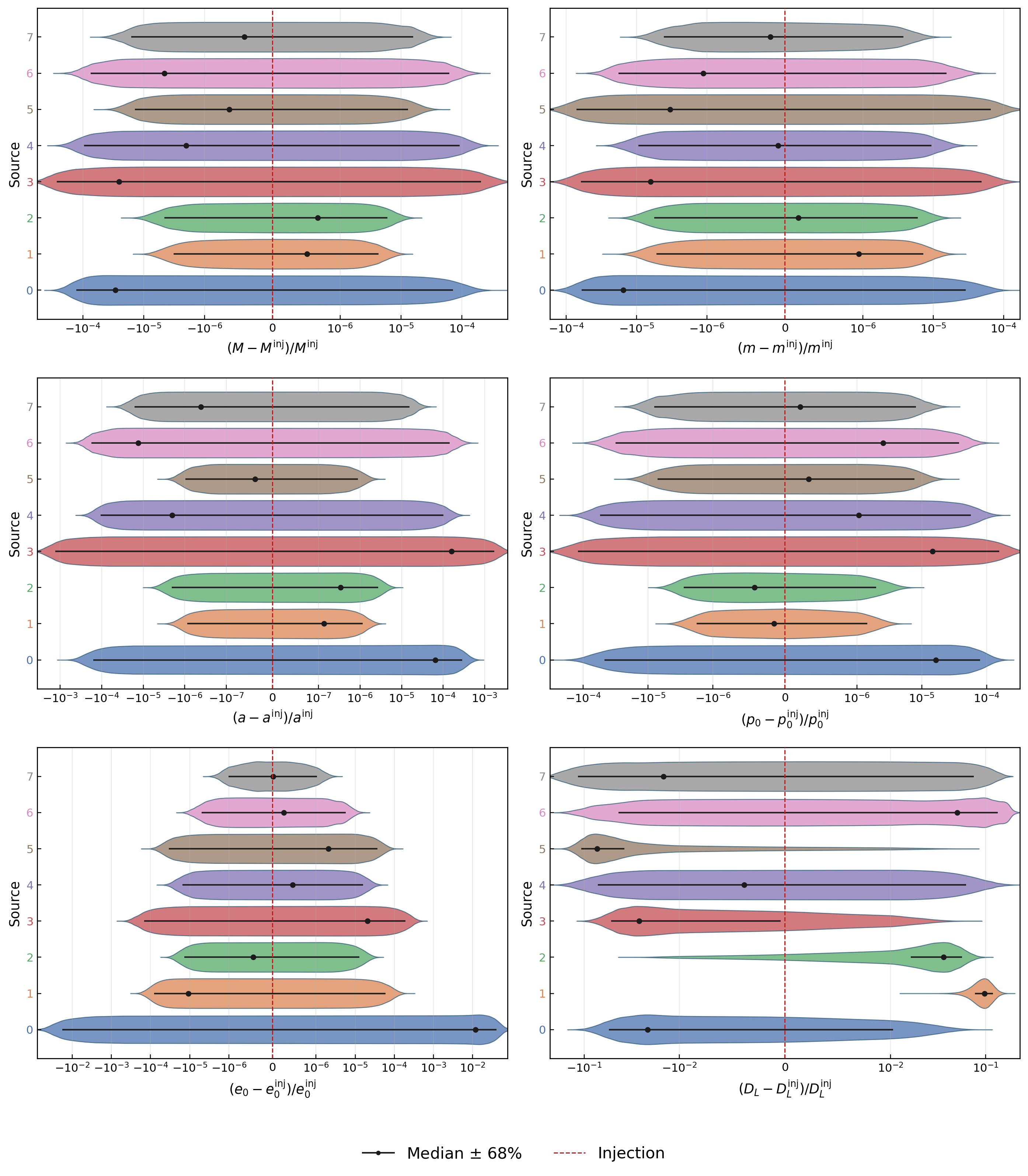}
    \caption{One-dimensional posterior summaries for intrinsic parameters and luminosity distance across all eight Mojito Light EMRI sources. The red vertical dashed lines show the injections.}
    \label{fig:violin}
\end{figure*}

Comparisons of the one-dimensional posteriors across all sources are shown in Fig.~\ref{fig:violin}. For every source the injected intrinsic parameters lie within the 68\% credible interval, and at 90\% credibility $M$, $m$ and $p_0$ are recovered within 0.04\% of their injected values, the spin within
0.25\% and the eccentricity within 0.03\%; source~3 is the least precisely measured in $M$, $a$ and $p_0$, and sources~1 and~2 are among the most precisely measured.
Sources~1 and~2 are the two sources whose posterior does not reduce to the ridge described above: their $M$, $a$ and $p_0$ are clearly less correlated than those of the other six, so that $M$ drifts less far along the ridge. The most precisely measured sources are thus the least degenerate ones, and source~3, the least precise, has the most degenerate posterior; the degeneracy is not the only factor, however, as how tightly $M$ is constrained at fixed $a$ and $p_0$ also differs from source to source. The eccentricity is measured equally well, except for the nearly circular source~0, whose eccentricity is known only to a few per cent.

The luminosity distance is the least precisely measured of these parameters, with relative uncertainties of several per cent, and it is where the residual error of the model appears. The injected distance lies outside the $90\%$ credible interval for sources~1, 2 and~5, and outside the $68\%$ interval for source~3. Because the amplitude of every harmonic scales as $1/d_L$, a model that is louder or quieter than the data is compensated by a larger or smaller distance. The distance is overestimated for the two sources whose model is louder than the data in Table~\ref{tab:emri_validation} (sources~1 and~2) and underestimated for all other six whose model is quieter (sources~0, 3, 4, 5 and~7).

\begin{figure*}[htbp]
    \centering
    \includegraphics[width=.9\textwidth]{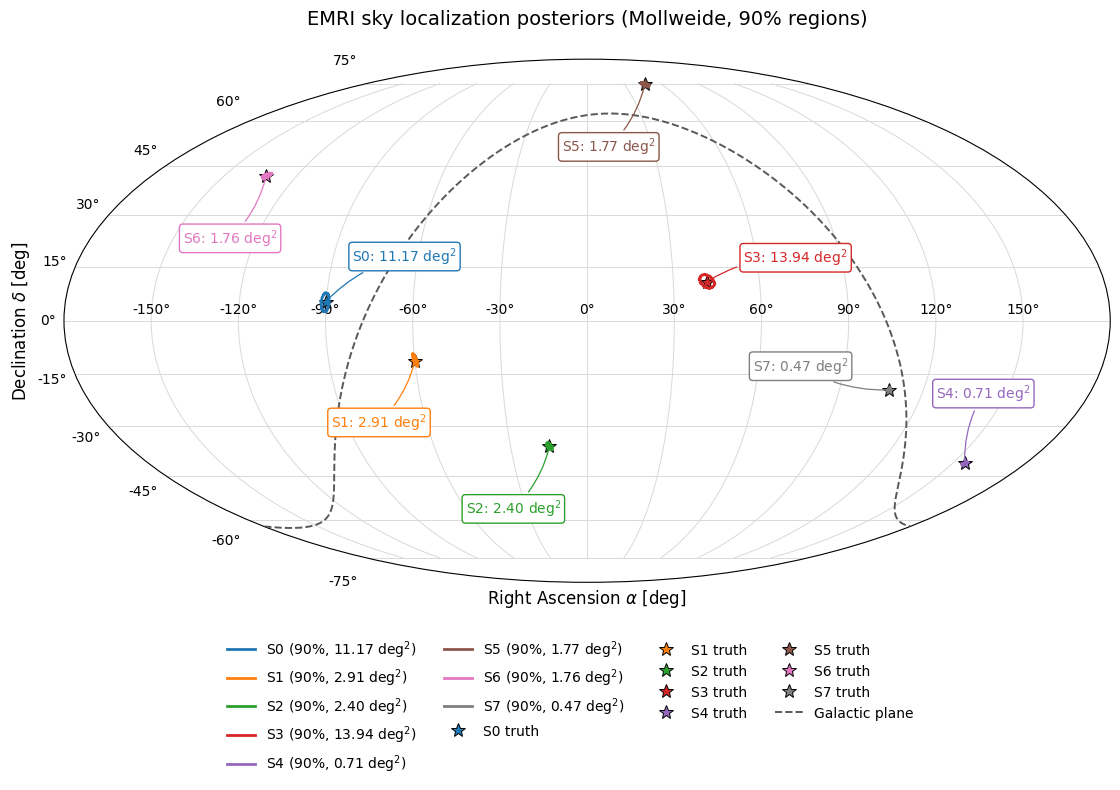}
    \caption{Sky-localization posteriors for the eight Mojito Light EMRI sources in noiseless data.}
    \label{fig:skymap}
\end{figure*}

The sky position in Fig.~\ref{fig:skymap} is recovered well for every source. The $90\%$ credible sky areas range from below one square degree (sources~4 and~7) to more than ten square degrees (sources~0 and~3), and the posterior median position lies within about ten arcminutes of the injection. The two largest areas belong to the two sources that plunge earliest described in Table~\ref{tab:plunge_timing}, sources~3 and~0, which sample the least of the yearly motion of the constellation.

\begin{table}[htbp]
    \centering
    \begin{tabular}{cc}
        \toprule
        Parameter &
        Prior range  \\
        \midrule
        $M\,(M_\odot)$ & $[0.90 \times M_{inj},1.10 \times M_{inj}]$ \\
        $m$ & $[0.90 \times m_{inj},1.10 \times m_{inj}]$ \\
        $a$ & $[0.90 \times a,1.10 \times a]$ \\
        $p_0$ & $[0.90 \times p_0,1.10 \times p_0]$ \\
        $e_0$  & $[0.90 \times e_0,1.10 \times e_0]$ \\
        $d_L\,(\mathrm{Gpc})$ & $[0.88 \times d_L,1.12 \times d_L]$ \\
        $\theta_S$ & $[0,\pi]$ \\
        $\phi_S$ & $[0,2\pi]$ \\
        $\theta_K$ & $[0,\pi]$ \\
        $\phi_K$ & $[0,2\pi]$ \\
        $\Phi_{\phi0}$ & $[0,2\pi]$ \\
        $\Phi_{r0}$ & $[0,2\pi]$ \\
        \bottomrule
    \end{tabular}%
    \caption{Prior ranges for sampled parameters}
    \label{tab:prior_ranges}
\end{table}

\section{\label{sec:conclusion}Conclusions}
The main result of this work is a fast EMRI template, computed directly in the time-frequency plane together with the LISA TDI response. The speed comes from the time-frequency approximations. The STFT of each harmonic is evaluated analytically from its amplitude and phase trajectories, and the response is applied only to the pixels occupied by the retained harmonics, so that the cost grows with the number of these pixels. On a single CPU core, one template carrying the retained harmonics of a Mojito Light source costs $48$ to $212$~ms; of this, the trajectory integration, done once per template whatever the number of harmonics, takes $6$ to $48$~ms. This speed costs little accuracy. The model reproduces the noiseless data of the eight Mojito Light sources to overlaps above $96\%$ (Table~\ref{tab:emri_validation}), and Bayesian inference with the \texttt{Eryn} ensemble sampler recovers the injected intrinsic parameters within their $68\%$ credible intervals and the sky position of every source; the residual error of the model appears mainly in the luminosity distance (Sec.~\ref{subsec:PE}).

We have derived an analytical closed-form short-time Fourier transform of the LISA response for waveforms supplied in the time domain as a sum of amplitude--phase harmonics. The construction turns on one choice. Each harmonic's phase is
expanded about the center of every time window, whereas frequency-domain amplitude--phase templates in {\cite{Servignat2026}} expand each Fourier phase about the analysis frequency. Every windowed integral then
reduces to the Fresnel moments $J_0$ and $J_1$ represented by Eqs. \eqref{eq:K0_J0_def} and \eqref{eq:K1_J1_def}, which are available in closed form.

The representation is sparse. Each harmonic occupies $\pm \Delta{D}$ frequency bins about its instantaneous frequency in each time bin, and the TDI recombination acts pixel-wise at fixed $(\tau,f)$, so the support is not affected by the response, and the likelihood is evaluated only on the stored pixels. The two conditions under which that absorption is legitimate, given by condition \eqref{eq:tdi_condition}, depend on the track bandwidth and the harmonic chirp rate. The accuracy of the representation at the working point is therefore set by $\Delta{D}$ and window duration jointly.

Harmonic content is truncated by a uniform criterion --- one mode
selection threshold $\epsilon = 10^{-2}$ \cite{Chapman_Bird_2025} for the entire catalogue, followed by
retention of the harmonics contributing more than $1\%$ of
$\mathrm{SNR}^2_{\rm full}$ .
The size of a set is governed by two independent properties of the orbit: eccentricity sets the width of the $n$-comb, while how relativistic the orbit is sets the width of the $\ell m$ ladder, and the most demanding source is the one that is broad on both.

Beyond approximations of the waveform itself, we adopted several simplifications in this work.
First, the mode set is fixed before sampling, although the correct approach in practice would be to adaptively determine what harmonics contribute mostly, unless a prior search stage can determine the optimal number of modes.
Second, all timings reported in this paper are CPU-only for \texttt{tfwaves}, although the \texttt{FEW} package itself and state-of-the-art time-domain LISA response packages leverage GPU acceleration~\cite{Katz_2022,garcia_quiros_gpu_2025} (\ref{app:gpu-response}). The aim was to emphasize gains provided by mathematical approximations as opposed to what can be gained thanks to hardware, but the next stage is to investigate possible GPU parallelization of the mode responses.
Third, we adopted the rectangular window because it makes every integral above elementary. However, it has the slowest sidelobe decay of any usual choice. A tapered window, such as a Tukey window, would reduce spectral leakage while keeping the integrals in closed form.
Fourth, the data we analysed are signal-only. Therefore, inference on noisy data is the necessary next validation.

The framework built here could also be extended to the search problem, which is the direction we intend to take.  The time-frequency EMRI model of this kind is included alongside the other source classes in the current development of the Gee-Moo global-fit pipeline~\cite{Deng2025}.

\section*{Data availability statement}
The time-frequency model is implemented in the open-source package \texttt{tfwaves}, available at~\url{https://gitlab.in2p3.fr/lisa-apc/tfwaves}, which takes the waveform content from the public package \texttt{FEW}~\cite{Chapman_Bird_2025, PhysRevD.104.064047, Chua_2021, speri_fast_2024} available at~\url{https://github.com/BlackHolePerturbationToolkit/FastEMRIWaveforms}, and the posteriors were sampled with the public package \texttt{Eryn}~\cite{Karnesis:2023ras,michael_katz_2023_7705496}~\url{https://github.com/lisa-analysis-tools/Eryn}. The plots of the present manuscript were generated
using \texttt{tfwaves} version 1.0.0. All the data that support the findings of this paper are available upon reasonable request from the authors.

\begin{acknowledgements}
The authors acknowledge financial support from the Centre national d’études spatiales (CNES), France (ROR: https://ror.org/04h1h0y33), in the context of the LISA space mission.
SG acknowledges financial support from the Université Paris Cité - National University of Singapore (Paris-NUS) doctoral fellowship, Paris-NUS research grant 2024-01-RESEARCH/UPCité-NUS (IdEx code ANR-18-IDEX-0001).
SG thanks Stanislav Babak, the APC LISA data analysis team, and Lorenzo Speri for fruitful discussions and suggestions. SG also thanks the astrophysics group of NUS, and the organizers and participants of the EMRI Search and Inference LISA Global Fit workshops, Part~I in Paris and Part~II in Singapore, for fostering fruitful discussions. This research project is supported by the Ministry of Education (MOE), Singapore, under its Academic Research Fund Tier 2 (Award AY260202LQ8Q7). Any opinions, findings, conclusions, or recommendations expressed in this material are those of the author(s) and do not reflect the views of the MOE.

This material is based upon work carried out within the LISA science ground segment distributed data processing center (DDPC). The authors gratefully acknowledge the DDPC for scientific input, technical support, software, datasets (Mojito Light), and dedicated computing resources (the TREX computing cluster at CNES).

The authors declare the use of Claude Code in the research and writing of the manuscript. All generated code and text have been carefully reviewed.
\end{acknowledgements}
\appendix
\section{Expression of $h_+$ and $h_\times$ in the source and SSB frame}
\label{app:h+hx}
First, let us break down the strain observables using spin-weighted spherical harmonics as:
\begin{align}
\label{eq:source-strain}
    h(t) & =h_+(t) - ih_\times(t) \nonumber \\
    & =\sum_{\ell m} h_{\ell m}(t)_{-2}Y_{\ell m}(\theta, \phi)
\end{align}
It is implied by this term that, in the time domain,
\begin{equation}
    h_+(t) = \Re(h(t)) ~\text{and}~ h_\times(t) = -\Im(h(t))
\end{equation}
We can therefore express the $h_{+/\times}$ as
\begin{align}
\label{eq:h-to-polarizations}
    h_+(t) & = \frac{1}{2}\left[h(t)^{\ast} + h(t) \right] ; \\
    h_\times(t) & = \frac{1}{2i}\left[h(t)^{\ast} - h(t) \right],
\end{align}
Further stretching it using the symmetry and spherical harmonics, we obtain:
\begin{align}
    h_+(t) & = \sum_{\ell m}K_{\ell m}^+ h_{\ell m}^{+} \\
    h_\times(t) & =  \sum_{\ell m}K_{\ell m}^{\times} h_{\ell m}^{\times}
\end{align}
where
\begin{align}
\label{eq:harm_amp_fac}
    K_{\ell m}^+ =
\frac12 \left(Y_{\ell m} + (-1)^\ell Y_{\ell,-m}^*\right) \; ; \\
    K_{\ell m }^\times =
\frac{i}{2}
\left(
Y_{\ell m}
-
(-1)^\ell Y_{\ell,-m}^*
\right),
\end{align}
and
\begin{align}
     h_{\ell m}^+(t) & = \mathcal{A}_{\ell m}^+(t)e^{-i\Phi^+(t)} ; \\
      h_{\ell m}^\times(t) & = \mathcal{A}_{\ell m}^{\times}(t)e^{-i\Phi^{\times}(t)},
\end{align}
where we defined
\begin{equation}
    \Phi^+(t)=\Phi^\times(t) = \Phi(t),
\end{equation}
The final form of the waveform in the source-frame is then
\begin{equation}
   h(t)
=
\sum_{\ell m }
\left(
K_{\ell m}^+
-
iK_{\ell m}^\times
\right)
\mathcal{A}_{\ell m}(t)
e^{-i\Phi(t)}.
\end{equation}
Eq.~\eqref{eq:h_ssb} provides the transformation from the source frame to the SSB frame and yields the following formulas:
\begin{align}
    h_+^\mathrm{SSB}(t) = \sum_{\ell, m>0}2\Re\left[\mathcal{K}_{\ell m}^+ \mathcal{A}_{\ell m}(t)e^{-i\Phi(t)}\right]
    \label{eq:gen-ssb-strain-plus}\\
    h_\times^\mathrm{SSB}(t) = \sum_{\ell, m>0}2\Re\left[\mathcal{K}_{\ell m}^\times \mathcal{A}_{\ell m }(t)e^{-i\Phi(t)}\right]
    \label{eq:gen-ssb-strain}
\end{align}
where $\mathcal{K}_{\ell m}^{+/\times}$ can be defined as
\begin{equation}
    \mathcal{K}_{\ell m}^+ = \frac12\left[\left(K_{\ell m}^+-iK_{\ell m}^\times\right)e^{-2i\psi}+\left({K_{\ell m}^+}+i{K_{\ell m}^\times}\right) e^{2i\psi}\right]
\end{equation}
and
\begin{equation}
    \mathcal{K}_{\ell m}^\times = \frac{i}{2}\left[\left(K_{\ell m}^+-iK_{\ell m}^\times\right)e^{-2i\psi}-\left({K_{\ell m}^+}+i{K_{\ell m}^\times}\right) e^{2i\psi}\right],
\end{equation}
In the specific case of EMRI, which has radial phase, Eqs.~\ref{eq:gen-ssb-strain-plus} and ~\ref{eq:gen-ssb-strain} become
\begin{align}
    h_+^\mathrm{SSB}(t) = \frac{\mu}{d_{L}}\sum_{\ell, m>0, n>0}2\Re\left[\mathcal{K}_{\ell m}^+ \mathcal{A}_{\ell m n}(t)e^{-i\Phi_{mn}(t)}\right] \\
    h_\times^\mathrm{SSB}(t) = \frac{\mu}{d_{L}}\sum_{\ell, m>0, n>0}2\Re\left[\mathcal{K}_{\ell m}^\times \mathcal{A}_{\ell m n}(t)e^{-i\Phi_{mn}(t)}\right]
\end{align}

\section{\label{app:gpu-response}Response of \texttt{tfwaves} against a time-domain response on a GPU}
This appendix compares the cost of the response of \texttt{tfwaves} with that of the response of the fiducial model that the sparse template approximates, computed in the time domain on a GPU (\texttt{fastlisaresponse} \cite{Katz_2022}). For the fiducial model, the \texttt{FEW} strain, with one harmonic per source or the retained harmonics of Sec.~\ref{subsec:sparse-mode-truncation} and their $(l,-m,-n)$ partners, is sampled at the model sampling time $\Delta t$ of the source ($10$~s for sources~0 to~5, $5$~s for source~6 and $2.5$~s for source~7). \texttt{fastlisaresponse}~\cite{Katz_2022} projects it onto the six links and combines the projections into second-generation TDI $AET$, and an STFT on the same $24$-h windows as \texttt{tfwaves} yields the dense TF plane of $N_f N_\tau$ pixels. These three steps run on an NVIDIA A100 GPU. The response of \texttt{tfwaves}, i.e. the analytic chirp kernels, and the six-link arm response on the $2\Delta D+1$ stored bins of each window, the pixel merge, and the TDI run on one laptop CPU thread.

\begin{figure*}[htbp]
    \centering
    \begin{minipage}[t]{0.8\textwidth}
        \centering
        \includegraphics[width=1.0\linewidth]{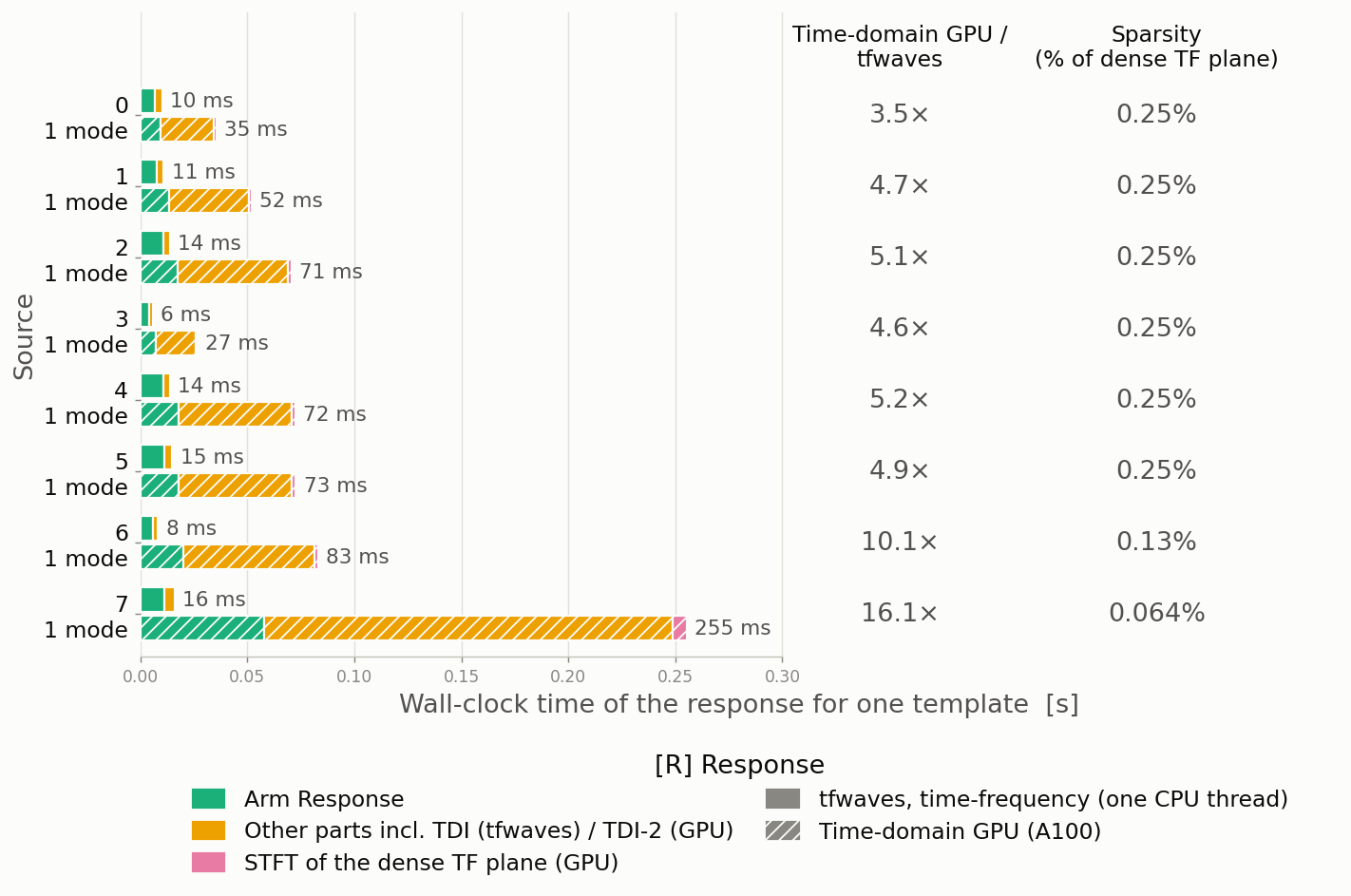}\\
    \end{minipage}
    \\
    \begin{minipage}[t]{0.8\textwidth}
        \centering
        \includegraphics[width=1.0\linewidth]{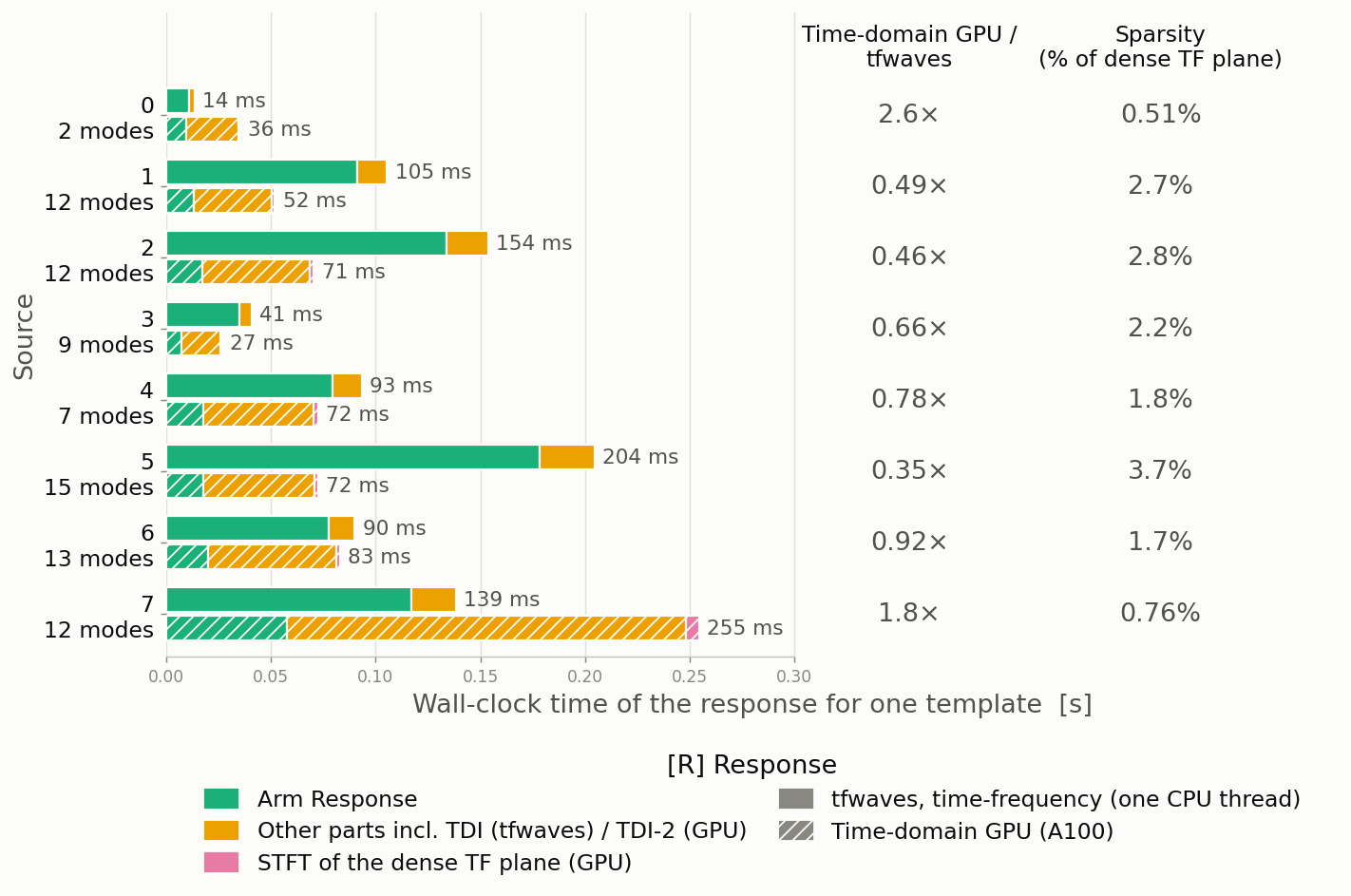}\\
    \end{minipage}
        \caption{Wall-clock time of the response for one template, with one harmonic per source (top) and with the retained harmonics of Sec.~\ref{subsec:sparse-mode-truncation} (bottom). Solid bars show \texttt{tfwaves} on one laptop CPU thread, split into the arm response (green) and the other parts of the response, including the TDI (amber). Hatched bars show the time-domain response (\texttt{fastlisaresponse}) of the fiducial model on an NVIDIA A100 GPU, split into the projections onto the six links (green), the second-generation TDI $AET$ (amber) and the STFT of the dense TF plane (pink). The first column gives the time on the GPU divided by that of \texttt{tfwaves} (above $1$, \texttt{tfwaves} is faster), and the second the fraction $N_{\rm pix}/(N_f N_\tau)$ of the dense TF plane covered by the \texttt{tfwaves} support.}
    \label{fig:response_gpu}
\end{figure*}

Figure~\ref{fig:response_gpu} shows the two responses for one harmonic per source (top) and for the retained harmonics (bottom). The time-domain response acts on the summed strain, so that its cost is set by the number of samples, i.e.\ by the modelled span and the sampling time, and not by the number of harmonics. It takes $27$ to $255$~ms with the retained harmonics as with one harmonic, the two differing by at most $0.45$~ms, and $69\%$ to $75\%$ of it goes to the TDI computation. Source~7, sampled at $2.5$~s, has the most samples and is the most expensive. The response of \texttt{tfwaves} instead grows with the number of harmonics and of windows. With one harmonic, it takes $6$ to $16$~ms, and is 3.5 to 16 times faster than the time-domain response on the GPU. With the retained harmonics, it takes $14$ to $204$~ms. It remains faster for sources~0 and~7, whose supports cover $0.51\%$ and $0.76\%$ of the dense plane, by factors of $2.6$ and $1.8$, and is $1.1$ to $2.8$ times slower for the six other sources, whose supports cover $1.7\%$ to $3.7\%$.

The two responses scale with different pixel counts. The time-domain response spends $22$ to $24$~ns per pixel of the dense TF plane on the GPU, whereas \texttt{tfwaves} spends $1.5$ to $1.8\,\mu$s per stored pixel on one CPU thread with the retained harmonics, and $1.7$ to $2.7\,\mu$s with one harmonic. Crudely, \texttt{tfwaves} is therefore the faster of the two as long as its support covers less than the ratio of these costs, i.e.\ $1.3\%$ to $1.5\%$ of the dense plane with the retained harmonics and $0.88\%$ to $1.3\%$ with one harmonic, depending on the source. By Eq.~\eqref{eq:support}, the support covers at most a fraction $(2\Delta D+1)N_{\rm modes}/N_f$ of the plane, where $N_f=T/(2\Delta t)+1$ is the number of frequency bins up to the Nyquist frequency of the model sampling, so that it grows with the number of harmonics and shrinks with a finer sampling. With one harmonic, it stays well below the break-even fraction for every source. With the retained harmonics, it stays below it for sources~0 and~7 and exceeds it for the six other sources, in line with the first column of Fig.~\ref{fig:response_gpu}. On a single CPU thread, \texttt{tfwaves} is thus faster than the time-domain response on an A100 GPU for every source with one harmonic and for sources~0 and~7 with the retained harmonics, and at most $2.8$ times slower for the six other sources. Since one CPU thread is already competitive with an A100 GPU in this comparison, and the response of \texttt{tfwaves} is evaluated in closed form pixel by pixel, we expect a GPU implementation of \texttt{tfwaves} to reduce its cost further, which we leave to future work.

\section{Posteriors}
\label{app:12D-posterior}
\begin{figure*}[htbp]
    \centering
    \includegraphics[width=\textwidth]{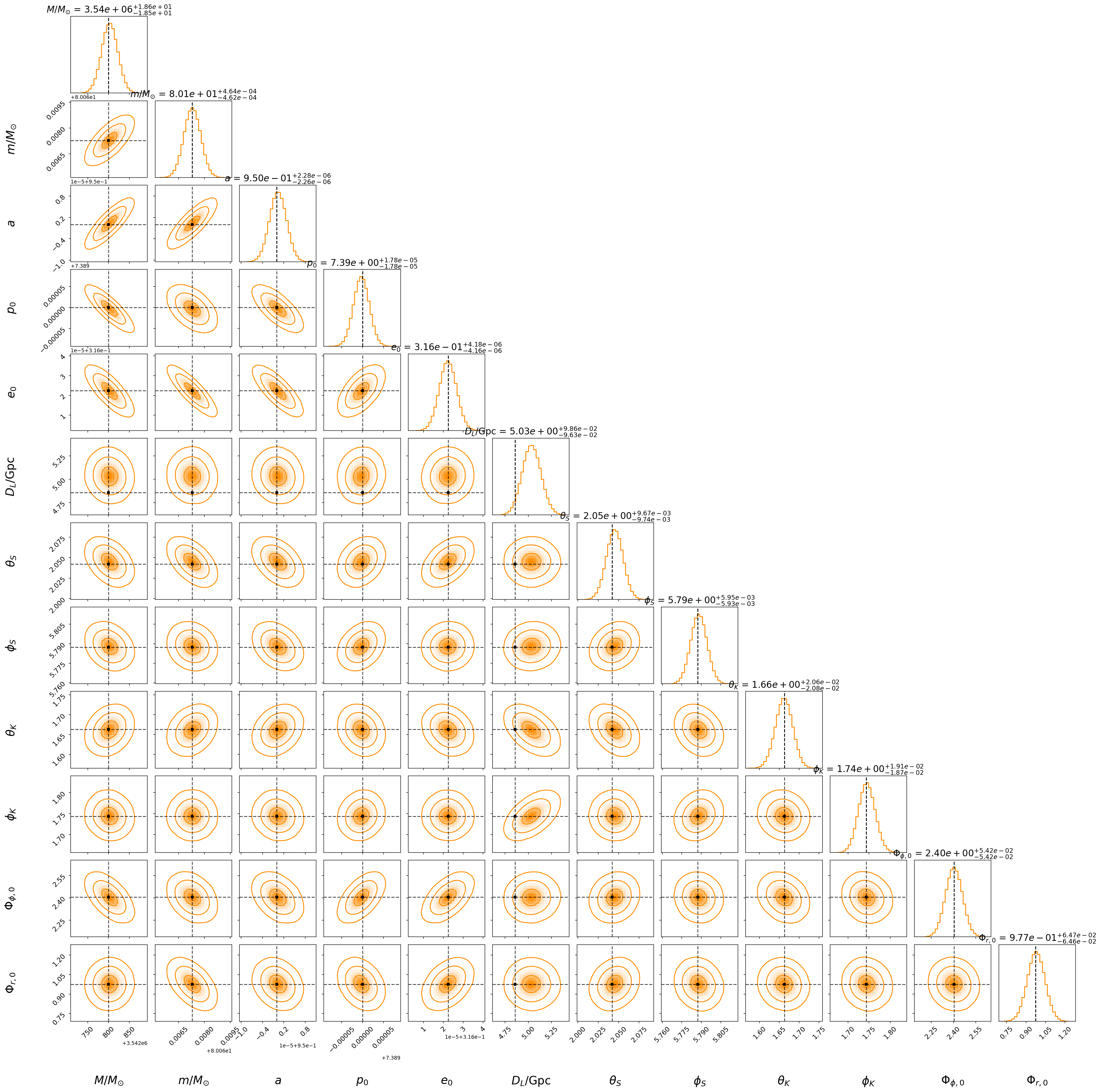}
    \caption{%
        Corner plot of posterior distributions for noiseless data of source 2 with the parameters given in the Table \ref{tab:cat_params}. The injected parameter values are shown by the black dashed lines, while the orange contours enclose $39.3\%$, $86.5\%$ and $98.9\%$ of the posterior samples, i.e.\ the $1\sigma$, $2\sigma$ and $3\sigma$ levels of a two-dimensional Gaussian. The titles give the median and the $68\%$ credible interval of each one-dimensional marginal.
    }
    \label{fig:12D-corner}
\end{figure*}

The complete posterior distributions of the samples covered in the findings are presented. The posterior distributions for every signal parameter that corresponds to the injection values given in Table \ref{tab:cat_params} are displayed in Fig.~\ref{fig:12D-corner}.

\bibliography{apssamp}%

\begin{thebibliography}{88}%
\makeatletter
\providecommand \@ifxundefined [1]{%
 \@ifx{#1\undefined}
}%
\providecommand \@ifnum [1]{%
 \ifnum #1\expandafter \@firstoftwo
 \else \expandafter \@secondoftwo
 \fi
}%
\providecommand \@ifx [1]{%
 \ifx #1\expandafter \@firstoftwo
 \else \expandafter \@secondoftwo
 \fi
}%
\providecommand \natexlab [1]{#1}%
\providecommand \enquote  [1]{``#1''}%
\providecommand \bibnamefont  [1]{#1}%
\providecommand \bibfnamefont [1]{#1}%
\providecommand \citenamefont [1]{#1}%
\providecommand \href@noop [0]{\@secondoftwo}%
\providecommand \href [0]{\begingroup \@sanitize@url \@href}%
\providecommand \@href[1]{\@@startlink{#1}\@@href}%
\providecommand \@@href[1]{\endgroup#1\@@endlink}%
\providecommand \@sanitize@url [0]{\catcode `\\12\catcode `\$12\catcode
  `\&12\catcode `\#12\catcode `\^12\catcode `\_12\catcode `\%12\relax}%
\providecommand \@@startlink[1]{}%
\providecommand \@@endlink[0]{}%
\providecommand \url  [0]{\begingroup\@sanitize@url \@url }%
\providecommand \@url [1]{\endgroup\@href {#1}{\urlprefix }}%
\providecommand \urlprefix  [0]{URL }%
\providecommand \Eprint [0]{\href }%
\providecommand \doibase [0]{https://doi.org/}%
\providecommand \selectlanguage [0]{\@gobble}%
\providecommand \bibinfo  [0]{\@secondoftwo}%
\providecommand \bibfield  [0]{\@secondoftwo}%
\providecommand \translation [1]{[#1]}%
\providecommand \BibitemOpen [0]{}%
\providecommand \bibitemStop [0]{}%
\providecommand \bibitemNoStop [0]{.\EOS\space}%
\providecommand \EOS [0]{\spacefactor3000\relax}%
\providecommand \BibitemShut  [1]{\csname bibitem#1\endcsname}%
\let\auto@bib@innerbib\@empty
\bibitem [{\citenamefont {Abbott}\ and\ \citenamefont
  {et~al.}(2019)}]{PhysRevX.9.031040}%
  \BibitemOpen
  \bibfield  {author} {\bibinfo {author} {\bibfnamefont {B.~P.}\ \bibnamefont
  {Abbott}}\ and\ \bibinfo {author} {\bibnamefont {et~al.}} (\bibinfo
  {collaboration} {LIGO Scientific Collaboration and Virgo Collaboration}),\
  }\bibfield  {title} {\bibinfo {title} {Gwtc-1: A gravitational-wave transient
  catalog of compact binary mergers observed by ligo and virgo during the first
  and second observing runs},\ }\href
  {https://doi.org/10.1103/PhysRevX.9.031040} {\bibfield  {journal} {\bibinfo
  {journal} {Phys. Rev. X}\ }\textbf {\bibinfo {volume} {9}},\ \bibinfo {pages}
  {031040} (\bibinfo {year} {2019})},\ \Eprint
  {https://arxiv.org/abs/1811.12907} {arXiv:1811.12907 [astro-ph.HE]}
  \BibitemShut {NoStop}%
\bibitem [{\citenamefont {Abbott}\ and\ \citenamefont
  {et~al.}(2020)}]{Abbott_2020}%
  \BibitemOpen
  \bibfield  {author} {\bibinfo {author} {\bibfnamefont {B.~P.}\ \bibnamefont
  {Abbott}}\ and\ \bibinfo {author} {\bibnamefont {et~al.}},\ }\bibfield
  {title} {\bibinfo {title} {Prospects for observing and localizing
  gravitational-wave transients with advanced ligo, advanced virgo and kagra},\
  }\bibfield  {journal} {\bibinfo  {journal} {Living Reviews in Relativity}\
  }\textbf {\bibinfo {volume} {23}},\ \href
  {https://doi.org/10.1007/s41114-020-00026-9} {10.1007/s41114-020-00026-9}
  (\bibinfo {year} {2020}),\ \Eprint {https://arxiv.org/abs/1304.0670}
  {arXiv:1304.0670 [gr-qc]} \BibitemShut {NoStop}%
\bibitem [{\citenamefont {Amaro-Seoane}\ \emph {et~al.}(2017)\citenamefont
  {Amaro-Seoane} \emph {et~al.}}]{AmaroSeoane2017}%
  \BibitemOpen
  \bibfield  {author} {\bibinfo {author} {\bibfnamefont {P.}~\bibnamefont
  {Amaro-Seoane}} \emph {et~al.},\ }\href@noop {} {\bibinfo {title} {Laser
  interferometer space antenna}} (\bibinfo {year} {2017}),\ \Eprint
  {https://arxiv.org/abs/1702.00786} {arXiv:1702.00786 [astro-ph.IM]}
  \BibitemShut {NoStop}%
\bibitem [{\citenamefont {Amaro-Seoane}\ \emph {et~al.}(2023)\citenamefont
  {Amaro-Seoane}, \citenamefont {Andrews}, \citenamefont {Arca~Sedda} \emph
  {et~al.}}]{AmaroSeoane2023}%
  \BibitemOpen
  \bibfield  {author} {\bibinfo {author} {\bibfnamefont {P.}~\bibnamefont
  {Amaro-Seoane}}, \bibinfo {author} {\bibfnamefont {J.}~\bibnamefont
  {Andrews}}, \bibinfo {author} {\bibfnamefont {M.}~\bibnamefont {Arca~Sedda}},
  \emph {et~al.},\ }\bibfield  {title} {\bibinfo {title} {Astrophysics with the
  laser interferometer space antenna},\ }\href
  {https://doi.org/10.1007/s41114-022-00041-y} {\bibfield  {journal} {\bibinfo
  {journal} {Living Rev.\ Rel.}\ }\textbf {\bibinfo {volume} {26}},\ \bibinfo
  {pages} {2} (\bibinfo {year} {2023})},\ \Eprint
  {https://arxiv.org/abs/2203.06016} {arXiv:2203.06016 [gr-qc]} \BibitemShut
  {NoStop}%
\bibitem [{\citenamefont {Babak}\ \emph {et~al.}(2017)\citenamefont {Babak},
  \citenamefont {Gair}, \citenamefont {Sesana}, \citenamefont {Barausse},
  \citenamefont {Sopuerta}, \citenamefont {Berry}, \citenamefont {Berti},
  \citenamefont {Amaro-Seoane}, \citenamefont {Petiteau},\ and\ \citenamefont
  {Klein}}]{babak_science_2017}%
  \BibitemOpen
  \bibfield  {author} {\bibinfo {author} {\bibfnamefont {S.}~\bibnamefont
  {Babak}}, \bibinfo {author} {\bibfnamefont {J.}~\bibnamefont {Gair}},
  \bibinfo {author} {\bibfnamefont {A.}~\bibnamefont {Sesana}}, \bibinfo
  {author} {\bibfnamefont {E.}~\bibnamefont {Barausse}}, \bibinfo {author}
  {\bibfnamefont {C.~F.}\ \bibnamefont {Sopuerta}}, \bibinfo {author}
  {\bibfnamefont {C.~P.~L.}\ \bibnamefont {Berry}}, \bibinfo {author}
  {\bibfnamefont {E.}~\bibnamefont {Berti}}, \bibinfo {author} {\bibfnamefont
  {P.}~\bibnamefont {Amaro-Seoane}}, \bibinfo {author} {\bibfnamefont
  {A.}~\bibnamefont {Petiteau}},\ and\ \bibinfo {author} {\bibfnamefont
  {A.}~\bibnamefont {Klein}},\ }\bibfield  {title} {\bibinfo {title} {Science
  with the space-based interferometer {LISA}. {V}. {Extreme} mass-ratio
  inspirals},\ }\href {https://doi.org/10.1103/PhysRevD.95.103012} {\bibfield
  {journal} {\bibinfo  {journal} {Phys. Rev. D}\ }\textbf {\bibinfo {volume}
  {95}},\ \bibinfo {pages} {103012} (\bibinfo {year} {2017})},\ \Eprint
  {https://arxiv.org/abs/1703.09722} {arXiv:1703.09722 [gr-qc]} \BibitemShut
  {NoStop}%
\bibitem [{\citenamefont
  {Amaro-Seoane}(2018)}]{amaro-seoane_relativistic_2018}%
  \BibitemOpen
  \bibfield  {author} {\bibinfo {author} {\bibfnamefont {P.}~\bibnamefont
  {Amaro-Seoane}},\ }\bibfield  {title} {\bibinfo {title} {Relativistic
  dynamics and extreme mass ratio inspirals},\ }\href
  {https://doi.org/10.1007/s41114-018-0013-8} {\bibfield  {journal} {\bibinfo
  {journal} {Living Reviews in Relativity}\ }\textbf {\bibinfo {volume} {21}},\
  \bibinfo {pages} {4} (\bibinfo {year} {2018})},\ \Eprint
  {https://arxiv.org/abs/1205.5240} {arXiv:1205.5240 [astro-ph.CO]}
  \BibitemShut {NoStop}%
\bibitem [{\citenamefont {Pan}\ and\ \citenamefont
  {Yang}(2021)}]{PhysRevD.103.103018}%
  \BibitemOpen
  \bibfield  {author} {\bibinfo {author} {\bibfnamefont {Z.}~\bibnamefont
  {Pan}}\ and\ \bibinfo {author} {\bibfnamefont {H.}~\bibnamefont {Yang}},\
  }\bibfield  {title} {\bibinfo {title} {Formation rate of extreme mass ratio
  inspirals in active galactic nuclei},\ }\href
  {https://doi.org/10.1103/PhysRevD.103.103018} {\bibfield  {journal} {\bibinfo
   {journal} {Phys. Rev. D}\ }\textbf {\bibinfo {volume} {103}},\ \bibinfo
  {pages} {103018} (\bibinfo {year} {2021})},\ \Eprint
  {https://arxiv.org/abs/2101.09146} {arXiv:2101.09146 [astro-ph.HE]}
  \BibitemShut {NoStop}%
\bibitem [{\citenamefont {Glampedakis}\ and\ \citenamefont
  {Kennefick}(2002)}]{PhysRevD.66.044002}%
  \BibitemOpen
  \bibfield  {author} {\bibinfo {author} {\bibfnamefont {K.}~\bibnamefont
  {Glampedakis}}\ and\ \bibinfo {author} {\bibfnamefont {D.}~\bibnamefont
  {Kennefick}},\ }\bibfield  {title} {\bibinfo {title} {Zoom and whirl:
  Eccentric equatorial orbits around spinning black holes and their evolution
  under gravitational radiation reaction},\ }\href
  {https://doi.org/10.1103/PhysRevD.66.044002} {\bibfield  {journal} {\bibinfo
  {journal} {Phys. Rev. D}\ }\textbf {\bibinfo {volume} {66}},\ \bibinfo
  {pages} {044002} (\bibinfo {year} {2002})},\ \Eprint
  {https://arxiv.org/abs/0203086v1} {arXiv:0203086v1 [gr-qc]} \BibitemShut
  {NoStop}%
\bibitem [{\citenamefont {Speri}\ \emph
  {et~al.}(2026{\natexlab{a}})\citenamefont {Speri}, \citenamefont {Duque},
  \citenamefont {Barsanti}, \citenamefont {Santini}, \citenamefont {Kejriwal},
  \citenamefont {Burke},\ and\ \citenamefont {Chapman-Bird}}]{k15y-nq5f}%
  \BibitemOpen
  \bibfield  {author} {\bibinfo {author} {\bibfnamefont {L.}~\bibnamefont
  {Speri}}, \bibinfo {author} {\bibfnamefont {F.}~\bibnamefont {Duque}},
  \bibinfo {author} {\bibfnamefont {S.}~\bibnamefont {Barsanti}}, \bibinfo
  {author} {\bibfnamefont {A.}~\bibnamefont {Santini}}, \bibinfo {author}
  {\bibfnamefont {S.}~\bibnamefont {Kejriwal}}, \bibinfo {author}
  {\bibfnamefont {O.}~\bibnamefont {Burke}},\ and\ \bibinfo {author}
  {\bibfnamefont {C.~E.~A.}\ \bibnamefont {Chapman-Bird}},\ }\bibfield  {title}
  {\bibinfo {title} {Quantifying the scientific potential of intermediate and
  extreme mass ratio inspirals with the laser interferometer space antenna},\
  }\href {https://doi.org/10.1103/k15y-nq5f} {\bibfield  {journal} {\bibinfo
  {journal} {Phys. Rev. D}\ }\textbf {\bibinfo {volume} {114}},\ \bibinfo
  {pages} {064012} (\bibinfo {year} {2026}{\natexlab{a}})}\BibitemShut
  {NoStop}%
\bibitem [{\citenamefont {Barack}\ and\ \citenamefont
  {Cutler}(2004)}]{PhysRevD.69.082005}%
  \BibitemOpen
  \bibfield  {author} {\bibinfo {author} {\bibfnamefont {L.}~\bibnamefont
  {Barack}}\ and\ \bibinfo {author} {\bibfnamefont {C.}~\bibnamefont
  {Cutler}},\ }\bibfield  {title} {\bibinfo {title} {Lisa capture sources:
  Approximate waveforms, signal-to-noise ratios, and parameter estimation
  accuracy},\ }\href {https://doi.org/10.1103/PhysRevD.69.082005} {\bibfield
  {journal} {\bibinfo  {journal} {Phys. Rev. D}\ }\textbf {\bibinfo {volume}
  {69}},\ \bibinfo {pages} {082005} (\bibinfo {year} {2004})},\ \Eprint
  {https://arxiv.org/abs/0310125} {arXiv:0310125 [gr-qc]} \BibitemShut
  {NoStop}%
\bibitem [{\citenamefont {Ryan}(1997)}]{Ryan:1997hg}%
  \BibitemOpen
  \bibfield  {author} {\bibinfo {author} {\bibfnamefont {F.~D.}\ \bibnamefont
  {Ryan}},\ }\bibfield  {title} {\bibinfo {title} {{Accuracy of estimating the
  multipole moments of a massive body from the gravitational waves of a binary
  inspiral}},\ }\href {https://doi.org/10.1103/PhysRevD.56.1845} {\bibfield
  {journal} {\bibinfo  {journal} {Phys. Rev. D}\ }\textbf {\bibinfo {volume}
  {56}},\ \bibinfo {pages} {1845} (\bibinfo {year} {1997})}\BibitemShut
  {NoStop}%
\bibitem [{\citenamefont {Barack}\ and\ \citenamefont
  {Cutler}(2007)}]{PhysRevD.75.042003}%
  \BibitemOpen
  \bibfield  {author} {\bibinfo {author} {\bibfnamefont {L.}~\bibnamefont
  {Barack}}\ and\ \bibinfo {author} {\bibfnamefont {C.}~\bibnamefont
  {Cutler}},\ }\bibfield  {title} {\bibinfo {title} {Using lisa
  extreme-mass-ratio inspiral sources to test off-kerr deviations in the
  geometry of massive black holes},\ }\href
  {https://doi.org/10.1103/PhysRevD.75.042003} {\bibfield  {journal} {\bibinfo
  {journal} {Phys. Rev. D}\ }\textbf {\bibinfo {volume} {75}},\ \bibinfo
  {pages} {042003} (\bibinfo {year} {2007})}\BibitemShut {NoStop}%
\bibitem [{\citenamefont {Sopuerta}\ and\ \citenamefont
  {Yunes}(2009)}]{Sopuerta:2009iy}%
  \BibitemOpen
  \bibfield  {author} {\bibinfo {author} {\bibfnamefont {C.~F.}\ \bibnamefont
  {Sopuerta}}\ and\ \bibinfo {author} {\bibfnamefont {N.}~\bibnamefont
  {Yunes}},\ }\bibfield  {title} {\bibinfo {title} {{Extreme and
  Intermediate-Mass Ratio Inspirals in Dynamical Chern-Simons Modified
  Gravity}},\ }\href {https://doi.org/10.1103/PhysRevD.80.064006} {\bibfield
  {journal} {\bibinfo  {journal} {Phys. Rev. D}\ }\textbf {\bibinfo {volume}
  {80}},\ \bibinfo {pages} {064006} (\bibinfo {year} {2009})},\ \Eprint
  {https://arxiv.org/abs/0904.4501} {arXiv:0904.4501 [gr-qc]} \BibitemShut
  {NoStop}%
\bibitem [{\citenamefont {Vigeland}\ \emph {et~al.}(2011)\citenamefont
  {Vigeland}, \citenamefont {Yunes},\ and\ \citenamefont
  {Stein}}]{Vigeland:2011ji}%
  \BibitemOpen
  \bibfield  {author} {\bibinfo {author} {\bibfnamefont {S.}~\bibnamefont
  {Vigeland}}, \bibinfo {author} {\bibfnamefont {N.}~\bibnamefont {Yunes}},\
  and\ \bibinfo {author} {\bibfnamefont {L.}~\bibnamefont {Stein}},\ }\bibfield
   {title} {\bibinfo {title} {{Bumpy Black Holes in Alternate Theories of
  Gravity}},\ }\href {https://doi.org/10.1103/PhysRevD.83.104027} {\bibfield
  {journal} {\bibinfo  {journal} {Phys. Rev. D}\ }\textbf {\bibinfo {volume}
  {83}},\ \bibinfo {pages} {104027} (\bibinfo {year} {2011})},\ \Eprint
  {https://arxiv.org/abs/1102.3706} {arXiv:1102.3706 [gr-qc]} \BibitemShut
  {NoStop}%
\bibitem [{\citenamefont {Gair}\ \emph {et~al.}(2013)\citenamefont {Gair},
  \citenamefont {Vallisneri}, \citenamefont {Larson},\ and\ \citenamefont
  {Baker}}]{gair_testing_2013}%
  \BibitemOpen
  \bibfield  {author} {\bibinfo {author} {\bibfnamefont {J.~R.}\ \bibnamefont
  {Gair}}, \bibinfo {author} {\bibfnamefont {M.}~\bibnamefont {Vallisneri}},
  \bibinfo {author} {\bibfnamefont {S.~L.}\ \bibnamefont {Larson}},\ and\
  \bibinfo {author} {\bibfnamefont {J.~G.}\ \bibnamefont {Baker}},\ }\bibfield
  {title} {\bibinfo {title} {Testing {General} {Relativity} with
  {Low}-{Frequency}, {Space}-{Based} {Gravitational}-{Wave} {Detectors}},\
  }\href {https://doi.org/10.12942/lrr-2013-7} {\bibfield  {journal} {\bibinfo
  {journal} {Living Reviews in Relativity}\ }\textbf {\bibinfo {volume} {16}},\
  \bibinfo {pages} {7} (\bibinfo {year} {2013})},\ \Eprint
  {https://arxiv.org/abs/1212.5575} {arXiv:1212.5575 [gr-qc]} \BibitemShut
  {NoStop}%
\bibitem [{\citenamefont {Chua}\ \emph {et~al.}(2018)\citenamefont {Chua},
  \citenamefont {Hee}, \citenamefont {Handley}, \citenamefont {Higson},
  \citenamefont {Moore}, \citenamefont {Gair}, \citenamefont {Hobson},\ and\
  \citenamefont {Lasenby}}]{Chua:2018yng}%
  \BibitemOpen
  \bibfield  {author} {\bibinfo {author} {\bibfnamefont {A.~J.~K.}\
  \bibnamefont {Chua}}, \bibinfo {author} {\bibfnamefont {S.}~\bibnamefont
  {Hee}}, \bibinfo {author} {\bibfnamefont {W.~J.}\ \bibnamefont {Handley}},
  \bibinfo {author} {\bibfnamefont {E.}~\bibnamefont {Higson}}, \bibinfo
  {author} {\bibfnamefont {C.~J.}\ \bibnamefont {Moore}}, \bibinfo {author}
  {\bibfnamefont {J.~R.}\ \bibnamefont {Gair}}, \bibinfo {author}
  {\bibfnamefont {M.~P.}\ \bibnamefont {Hobson}},\ and\ \bibinfo {author}
  {\bibfnamefont {A.~N.}\ \bibnamefont {Lasenby}},\ }\bibfield  {title}
  {\bibinfo {title} {{Towards a framework for testing general relativity with
  extreme-mass-ratio-inspiral observations}},\ }\href
  {https://doi.org/10.1093/mnras/sty1079} {\bibfield  {journal} {\bibinfo
  {journal} {Mon. Not. Roy. Astron. Soc.}\ }\textbf {\bibinfo {volume} {478}},\
  \bibinfo {pages} {28} (\bibinfo {year} {2018})},\ \Eprint
  {https://arxiv.org/abs/1803.10210} {arXiv:1803.10210 [gr-qc]} \BibitemShut
  {NoStop}%
\bibitem [{\citenamefont {Barausse}\ \emph {et~al.}(2020)\citenamefont
  {Barausse} \emph {et~al.}}]{Barausse:2020rsu}%
  \BibitemOpen
  \bibfield  {author} {\bibinfo {author} {\bibfnamefont {E.}~\bibnamefont
  {Barausse}} \emph {et~al.},\ }\bibfield  {title} {\bibinfo {title}
  {{Prospects for Fundamental Physics with LISA}},\ }\href
  {https://doi.org/10.1007/s10714-020-02691-1} {\bibfield  {journal} {\bibinfo
  {journal} {Gen. Rel. Grav.}\ }\textbf {\bibinfo {volume} {52}},\ \bibinfo
  {pages} {81} (\bibinfo {year} {2020})},\ \Eprint
  {https://arxiv.org/abs/2001.09793} {arXiv:2001.09793 [gr-qc]} \BibitemShut
  {NoStop}%
\bibitem [{\citenamefont {Maselli}\ \emph {et~al.}(2020)\citenamefont
  {Maselli}, \citenamefont {Franchini}, \citenamefont {Gualtieri},\ and\
  \citenamefont {Sotiriou}}]{Maselli:2020zgv}%
  \BibitemOpen
  \bibfield  {author} {\bibinfo {author} {\bibfnamefont {A.}~\bibnamefont
  {Maselli}}, \bibinfo {author} {\bibfnamefont {N.}~\bibnamefont {Franchini}},
  \bibinfo {author} {\bibfnamefont {L.}~\bibnamefont {Gualtieri}},\ and\
  \bibinfo {author} {\bibfnamefont {T.~P.}\ \bibnamefont {Sotiriou}},\
  }\bibfield  {title} {\bibinfo {title} {{Detecting scalar fields with Extreme
  Mass Ratio Inspirals}},\ }\href
  {https://doi.org/10.1103/PhysRevLett.125.141101} {\bibfield  {journal}
  {\bibinfo  {journal} {Phys. Rev. Lett.}\ }\textbf {\bibinfo {volume} {125}},\
  \bibinfo {pages} {141101} (\bibinfo {year} {2020})},\ \Eprint
  {https://arxiv.org/abs/2004.11895} {arXiv:2004.11895 [gr-qc]} \BibitemShut
  {NoStop}%
\bibitem [{\citenamefont {Piovano}\ \emph {et~al.}(2020)\citenamefont
  {Piovano}, \citenamefont {Maselli},\ and\ \citenamefont
  {Pani}}]{Piovano:2020ooe}%
  \BibitemOpen
  \bibfield  {author} {\bibinfo {author} {\bibfnamefont {G.~A.}\ \bibnamefont
  {Piovano}}, \bibinfo {author} {\bibfnamefont {A.}~\bibnamefont {Maselli}},\
  and\ \bibinfo {author} {\bibfnamefont {P.}~\bibnamefont {Pani}},\ }\bibfield
  {title} {\bibinfo {title} {{Model independent tests of the Kerr bound with
  extreme mass ratio inspirals}},\ }\href
  {https://doi.org/10.1016/j.physletb.2020.135860} {\bibfield  {journal}
  {\bibinfo  {journal} {Phys. Lett. B}\ }\textbf {\bibinfo {volume} {811}},\
  \bibinfo {pages} {135860} (\bibinfo {year} {2020})},\ \Eprint
  {https://arxiv.org/abs/2003.08448} {arXiv:2003.08448 [gr-qc]} \BibitemShut
  {NoStop}%
\bibitem [{\citenamefont {Burke}\ \emph {et~al.}(2020)\citenamefont {Burke},
  \citenamefont {Gair}, \citenamefont {Sim{\'o}n},\ and\ \citenamefont
  {Edwards}}]{Burke:2020vvk}%
  \BibitemOpen
  \bibfield  {author} {\bibinfo {author} {\bibfnamefont {O.}~\bibnamefont
  {Burke}}, \bibinfo {author} {\bibfnamefont {J.~R.}\ \bibnamefont {Gair}},
  \bibinfo {author} {\bibfnamefont {J.}~\bibnamefont {Sim{\'o}n}},\ and\
  \bibinfo {author} {\bibfnamefont {M.~C.}\ \bibnamefont {Edwards}},\
  }\bibfield  {title} {\bibinfo {title} {{Constraining the spin parameter of
  near-extremal black holes using LISA}},\ }\href
  {https://doi.org/10.1103/PhysRevD.102.124054} {\bibfield  {journal} {\bibinfo
   {journal} {Phys. Rev. D}\ }\textbf {\bibinfo {volume} {102}},\ \bibinfo
  {pages} {124054} (\bibinfo {year} {2020})},\ \Eprint
  {https://arxiv.org/abs/2010.05932} {arXiv:2010.05932 [gr-qc]} \BibitemShut
  {NoStop}%
\bibitem [{\citenamefont {Maselli}\ \emph {et~al.}(2022)\citenamefont
  {Maselli}, \citenamefont {Franchini}, \citenamefont {Gualtieri},
  \citenamefont {Sotiriou}, \citenamefont {Barsanti},\ and\ \citenamefont
  {Pani}}]{Maselli:2021men}%
  \BibitemOpen
  \bibfield  {author} {\bibinfo {author} {\bibfnamefont {A.}~\bibnamefont
  {Maselli}}, \bibinfo {author} {\bibfnamefont {N.}~\bibnamefont {Franchini}},
  \bibinfo {author} {\bibfnamefont {L.}~\bibnamefont {Gualtieri}}, \bibinfo
  {author} {\bibfnamefont {T.~P.}\ \bibnamefont {Sotiriou}}, \bibinfo {author}
  {\bibfnamefont {S.}~\bibnamefont {Barsanti}},\ and\ \bibinfo {author}
  {\bibfnamefont {P.}~\bibnamefont {Pani}},\ }\bibfield  {title} {\bibinfo
  {title} {{Detecting fundamental fields with LISA observations of
  gravitational waves from extreme mass-ratio inspirals}},\ }\href
  {https://doi.org/10.1038/s41550-021-01589-5} {\bibfield  {journal} {\bibinfo
  {journal} {Nature Astron.}\ }\textbf {\bibinfo {volume} {6}},\ \bibinfo
  {pages} {464} (\bibinfo {year} {2022})},\ \Eprint
  {https://arxiv.org/abs/2106.11325} {arXiv:2106.11325 [gr-qc]} \BibitemShut
  {NoStop}%
\bibitem [{\citenamefont {Arun}\ \emph {et~al.}(2022)\citenamefont {Arun} \emph
  {et~al.}}]{LISA:2022kgy}%
  \BibitemOpen
  \bibfield  {author} {\bibinfo {author} {\bibfnamefont {K.~G.}\ \bibnamefont
  {Arun}} \emph {et~al.} (\bibinfo {collaboration} {LISA}),\ }\bibfield
  {title} {\bibinfo {title} {{New horizons for fundamental physics with
  LISA}},\ }\href {https://doi.org/10.1007/s41114-022-00036-9} {\bibfield
  {journal} {\bibinfo  {journal} {Living Rev. Rel.}\ }\textbf {\bibinfo
  {volume} {25}},\ \bibinfo {pages} {4} (\bibinfo {year} {2022})},\ \Eprint
  {https://arxiv.org/abs/2205.01597} {arXiv:2205.01597 [gr-qc]} \BibitemShut
  {NoStop}%
\bibitem [{\citenamefont {Barsanti}\ \emph {et~al.}(2022)\citenamefont
  {Barsanti}, \citenamefont {Franchini}, \citenamefont {Gualtieri},
  \citenamefont {Maselli},\ and\ \citenamefont {Sotiriou}}]{Barsanti:2022ana}%
  \BibitemOpen
  \bibfield  {author} {\bibinfo {author} {\bibfnamefont {S.}~\bibnamefont
  {Barsanti}}, \bibinfo {author} {\bibfnamefont {N.}~\bibnamefont {Franchini}},
  \bibinfo {author} {\bibfnamefont {L.}~\bibnamefont {Gualtieri}}, \bibinfo
  {author} {\bibfnamefont {A.}~\bibnamefont {Maselli}},\ and\ \bibinfo {author}
  {\bibfnamefont {T.~P.}\ \bibnamefont {Sotiriou}},\ }\bibfield  {title}
  {\bibinfo {title} {{Extreme mass-ratio inspirals as probes of scalar fields:
  Eccentric equatorial orbits around Kerr black holes}},\ }\href
  {https://doi.org/10.1103/PhysRevD.106.044029} {\bibfield  {journal} {\bibinfo
   {journal} {Phys. Rev. D}\ }\textbf {\bibinfo {volume} {106}},\ \bibinfo
  {pages} {044029} (\bibinfo {year} {2022})},\ \Eprint
  {https://arxiv.org/abs/2203.05003} {arXiv:2203.05003 [gr-qc]} \BibitemShut
  {NoStop}%
\bibitem [{\citenamefont {Barsanti}\ \emph {et~al.}(2023)\citenamefont
  {Barsanti}, \citenamefont {Maselli}, \citenamefont {Sotiriou},\ and\
  \citenamefont {Gualtieri}}]{Barsanti:2022vvl}%
  \BibitemOpen
  \bibfield  {author} {\bibinfo {author} {\bibfnamefont {S.}~\bibnamefont
  {Barsanti}}, \bibinfo {author} {\bibfnamefont {A.}~\bibnamefont {Maselli}},
  \bibinfo {author} {\bibfnamefont {T.~P.}\ \bibnamefont {Sotiriou}},\ and\
  \bibinfo {author} {\bibfnamefont {L.}~\bibnamefont {Gualtieri}},\ }\bibfield
  {title} {\bibinfo {title} {{Detecting Massive Scalar Fields with Extreme
  Mass-Ratio Inspirals}},\ }\href
  {https://doi.org/10.1103/PhysRevLett.131.051401} {\bibfield  {journal}
  {\bibinfo  {journal} {Phys. Rev. Lett.}\ }\textbf {\bibinfo {volume} {131}},\
  \bibinfo {pages} {051401} (\bibinfo {year} {2023})},\ \Eprint
  {https://arxiv.org/abs/2212.03888} {arXiv:2212.03888 [gr-qc]} \BibitemShut
  {NoStop}%
\bibitem [{\citenamefont {Zi}\ \emph {et~al.}(2023)\citenamefont {Zi},
  \citenamefont {Zhou}, \citenamefont {Wang}, \citenamefont {Li}, \citenamefont
  {Zhang},\ and\ \citenamefont {Chen}}]{Zi:2022hcc}%
  \BibitemOpen
  \bibfield  {author} {\bibinfo {author} {\bibfnamefont {T.}~\bibnamefont
  {Zi}}, \bibinfo {author} {\bibfnamefont {Z.}~\bibnamefont {Zhou}}, \bibinfo
  {author} {\bibfnamefont {H.-T.}\ \bibnamefont {Wang}}, \bibinfo {author}
  {\bibfnamefont {P.-C.}\ \bibnamefont {Li}}, \bibinfo {author} {\bibfnamefont
  {J.-d.}\ \bibnamefont {Zhang}},\ and\ \bibinfo {author} {\bibfnamefont
  {B.}~\bibnamefont {Chen}},\ }\bibfield  {title} {\bibinfo {title} {{Analytic
  kludge waveforms for extreme-mass-ratio inspirals of a charged object around
  a Kerr-Newman black hole}},\ }\href
  {https://doi.org/10.1103/PhysRevD.107.023005} {\bibfield  {journal} {\bibinfo
   {journal} {Phys. Rev. D}\ }\textbf {\bibinfo {volume} {107}},\ \bibinfo
  {pages} {023005} (\bibinfo {year} {2023})},\ \Eprint
  {https://arxiv.org/abs/2205.00425} {arXiv:2205.00425 [gr-qc]} \BibitemShut
  {NoStop}%
\bibitem [{\citenamefont {Spiers}\ \emph {et~al.}(2024)\citenamefont {Spiers},
  \citenamefont {Maselli},\ and\ \citenamefont {Sotiriou}}]{Spiers:2023cva}%
  \BibitemOpen
  \bibfield  {author} {\bibinfo {author} {\bibfnamefont {A.}~\bibnamefont
  {Spiers}}, \bibinfo {author} {\bibfnamefont {A.}~\bibnamefont {Maselli}},\
  and\ \bibinfo {author} {\bibfnamefont {T.~P.}\ \bibnamefont {Sotiriou}},\
  }\bibfield  {title} {\bibinfo {title} {{Measuring scalar charge with compact
  binaries: High accuracy modeling with self-force}},\ }\href
  {https://doi.org/10.1103/PhysRevD.109.064022} {\bibfield  {journal} {\bibinfo
   {journal} {Phys. Rev. D}\ }\textbf {\bibinfo {volume} {109}},\ \bibinfo
  {pages} {064022} (\bibinfo {year} {2024})},\ \Eprint
  {https://arxiv.org/abs/2310.02315} {arXiv:2310.02315 [gr-qc]} \BibitemShut
  {NoStop}%
\bibitem [{\citenamefont {Della~Rocca}\ \emph {et~al.}(2024)\citenamefont
  {Della~Rocca}, \citenamefont {Barsanti}, \citenamefont {Gualtieri},\ and\
  \citenamefont {Maselli}}]{DellaRocca:2024pnm}%
  \BibitemOpen
  \bibfield  {author} {\bibinfo {author} {\bibfnamefont {M.}~\bibnamefont
  {Della~Rocca}}, \bibinfo {author} {\bibfnamefont {S.}~\bibnamefont
  {Barsanti}}, \bibinfo {author} {\bibfnamefont {L.}~\bibnamefont
  {Gualtieri}},\ and\ \bibinfo {author} {\bibfnamefont {A.}~\bibnamefont
  {Maselli}},\ }\bibfield  {title} {\bibinfo {title} {{Extreme mass-ratio
  inspirals as probes of scalar fields: Inclined circular orbits around Kerr
  black holes}},\ }\href {https://doi.org/10.1103/PhysRevD.109.104079}
  {\bibfield  {journal} {\bibinfo  {journal} {Phys. Rev. D}\ }\textbf {\bibinfo
  {volume} {109}},\ \bibinfo {pages} {104079} (\bibinfo {year} {2024})},\
  \Eprint {https://arxiv.org/abs/2401.09542} {arXiv:2401.09542 [gr-qc]}
  \BibitemShut {NoStop}%
\bibitem [{\citenamefont {Speri}\ \emph
  {et~al.}(2026{\natexlab{b}})\citenamefont {Speri}, \citenamefont {Barsanti},
  \citenamefont {Maselli}, \citenamefont {Sotiriou}, \citenamefont {Warburton},
  \citenamefont {van~de Meent}, \citenamefont {Chua}, \citenamefont {Burke},\
  and\ \citenamefont {Gair}}]{Speri:2024qak}%
  \BibitemOpen
  \bibfield  {author} {\bibinfo {author} {\bibfnamefont {L.}~\bibnamefont
  {Speri}}, \bibinfo {author} {\bibfnamefont {S.}~\bibnamefont {Barsanti}},
  \bibinfo {author} {\bibfnamefont {A.}~\bibnamefont {Maselli}}, \bibinfo
  {author} {\bibfnamefont {T.~P.}\ \bibnamefont {Sotiriou}}, \bibinfo {author}
  {\bibfnamefont {N.}~\bibnamefont {Warburton}}, \bibinfo {author}
  {\bibfnamefont {M.}~\bibnamefont {van~de Meent}}, \bibinfo {author}
  {\bibfnamefont {A.~J.~K.}\ \bibnamefont {Chua}}, \bibinfo {author}
  {\bibfnamefont {O.}~\bibnamefont {Burke}},\ and\ \bibinfo {author}
  {\bibfnamefont {J.}~\bibnamefont {Gair}},\ }\bibfield  {title} {\bibinfo
  {title} {{Probing fundamental physics with extreme mass ratio inspirals: Full
  Bayesian inference for scalar charge}},\ }\href
  {https://doi.org/10.1103/cnhz-6zlk} {\bibfield  {journal} {\bibinfo
  {journal} {Phys. Rev. D}\ }\textbf {\bibinfo {volume} {113}},\ \bibinfo
  {pages} {023036} (\bibinfo {year} {2026}{\natexlab{b}})},\ \Eprint
  {https://arxiv.org/abs/2406.07607} {arXiv:2406.07607 [gr-qc]} \BibitemShut
  {NoStop}%
\bibitem [{\citenamefont {Zou}\ \emph {et~al.}(2025)\citenamefont {Zou},
  \citenamefont {Zhong}, \citenamefont {Han},\ and\ \citenamefont
  {Mohanty}}]{Zou:2025fsg}%
  \BibitemOpen
  \bibfield  {author} {\bibinfo {author} {\bibfnamefont {X.}~\bibnamefont
  {Zou}}, \bibinfo {author} {\bibfnamefont {X.}~\bibnamefont {Zhong}}, \bibinfo
  {author} {\bibfnamefont {W.-B.}\ \bibnamefont {Han}},\ and\ \bibinfo {author}
  {\bibfnamefont {S.~D.}\ \bibnamefont {Mohanty}},\ }\bibfield  {title}
  {\bibinfo {title} {{Constraining deviations from the Kerr metric via a bumpy
  parametrization and particle swarm optimization in extreme mass-ratio
  inspirals}},\ }\href {https://doi.org/10.1103/ng1f-ml7m} {\bibfield
  {journal} {\bibinfo  {journal} {Phys. Rev. D}\ }\textbf {\bibinfo {volume}
  {112}},\ \bibinfo {pages} {084075} (\bibinfo {year} {2025})},\ \Eprint
  {https://arxiv.org/abs/2506.21955} {arXiv:2506.21955 [gr-qc]} \BibitemShut
  {NoStop}%
\bibitem [{\citenamefont {Zi}\ and\ \citenamefont {Kumar}(2026)}]{Zi:2025lio}%
  \BibitemOpen
  \bibfield  {author} {\bibinfo {author} {\bibfnamefont {T.}~\bibnamefont
  {Zi}}\ and\ \bibinfo {author} {\bibfnamefont {S.}~\bibnamefont {Kumar}},\
  }\bibfield  {title} {\bibinfo {title} {{Probing scalar field with generic
  extreme mass-ratio inspirals around Kerr black holes}},\ }\href
  {https://doi.org/10.1088/1475-7516/2026/04/074} {\bibfield  {journal}
  {\bibinfo  {journal} {JCAP}\ }\textbf {\bibinfo {volume} {04}},\ \bibinfo
  {pages} {074}},\ \Eprint {https://arxiv.org/abs/2508.00516} {arXiv:2508.00516
  [gr-qc]} \BibitemShut {NoStop}%
\bibitem [{\citenamefont {Gair}(2009)}]{Gair:2008bx}%
  \BibitemOpen
  \bibfield  {author} {\bibinfo {author} {\bibfnamefont {J.~R.}\ \bibnamefont
  {Gair}},\ }\bibfield  {title} {\bibinfo {title} {{Probing black holes at low
  redshift using LISA EMRI observations}},\ }\href
  {https://doi.org/10.1088/0264-9381/26/9/094034} {\bibfield  {journal}
  {\bibinfo  {journal} {Class. Quant. Grav.}\ }\textbf {\bibinfo {volume}
  {26}},\ \bibinfo {pages} {094034} (\bibinfo {year} {2009})},\ \Eprint
  {https://arxiv.org/abs/0811.0188} {arXiv:0811.0188 [gr-qc]} \BibitemShut
  {NoStop}%
\bibitem [{\citenamefont {Gair}\ \emph {et~al.}(2010)\citenamefont {Gair},
  \citenamefont {Tang},\ and\ \citenamefont {Volonteri}}]{Gair:2010yu}%
  \BibitemOpen
  \bibfield  {author} {\bibinfo {author} {\bibfnamefont {J.~R.}\ \bibnamefont
  {Gair}}, \bibinfo {author} {\bibfnamefont {C.}~\bibnamefont {Tang}},\ and\
  \bibinfo {author} {\bibfnamefont {M.}~\bibnamefont {Volonteri}},\ }\bibfield
  {title} {\bibinfo {title} {{LISA extreme-mass-ratio inspiral events as probes
  of the black hole mass function}},\ }\href
  {https://doi.org/10.1103/PhysRevD.81.104014} {\bibfield  {journal} {\bibinfo
  {journal} {Phys. Rev. D}\ }\textbf {\bibinfo {volume} {81}},\ \bibinfo
  {pages} {104014} (\bibinfo {year} {2010})},\ \Eprint
  {https://arxiv.org/abs/1004.1921} {arXiv:1004.1921 [astro-ph.GA]}
  \BibitemShut {NoStop}%
\bibitem [{\citenamefont {Katz}\ \emph {et~al.}(2019)\citenamefont {Katz},
  \citenamefont {Kelley}, \citenamefont {Dosopoulou}, \citenamefont {Berry},
  \citenamefont {Blecha},\ and\ \citenamefont {Larson}}]{Katz_2019}%
  \BibitemOpen
  \bibfield  {author} {\bibinfo {author} {\bibfnamefont {M.~L.}\ \bibnamefont
  {Katz}}, \bibinfo {author} {\bibfnamefont {L.~Z.}\ \bibnamefont {Kelley}},
  \bibinfo {author} {\bibfnamefont {F.}~\bibnamefont {Dosopoulou}}, \bibinfo
  {author} {\bibfnamefont {S.}~\bibnamefont {Berry}}, \bibinfo {author}
  {\bibfnamefont {L.}~\bibnamefont {Blecha}},\ and\ \bibinfo {author}
  {\bibfnamefont {S.~L.}\ \bibnamefont {Larson}},\ }\bibfield  {title}
  {\bibinfo {title} {Probing massive black hole binary populations with lisa},\
  }\bibfield  {journal} {\bibinfo  {journal} {Monthly Notices of the Royal
  Astronomical Society}\ }\href {https://doi.org/10.1093/mnras/stz3102}
  {10.1093/mnras/stz3102} (\bibinfo {year} {2019})\BibitemShut {NoStop}%
\bibitem [{\citenamefont {Chapman-Bird}\ \emph {et~al.}(2023)\citenamefont
  {Chapman-Bird}, \citenamefont {Berry},\ and\ \citenamefont
  {Woan}}]{Chapman-Bird:2022tvu}%
  \BibitemOpen
  \bibfield  {author} {\bibinfo {author} {\bibfnamefont {C.~E.~A.}\
  \bibnamefont {Chapman-Bird}}, \bibinfo {author} {\bibfnamefont {C.~P.~L.}\
  \bibnamefont {Berry}},\ and\ \bibinfo {author} {\bibfnamefont
  {G.}~\bibnamefont {Woan}},\ }\bibfield  {title} {\bibinfo {title} {{Rapid
  determination of LISA sensitivity to extreme mass ratio inspirals with
  machine learning}},\ }\href {https://doi.org/10.1093/mnras/stad1397}
  {\bibfield  {journal} {\bibinfo  {journal} {Mon. Not. Roy. Astron. Soc.}\
  }\textbf {\bibinfo {volume} {522}},\ \bibinfo {pages} {6043} (\bibinfo {year}
  {2023})},\ \Eprint {https://arxiv.org/abs/2212.06166} {arXiv:2212.06166
  [astro-ph.HE]} \BibitemShut {NoStop}%
\bibitem [{\citenamefont {Fan}\ \emph {et~al.}(2025)\citenamefont {Fan},
  \citenamefont {Lyu}, \citenamefont {Zhang}, \citenamefont {Hu}, \citenamefont
  {Yang},\ and\ \citenamefont {Feng}}]{Fan:2024nnp}%
  \BibitemOpen
  \bibfield  {author} {\bibinfo {author} {\bibfnamefont {H.-M.}\ \bibnamefont
  {Fan}}, \bibinfo {author} {\bibfnamefont {X.-Y.}\ \bibnamefont {Lyu}},
  \bibinfo {author} {\bibfnamefont {J.-d.}\ \bibnamefont {Zhang}}, \bibinfo
  {author} {\bibfnamefont {Y.-M.}\ \bibnamefont {Hu}}, \bibinfo {author}
  {\bibfnamefont {R.-J.}\ \bibnamefont {Yang}},\ and\ \bibinfo {author}
  {\bibfnamefont {T.-F.}\ \bibnamefont {Feng}},\ }\bibfield  {title} {\bibinfo
  {title} {{Probing the population of extreme-mass-ratio inspirals with
  TianQin}},\ }\href {https://doi.org/10.1103/PhysRevD.111.103008} {\bibfield
  {journal} {\bibinfo  {journal} {Phys. Rev. D}\ }\textbf {\bibinfo {volume}
  {111}},\ \bibinfo {pages} {103008} (\bibinfo {year} {2025})},\ \Eprint
  {https://arxiv.org/abs/2410.12408} {arXiv:2410.12408 [astro-ph.HE]}
  \BibitemShut {NoStop}%
\bibitem [{\citenamefont {Singh}\ \emph {et~al.}(2026)\citenamefont {Singh},
  \citenamefont {Chapman-Bird}, \citenamefont {Berry},\ and\ \citenamefont
  {Veitch}}]{Singh:2026sad}%
  \BibitemOpen
  \bibfield  {author} {\bibinfo {author} {\bibfnamefont {S.}~\bibnamefont
  {Singh}}, \bibinfo {author} {\bibfnamefont {C.~E.~A.}\ \bibnamefont
  {Chapman-Bird}}, \bibinfo {author} {\bibfnamefont {C.~P.~L.}\ \bibnamefont
  {Berry}},\ and\ \bibinfo {author} {\bibfnamefont {J.}~\bibnamefont
  {Veitch}},\ }\bibfield  {title} {\bibinfo {title} {{Revealing Massive Black
  Hole Astrophysics: The Potential of Hierarchical Inference with Extreme
  Mass-ratio Inspiral Observations}},\ }\href
  {https://doi.org/10.3847/1538-4357/ae75dc} {\bibfield  {journal} {\bibinfo
  {journal} {Astrophys. J.}\ }\textbf {\bibinfo {volume} {1005}},\ \bibinfo
  {pages} {176} (\bibinfo {year} {2026})},\ \Eprint
  {https://arxiv.org/abs/2601.15198} {arXiv:2601.15198 [astro-ph.HE]}
  \BibitemShut {NoStop}%
\bibitem [{\citenamefont {Gair}\ \emph {et~al.}(2004)\citenamefont {Gair},
  \citenamefont {Barack}, \citenamefont {Creighton}, \citenamefont {Cutler},
  \citenamefont {Larson}, \citenamefont {Phinney},\ and\ \citenamefont
  {Vallisneri}}]{Gair:2004iv}%
  \BibitemOpen
  \bibfield  {author} {\bibinfo {author} {\bibfnamefont {J.~R.}\ \bibnamefont
  {Gair}}, \bibinfo {author} {\bibfnamefont {L.}~\bibnamefont {Barack}},
  \bibinfo {author} {\bibfnamefont {T.}~\bibnamefont {Creighton}}, \bibinfo
  {author} {\bibfnamefont {C.}~\bibnamefont {Cutler}}, \bibinfo {author}
  {\bibfnamefont {S.~L.}\ \bibnamefont {Larson}}, \bibinfo {author}
  {\bibfnamefont {E.~S.}\ \bibnamefont {Phinney}},\ and\ \bibinfo {author}
  {\bibfnamefont {M.}~\bibnamefont {Vallisneri}},\ }\bibfield  {title}
  {\bibinfo {title} {{Event rate estimates for LISA extreme mass ratio capture
  sources}},\ }\href {https://doi.org/10.1088/0264-9381/21/20/003} {\bibfield
  {journal} {\bibinfo  {journal} {Class. Quant. Grav.}\ }\textbf {\bibinfo
  {volume} {21}},\ \bibinfo {pages} {S1595} (\bibinfo {year} {2004})},\ \Eprint
  {https://arxiv.org/abs/gr-qc/0405137} {arXiv:gr-qc/0405137} \BibitemShut
  {NoStop}%
\bibitem [{\citenamefont {Hopman}\ and\ \citenamefont
  {Alexander}(2006)}]{hopman_effect_2006}%
  \BibitemOpen
  \bibfield  {author} {\bibinfo {author} {\bibfnamefont {C.}~\bibnamefont
  {Hopman}}\ and\ \bibinfo {author} {\bibfnamefont {T.}~\bibnamefont
  {Alexander}},\ }\bibfield  {title} {\bibinfo {title} {The {Effect} of {Mass}
  {Segregation} on {Gravitational} {Wave} {Sources} near {Massive} {Black}
  {Holes}},\ }\href {https://doi.org/10.1086/506273} {\bibfield  {journal}
  {\bibinfo  {journal} {The Astrophysical Journal}\ }\textbf {\bibinfo {volume}
  {645}},\ \bibinfo {pages} {L133} (\bibinfo {year} {2006})}\BibitemShut
  {NoStop}%
\bibitem [{\citenamefont {Yunes}\ \emph {et~al.}(2011)\citenamefont {Yunes},
  \citenamefont {Kocsis}, \citenamefont {Loeb},\ and\ \citenamefont
  {Haiman}}]{Yunes:2011ws}%
  \BibitemOpen
  \bibfield  {author} {\bibinfo {author} {\bibfnamefont {N.}~\bibnamefont
  {Yunes}}, \bibinfo {author} {\bibfnamefont {B.}~\bibnamefont {Kocsis}},
  \bibinfo {author} {\bibfnamefont {A.}~\bibnamefont {Loeb}},\ and\ \bibinfo
  {author} {\bibfnamefont {Z.}~\bibnamefont {Haiman}},\ }\bibfield  {title}
  {\bibinfo {title} {{Imprint of Accretion Disk-Induced Migration on
  Gravitational Waves from Extreme Mass Ratio Inspirals}},\ }\href
  {https://doi.org/10.1103/PhysRevLett.107.171103} {\bibfield  {journal}
  {\bibinfo  {journal} {Phys. Rev. Lett.}\ }\textbf {\bibinfo {volume} {107}},\
  \bibinfo {pages} {171103} (\bibinfo {year} {2011})},\ \Eprint
  {https://arxiv.org/abs/1103.4609} {arXiv:1103.4609 [astro-ph.CO]}
  \BibitemShut {NoStop}%
\bibitem [{\citenamefont {Kocsis}\ \emph {et~al.}(2011)\citenamefont {Kocsis},
  \citenamefont {Yunes},\ and\ \citenamefont {Loeb}}]{Kocsis:2011dr}%
  \BibitemOpen
  \bibfield  {author} {\bibinfo {author} {\bibfnamefont {B.}~\bibnamefont
  {Kocsis}}, \bibinfo {author} {\bibfnamefont {N.}~\bibnamefont {Yunes}},\ and\
  \bibinfo {author} {\bibfnamefont {A.}~\bibnamefont {Loeb}},\ }\bibfield
  {title} {\bibinfo {title} {{Observable Signatures of EMRI Black Hole Binaries
  Embedded in Thin Accretion Disks}},\ }\href
  {https://doi.org/10.1103/PhysRevD.86.049907} {\bibfield  {journal} {\bibinfo
  {journal} {Phys. Rev. D}\ }\textbf {\bibinfo {volume} {84}},\ \bibinfo
  {pages} {024032} (\bibinfo {year} {2011})},\ \Eprint
  {https://arxiv.org/abs/1104.2322} {arXiv:1104.2322 [astro-ph.GA]}
  \BibitemShut {NoStop}%
\bibitem [{\citenamefont {Barausse}\ \emph {et~al.}(2014)\citenamefont
  {Barausse}, \citenamefont {Cardoso},\ and\ \citenamefont
  {Pani}}]{Barausse:2014tra}%
  \BibitemOpen
  \bibfield  {author} {\bibinfo {author} {\bibfnamefont {E.}~\bibnamefont
  {Barausse}}, \bibinfo {author} {\bibfnamefont {V.}~\bibnamefont {Cardoso}},\
  and\ \bibinfo {author} {\bibfnamefont {P.}~\bibnamefont {Pani}},\ }\bibfield
  {title} {\bibinfo {title} {{Can environmental effects spoil precision
  gravitational-wave astrophysics?}},\ }\href
  {https://doi.org/10.1103/PhysRevD.89.104059} {\bibfield  {journal} {\bibinfo
  {journal} {Phys. Rev. D}\ }\textbf {\bibinfo {volume} {89}},\ \bibinfo
  {pages} {104059} (\bibinfo {year} {2014})},\ \Eprint
  {https://arxiv.org/abs/1404.7149} {arXiv:1404.7149 [gr-qc]} \BibitemShut
  {NoStop}%
\bibitem [{\citenamefont {Barack}\ \emph {et~al.}(2019)\citenamefont {Barack}
  \emph {et~al.}}]{Barack:2018yly}%
  \BibitemOpen
  \bibfield  {author} {\bibinfo {author} {\bibfnamefont {L.}~\bibnamefont
  {Barack}} \emph {et~al.},\ }\bibfield  {title} {\bibinfo {title} {{Black
  holes, gravitational waves and fundamental physics: a roadmap}},\ }\href
  {https://doi.org/10.1088/1361-6382/ab0587} {\bibfield  {journal} {\bibinfo
  {journal} {Class. Quant. Grav.}\ }\textbf {\bibinfo {volume} {36}},\ \bibinfo
  {pages} {143001} (\bibinfo {year} {2019})},\ \Eprint
  {https://arxiv.org/abs/1806.05195} {arXiv:1806.05195 [gr-qc]} \BibitemShut
  {NoStop}%
\bibitem [{\citenamefont {Speri}\ \emph {et~al.}(2023)\citenamefont {Speri},
  \citenamefont {Antonelli}, \citenamefont {Sberna}, \citenamefont {Babak},
  \citenamefont {Barausse}, \citenamefont {Gair},\ and\ \citenamefont
  {Katz}}]{Speri:2022upm}%
  \BibitemOpen
  \bibfield  {author} {\bibinfo {author} {\bibfnamefont {L.}~\bibnamefont
  {Speri}}, \bibinfo {author} {\bibfnamefont {A.}~\bibnamefont {Antonelli}},
  \bibinfo {author} {\bibfnamefont {L.}~\bibnamefont {Sberna}}, \bibinfo
  {author} {\bibfnamefont {S.}~\bibnamefont {Babak}}, \bibinfo {author}
  {\bibfnamefont {E.}~\bibnamefont {Barausse}}, \bibinfo {author}
  {\bibfnamefont {J.~R.}\ \bibnamefont {Gair}},\ and\ \bibinfo {author}
  {\bibfnamefont {M.~L.}\ \bibnamefont {Katz}},\ }\bibfield  {title} {\bibinfo
  {title} {{Probing Accretion Physics with Gravitational Waves}},\ }\href
  {https://doi.org/10.1103/PhysRevX.13.021035} {\bibfield  {journal} {\bibinfo
  {journal} {Phys. Rev. X}\ }\textbf {\bibinfo {volume} {13}},\ \bibinfo
  {pages} {021035} (\bibinfo {year} {2023})},\ \Eprint
  {https://arxiv.org/abs/2207.10086} {arXiv:2207.10086 [gr-qc]} \BibitemShut
  {NoStop}%
\bibitem [{\citenamefont {Kejriwal}\ \emph {et~al.}(2024)\citenamefont
  {Kejriwal}, \citenamefont {Speri},\ and\ \citenamefont
  {Chua}}]{Kejriwal:2023djc}%
  \BibitemOpen
  \bibfield  {author} {\bibinfo {author} {\bibfnamefont {S.}~\bibnamefont
  {Kejriwal}}, \bibinfo {author} {\bibfnamefont {L.}~\bibnamefont {Speri}},\
  and\ \bibinfo {author} {\bibfnamefont {A.~J.~K.}\ \bibnamefont {Chua}},\
  }\bibfield  {title} {\bibinfo {title} {{Impact of correlations on the
  modeling and inference of beyond vacuum{\textendash}general relativistic
  effects in extreme-mass-ratio inspirals}},\ }\href
  {https://doi.org/10.1103/PhysRevD.110.084060} {\bibfield  {journal} {\bibinfo
   {journal} {Phys. Rev. D}\ }\textbf {\bibinfo {volume} {110}},\ \bibinfo
  {pages} {084060} (\bibinfo {year} {2024})},\ \Eprint
  {https://arxiv.org/abs/2312.13028} {arXiv:2312.13028 [gr-qc]} \BibitemShut
  {NoStop}%
\bibitem [{\citenamefont {Khalvati}\ \emph {et~al.}(2025)\citenamefont
  {Khalvati}, \citenamefont {Santini}, \citenamefont {Duque}, \citenamefont
  {Speri}, \citenamefont {Gair}, \citenamefont {Yang},\ and\ \citenamefont
  {Brito}}]{Khalvati:2024tzz}%
  \BibitemOpen
  \bibfield  {author} {\bibinfo {author} {\bibfnamefont {H.}~\bibnamefont
  {Khalvati}}, \bibinfo {author} {\bibfnamefont {A.}~\bibnamefont {Santini}},
  \bibinfo {author} {\bibfnamefont {F.}~\bibnamefont {Duque}}, \bibinfo
  {author} {\bibfnamefont {L.}~\bibnamefont {Speri}}, \bibinfo {author}
  {\bibfnamefont {J.}~\bibnamefont {Gair}}, \bibinfo {author} {\bibfnamefont
  {H.}~\bibnamefont {Yang}},\ and\ \bibinfo {author} {\bibfnamefont
  {R.}~\bibnamefont {Brito}},\ }\bibfield  {title} {\bibinfo {title} {{Impact
  of relativistic waveforms in LISA{\textquoteright}s science objectives with
  extreme-mass-ratio inspirals}},\ }\href
  {https://doi.org/10.1103/PhysRevD.111.082010} {\bibfield  {journal} {\bibinfo
   {journal} {Phys. Rev. D}\ }\textbf {\bibinfo {volume} {111}},\ \bibinfo
  {pages} {082010} (\bibinfo {year} {2025})},\ \Eprint
  {https://arxiv.org/abs/2410.17310} {arXiv:2410.17310 [gr-qc]} \BibitemShut
  {NoStop}%
\bibitem [{\citenamefont {Duque}\ \emph {et~al.}(2025)\citenamefont {Duque},
  \citenamefont {Kejriwal}, \citenamefont {Sberna}, \citenamefont {Speri},\
  and\ \citenamefont {Gair}}]{Duque:2024mfw}%
  \BibitemOpen
  \bibfield  {author} {\bibinfo {author} {\bibfnamefont {F.}~\bibnamefont
  {Duque}}, \bibinfo {author} {\bibfnamefont {S.}~\bibnamefont {Kejriwal}},
  \bibinfo {author} {\bibfnamefont {L.}~\bibnamefont {Sberna}}, \bibinfo
  {author} {\bibfnamefont {L.}~\bibnamefont {Speri}},\ and\ \bibinfo {author}
  {\bibfnamefont {J.}~\bibnamefont {Gair}},\ }\bibfield  {title} {\bibinfo
  {title} {{Constraining accretion physics with gravitational waves from
  eccentric extreme-mass-ratio inspirals}},\ }\href
  {https://doi.org/10.1103/PhysRevD.111.084006} {\bibfield  {journal} {\bibinfo
   {journal} {Phys. Rev. D}\ }\textbf {\bibinfo {volume} {111}},\ \bibinfo
  {pages} {084006} (\bibinfo {year} {2025})},\ \Eprint
  {https://arxiv.org/abs/2411.03436} {arXiv:2411.03436 [gr-qc]} \BibitemShut
  {NoStop}%
\bibitem [{\citenamefont {Vicente}\ \emph {et~al.}(2025)\citenamefont
  {Vicente}, \citenamefont {Karydas},\ and\ \citenamefont
  {Bertone}}]{Vicente:2025gsg}%
  \BibitemOpen
  \bibfield  {author} {\bibinfo {author} {\bibfnamefont {R.}~\bibnamefont
  {Vicente}}, \bibinfo {author} {\bibfnamefont {T.~K.}\ \bibnamefont
  {Karydas}},\ and\ \bibinfo {author} {\bibfnamefont {G.}~\bibnamefont
  {Bertone}},\ }\bibfield  {title} {\bibinfo {title} {{Fully Relativistic
  Treatment of Extreme Mass-Ratio Inspirals in Collisionless Environments}},\
  }\href {https://doi.org/10.1103/s4wh-x6c4} {\bibfield  {journal} {\bibinfo
  {journal} {Phys. Rev. Lett.}\ }\textbf {\bibinfo {volume} {135}},\ \bibinfo
  {pages} {211401} (\bibinfo {year} {2025})},\ \Eprint
  {https://arxiv.org/abs/2505.09715} {arXiv:2505.09715 [gr-qc]} \BibitemShut
  {NoStop}%
\bibitem [{\citenamefont {Laghi}\ \emph {et~al.}(2021)\citenamefont {Laghi},
  \citenamefont {Tamanini}, \citenamefont {Del~Pozzo}, \citenamefont {Sesana},
  \citenamefont {Gair}, \citenamefont {Babak},\ and\ \citenamefont
  {Izquierdo-Villalba}}]{Laghi:2021pqk}%
  \BibitemOpen
  \bibfield  {author} {\bibinfo {author} {\bibfnamefont {D.}~\bibnamefont
  {Laghi}}, \bibinfo {author} {\bibfnamefont {N.}~\bibnamefont {Tamanini}},
  \bibinfo {author} {\bibfnamefont {W.}~\bibnamefont {Del~Pozzo}}, \bibinfo
  {author} {\bibfnamefont {A.}~\bibnamefont {Sesana}}, \bibinfo {author}
  {\bibfnamefont {J.}~\bibnamefont {Gair}}, \bibinfo {author} {\bibfnamefont
  {S.}~\bibnamefont {Babak}},\ and\ \bibinfo {author} {\bibfnamefont
  {D.}~\bibnamefont {Izquierdo-Villalba}},\ }\bibfield  {title} {\bibinfo
  {title} {{Gravitational-wave cosmology with extreme mass-ratio inspirals}},\
  }\href {https://doi.org/10.1093/mnras/stab2741} {\bibfield  {journal}
  {\bibinfo  {journal} {Mon. Not. Roy. Astron. Soc.}\ }\textbf {\bibinfo
  {volume} {508}},\ \bibinfo {pages} {4512} (\bibinfo {year} {2021})},\ \Eprint
  {https://arxiv.org/abs/2102.01708} {arXiv:2102.01708 [astro-ph.CO]}
  \BibitemShut {NoStop}%
\bibitem [{\citenamefont {Liu}\ \emph {et~al.}(2025)\citenamefont {Liu},
  \citenamefont {Han},\ and\ \citenamefont {Yun}}]{Liu:2025sgz}%
  \BibitemOpen
  \bibfield  {author} {\bibinfo {author} {\bibfnamefont {J.-D.}\ \bibnamefont
  {Liu}}, \bibinfo {author} {\bibfnamefont {W.-B.}\ \bibnamefont {Han}},\ and\
  \bibinfo {author} {\bibfnamefont {Q.}~\bibnamefont {Yun}},\ }\bibfield
  {title} {\bibinfo {title} {{Constrain the Hubble Constant from Extreme Mass
  Ratio Inspirals Dark Sirens Using Galaxy Clusters}},\ }\href
  {https://doi.org/10.3847/1538-4357/adfc3e} {\bibfield  {journal} {\bibinfo
  {journal} {Astrophys. J.}\ }\textbf {\bibinfo {volume} {991}},\ \bibinfo
  {pages} {223} (\bibinfo {year} {2025})}\BibitemShut {NoStop}%
\bibitem [{\citenamefont {Speri}\ \emph
  {et~al.}(2026{\natexlab{c}})\citenamefont {Speri}, \citenamefont {Tenorio},
  \citenamefont {Chapman-Bird},\ and\ \citenamefont {Gerosa}}]{Speri:2025ucn}%
  \BibitemOpen
  \bibfield  {author} {\bibinfo {author} {\bibfnamefont {L.}~\bibnamefont
  {Speri}}, \bibinfo {author} {\bibfnamefont {R.}~\bibnamefont {Tenorio}},
  \bibinfo {author} {\bibfnamefont {C.}~\bibnamefont {Chapman-Bird}},\ and\
  \bibinfo {author} {\bibfnamefont {D.}~\bibnamefont {Gerosa}},\ }\bibfield
  {title} {\bibinfo {title} {{Single-harmonic search for extreme mass-ratio
  inspirals}},\ }\href {https://doi.org/10.1103/dh3j-ksfl} {\bibfield
  {journal} {\bibinfo  {journal} {Phys. Rev. D}\ }\textbf {\bibinfo {volume}
  {113}},\ \bibinfo {pages} {024061} (\bibinfo {year} {2026}{\natexlab{c}})},\
  \Eprint {https://arxiv.org/abs/2510.20891} {arXiv:2510.20891 [gr-qc]}
  \BibitemShut {NoStop}%
\bibitem [{\citenamefont {Tenorio}\ and\ \citenamefont
  {Gerosa}(2025)}]{Tenorio2025}%
  \BibitemOpen
  \bibfield  {author} {\bibinfo {author} {\bibfnamefont {R.}~\bibnamefont
  {Tenorio}}\ and\ \bibinfo {author} {\bibfnamefont {D.}~\bibnamefont
  {Gerosa}},\ }\bibfield  {title} {\bibinfo {title} {Scalable data-analysis
  framework for long-duration gravitational waves from compact binaries using
  short {Fourier} transforms},\ }\href
  {https://doi.org/10.1103/PhysRevD.111.104044} {\bibfield  {journal} {\bibinfo
   {journal} {Physical Review D}\ }\textbf {\bibinfo {volume} {111}},\ \bibinfo
  {pages} {104044} (\bibinfo {year} {2025})}\BibitemShut {NoStop}%
\bibitem [{\citenamefont {Cornish}(2020)}]{Cornish:2020odn}%
  \BibitemOpen
  \bibfield  {author} {\bibinfo {author} {\bibfnamefont {N.~J.}\ \bibnamefont
  {Cornish}},\ }\bibfield  {title} {\bibinfo {title} {{Time-Frequency Analysis
  of Gravitational Wave Data}},\ }\bibfield  {journal} {\bibinfo  {journal}
  {Phys. Rev. D}\ }\href {https://doi.org/10.1103/PhysRevD.102.124038}
  {10.1103/PhysRevD.102.124038} (\bibinfo {year} {2020}),\ \Eprint
  {https://arxiv.org/abs/2009.00043} {arXiv:2009.00043 [gr-qc]} \BibitemShut
  {NoStop}%
\bibitem [{\citenamefont {Gair}\ \emph
  {et~al.}(2008{\natexlab{a}})\citenamefont {Gair}, \citenamefont {Mandel},\
  and\ \citenamefont {Wen}}]{Gair:2007bz}%
  \BibitemOpen
  \bibfield  {author} {\bibinfo {author} {\bibfnamefont {J.~R.}\ \bibnamefont
  {Gair}}, \bibinfo {author} {\bibfnamefont {I.}~\bibnamefont {Mandel}},\ and\
  \bibinfo {author} {\bibfnamefont {L.}~\bibnamefont {Wen}},\ }\bibfield
  {title} {\bibinfo {title} {{Time-frequency analysis of extreme-mass-ratio
  inspiral signals in mock LISA data}},\ }\href
  {https://doi.org/10.1088/1742-6596/122/1/012037} {\bibfield  {journal}
  {\bibinfo  {journal} {J. Phys. Conf. Ser.}\ }\textbf {\bibinfo {volume}
  {122}},\ \bibinfo {pages} {012037} (\bibinfo {year} {2008}{\natexlab{a}})},\
  \Eprint {https://arxiv.org/abs/0710.5250} {arXiv:0710.5250 [gr-qc]}
  \BibitemShut {NoStop}%
\bibitem [{\citenamefont {Gair}\ \emph
  {et~al.}(2008{\natexlab{b}})\citenamefont {Gair}, \citenamefont {Mandel},\
  and\ \citenamefont {Wen}}]{Gair:2008ec}%
  \BibitemOpen
  \bibfield  {author} {\bibinfo {author} {\bibfnamefont {J.~R.}\ \bibnamefont
  {Gair}}, \bibinfo {author} {\bibfnamefont {I.}~\bibnamefont {Mandel}},\ and\
  \bibinfo {author} {\bibfnamefont {L.}~\bibnamefont {Wen}},\ }\bibfield
  {title} {\bibinfo {title} {{Improved time-frequency analysis of
  extreme-mass-ratio inspiral signals in mock LISA data}},\ }\href
  {https://doi.org/10.1088/0264-9381/25/18/184031} {\bibfield  {journal}
  {\bibinfo  {journal} {Class. Quant. Grav.}\ }\textbf {\bibinfo {volume}
  {25}},\ \bibinfo {pages} {184031} (\bibinfo {year} {2008}{\natexlab{b}})},\
  \Eprint {https://arxiv.org/abs/0804.1084} {arXiv:0804.1084 [gr-qc]}
  \BibitemShut {NoStop}%
\bibitem [{\citenamefont {Gair}\ and\ \citenamefont
  {Jones}(2007)}]{Gair:2006nj}%
  \BibitemOpen
  \bibfield  {author} {\bibinfo {author} {\bibfnamefont {J.~R.}\ \bibnamefont
  {Gair}}\ and\ \bibinfo {author} {\bibfnamefont {G.}~\bibnamefont {Jones}},\
  }\bibfield  {title} {\bibinfo {title} {{Detecting extreme mass ratio inspiral
  events in LISA data using the Hierarchical Algorithm for Clusters and Ridges
  (HACR)}},\ }\href {https://doi.org/10.1088/0264-9381/24/5/007} {\bibfield
  {journal} {\bibinfo  {journal} {Class. Quant. Grav.}\ }\textbf {\bibinfo
  {volume} {24}},\ \bibinfo {pages} {1145} (\bibinfo {year} {2007})},\ \Eprint
  {https://arxiv.org/abs/gr-qc/0610046} {arXiv:gr-qc/0610046} \BibitemShut
  {NoStop}%
\bibitem [{\citenamefont {Wen}\ \emph {et~al.}(2006)\citenamefont {Wen},
  \citenamefont {Chen},\ and\ \citenamefont {Gair}}]{Wen:2006vi}%
  \BibitemOpen
  \bibfield  {author} {\bibinfo {author} {\bibfnamefont {L.}~\bibnamefont
  {Wen}}, \bibinfo {author} {\bibfnamefont {Y.}~\bibnamefont {Chen}},\ and\
  \bibinfo {author} {\bibfnamefont {J.}~\bibnamefont {Gair}},\ }\bibfield
  {title} {\bibinfo {title} {{Extracting information about EMRIs using
  time-frequency methods}},\ }\href {https://doi.org/10.1063/1.2405105}
  {\bibfield  {journal} {\bibinfo  {journal} {AIP Conf. Proc.}\ }\textbf
  {\bibinfo {volume} {873}},\ \bibinfo {pages} {595} (\bibinfo {year}
  {2006})},\ \Eprint {https://arxiv.org/abs/gr-qc/0612037}
  {arXiv:gr-qc/0612037} \BibitemShut {NoStop}%
\bibitem [{\citenamefont {Servignat}\ \emph {et~al.}(2026)\citenamefont
  {Servignat}, \citenamefont {Ghosh},\ and\ \citenamefont
  {Baghi}}]{Servignat2026}%
  \BibitemOpen
  \bibfield  {author} {\bibinfo {author} {\bibfnamefont {G.}~\bibnamefont
  {Servignat}}, \bibinfo {author} {\bibfnamefont {S.}~\bibnamefont {Ghosh}},\
  and\ \bibinfo {author} {\bibfnamefont {Q.}~\bibnamefont {Baghi}},\ }\bibfield
   {title} {\bibinfo {title} {Lisa time-frequency response for frequency-domain
  waveforms: an application to stellar-mass black hole binaries},\ }\href@noop
  {} {\bibfield  {journal} {\bibinfo  {journal} {in prep.}\ } (\bibinfo {year}
  {2026})}\BibitemShut {NoStop}%
\bibitem [{\citenamefont {Bandopadhyay}\ \emph {et~al.}(2025)\citenamefont
  {Bandopadhyay}, \citenamefont {Chapman-Bird},\ and\ \citenamefont
  {Vecchio}}]{Bandopadhyay2025}%
  \BibitemOpen
  \bibfield  {author} {\bibinfo {author} {\bibfnamefont {D.}~\bibnamefont
  {Bandopadhyay}}, \bibinfo {author} {\bibfnamefont {C.~E.~A.}\ \bibnamefont
  {Chapman-Bird}},\ and\ \bibinfo {author} {\bibfnamefont {A.}~\bibnamefont
  {Vecchio}},\ }\href@noop {} {\bibinfo {title} {Global time-frequency search
  for stellar-mass binary black holes in {LISA}}} (\bibinfo {year} {2025}),\
  \Eprint {https://arxiv.org/abs/2510.19047} {arXiv:2510.19047 [gr-qc]}
  \BibitemShut {NoStop}%
\bibitem [{\citenamefont {Marsat}\ and\ \citenamefont
  {Baker}(2018)}]{Marsat2018}%
  \BibitemOpen
  \bibfield  {author} {\bibinfo {author} {\bibfnamefont {S.}~\bibnamefont
  {Marsat}}\ and\ \bibinfo {author} {\bibfnamefont {J.~G.}\ \bibnamefont
  {Baker}},\ }\href@noop {} {\bibinfo {title} {Fourier-domain modulations and
  delays of gravitational-wave signals}} (\bibinfo {year} {2018}),\ \Eprint
  {https://arxiv.org/abs/1806.10734} {arXiv:1806.10734 [gr-qc]} \BibitemShut
  {NoStop}%
\bibitem [{\citenamefont
  {Cornish}(2026{\natexlab{a}})}]{cornish2026timefrequencyanalysislisafast}%
  \BibitemOpen
  \bibfield  {author} {\bibinfo {author} {\bibfnamefont {N.~J.}\ \bibnamefont
  {Cornish}},\ }\href {https://arxiv.org/abs/2609.28316} {\bibinfo {title}
  {Time-frequency analysis for lisa: Fast waveform templates}} (\bibinfo {year}
  {2026}{\natexlab{a}}),\ \Eprint {https://arxiv.org/abs/2609.28316}
  {arXiv:2609.28316 [gr-qc]} \BibitemShut {NoStop}%
\bibitem [{\citenamefont {Kinowski}\ and\ \citenamefont
  {Moore}(2026)}]{Kinowski2026}%
  \BibitemOpen
  \bibfield  {author} {\bibinfo {author} {\bibfnamefont {T.}~\bibnamefont
  {Kinowski}}\ and\ \bibinfo {author} {\bibfnamefont {C.~J.}\ \bibnamefont
  {Moore}},\ }\href@noop {} {\bibinfo {title} {Modeling the {LISA} response in
  the time-frequency domain}} (\bibinfo {year} {2026}),\ \Eprint
  {https://arxiv.org/abs/2611.33215} {arXiv:2611.33215 [astro-ph.IM]}
  \BibitemShut {NoStop}%
\bibitem [{\citenamefont {Moore}\ and\ \citenamefont
  {Kinowski}(2026)}]{Moore2026}%
  \BibitemOpen
  \bibfield  {author} {\bibinfo {author} {\bibfnamefont {C.~J.}\ \bibnamefont
  {Moore}}\ and\ \bibinfo {author} {\bibfnamefont {T.}~\bibnamefont
  {Kinowski}},\ }\href@noop {} {\bibinfo {title} {{WDM\_GW\_Wavelets}: A fast,
  {JAX}-based {Python} implementation of the {Wilson-Daubechies-Meyer} wavelet
  transform for the time-frequency analysis of gravitational wave data}}
  (\bibinfo {year} {2026}),\ \Eprint {https://arxiv.org/abs/2611.17396}
  {arXiv:2611.17396 [gr-qc]} \BibitemShut {NoStop}%
\bibitem [{\citenamefont {Vajpeyi}\ \emph {et~al.}(2026)\citenamefont
  {Vajpeyi}, \citenamefont {Mentasti}, \citenamefont {Baghi}, \citenamefont
  {Burke},\ and\ \citenamefont {Speri}}]{Vajpeyi2026}%
  \BibitemOpen
  \bibfield  {author} {\bibinfo {author} {\bibfnamefont {A.}~\bibnamefont
  {Vajpeyi}}, \bibinfo {author} {\bibfnamefont {G.}~\bibnamefont {Mentasti}},
  \bibinfo {author} {\bibfnamefont {Q.}~\bibnamefont {Baghi}}, \bibinfo
  {author} {\bibfnamefont {O.}~\bibnamefont {Burke}},\ and\ \bibinfo {author}
  {\bibfnamefont {L.}~\bibnamefont {Speri}},\ }\href@noop {} {\bibinfo {title}
  {An explicit and differentiable {Wilson-Daubechies-Meyer} transform for
  gravitational-wave data analysis}} (\bibinfo {year} {2026}),\ \Eprint
  {https://arxiv.org/abs/2606.20269} {arXiv:2606.20269 [gr-qc]} \BibitemShut
  {NoStop}%
\bibitem [{\citenamefont {Pearson}\ \emph {et~al.}(2026)\citenamefont
  {Pearson}, \citenamefont {{\c{C}}al{\i}{\c{s}}kan}, \citenamefont {Bini},\
  and\ \citenamefont {Cornish}}]{Pearson2026}%
  \BibitemOpen
  \bibfield  {author} {\bibinfo {author} {\bibfnamefont {N.}~\bibnamefont
  {Pearson}}, \bibinfo {author} {\bibfnamefont {M.}~\bibnamefont
  {{\c{C}}al{\i}{\c{s}}kan}}, \bibinfo {author} {\bibfnamefont
  {S.}~\bibnamefont {Bini}},\ and\ \bibinfo {author} {\bibfnamefont {N.~J.}\
  \bibnamefont {Cornish}},\ }\href@noop {} {\bibinfo {title} {A compact
  time-frequency representation for gravitational-wave data analysis}}
  (\bibinfo {year} {2026}),\ \Eprint {https://arxiv.org/abs/2609.05601}
  {arXiv:2609.05601 [gr-qc]} \BibitemShut {NoStop}%
\bibitem [{\citenamefont {Cornish}(2026{\natexlab{b}})}]{Cornish2026a}%
  \BibitemOpen
  \bibfield  {author} {\bibinfo {author} {\bibfnamefont {N.~J.}\ \bibnamefont
  {Cornish}},\ }\bibfield  {title} {\bibinfo {title} {Non-stationary noise in
  gravitational wave analyses: The wavelet domain noise covariance matrix},\
  }\href {https://doi.org/10.1103/n5rl-fpqw} {\bibfield  {journal} {\bibinfo
  {journal} {Phys.\ Rev.\ D}\ }\textbf {\bibinfo {volume} {114}},\ \bibinfo
  {pages} {044035} (\bibinfo {year} {2026}{\natexlab{b}})},\ \Eprint
  {https://arxiv.org/abs/2511.10632} {arXiv:2511.10632 [gr-qc]} \BibitemShut
  {NoStop}%
\bibitem [{\citenamefont {Johnson}\ \emph
  {et~al.}(2026{\natexlab{a}})\citenamefont {Johnson}, \citenamefont
  {Chatziioannou},\ and\ \citenamefont {Summers}}]{Johnson2026a}%
  \BibitemOpen
  \bibfield  {author} {\bibinfo {author} {\bibfnamefont {A.}~\bibnamefont
  {Johnson}}, \bibinfo {author} {\bibfnamefont {K.}~\bibnamefont
  {Chatziioannou}},\ and\ \bibinfo {author} {\bibfnamefont {J.}~\bibnamefont
  {Summers}},\ }\href@noop {} {\bibinfo {title} {The {WDM} time-frequency
  transform in gravitational-wave data analysis {I}: Formalism}} (\bibinfo
  {year} {2026}{\natexlab{a}}),\ \Eprint {https://arxiv.org/abs/2606.21473}
  {arXiv:2606.21473 [gr-qc]} \BibitemShut {NoStop}%
\bibitem [{\citenamefont {Johnson}\ \emph
  {et~al.}(2026{\natexlab{b}})\citenamefont {Johnson}, \citenamefont
  {Chatziioannou},\ and\ \citenamefont {Rosati}}]{Johnson2026b}%
  \BibitemOpen
  \bibfield  {author} {\bibinfo {author} {\bibfnamefont {A.~D.}\ \bibnamefont
  {Johnson}}, \bibinfo {author} {\bibfnamefont {K.}~\bibnamefont
  {Chatziioannou}},\ and\ \bibinfo {author} {\bibfnamefont {R.}~\bibnamefont
  {Rosati}},\ }\href@noop {} {\bibinfo {title} {The {WDM} time-frequency
  transform in gravitational-wave data analysis {II}: Evolutionary spectrum and
  noise covariance}} (\bibinfo {year} {2026}{\natexlab{b}}),\ \Eprint
  {https://arxiv.org/abs/2610.19002} {arXiv:2610.19002 [gr-qc]} \BibitemShut
  {NoStop}%
\bibitem [{\citenamefont {Babak}\ \emph {et~al.}(2026)\citenamefont {Babak},
  \citenamefont {Baghi}, \citenamefont {Bandopadhyay}, \citenamefont {Barack},
  \citenamefont {Barthet}, \citenamefont {Basset}, \citenamefont {Bayle},
  \citenamefont {Bayley}, \citenamefont {Bonetti}, \citenamefont {Bouvard},
  \citenamefont {Burke}, \citenamefont {Buscicchio}, \citenamefont {Caramete},
  \citenamefont {Caramete}, \citenamefont {Castelli}, \citenamefont {Cavet},
  \citenamefont {Costa~Barroso}, \citenamefont {Crowley}, \citenamefont {Dam},
  \citenamefont {Deich}, \citenamefont {Depoorter}, \citenamefont {Feller},
  \citenamefont {Ghosh}, \citenamefont {Haney}, \citenamefont {Hartwig},
  \citenamefont {Hees}, \citenamefont {Hooper}, \citenamefont {Houba},
  \citenamefont {Huynh}, \citenamefont {Inchauspé}, \citenamefont {Kastaun},
  \citenamefont {Le~Jeune}, \citenamefont {Lemière}, \citenamefont {Lilley},
  \citenamefont {Marsat}, \citenamefont {Martens}, \citenamefont {Mentasti},
  \citenamefont {Menu}, \citenamefont {Minkkinen}, \citenamefont {Morras},
  \citenamefont {Nardini}, \citenamefont {Paczkowski}, \citenamefont {Palacin},
  \citenamefont {Perret}, \citenamefont {Petiteau}, \citenamefont {Piarulli},
  \citenamefont {Pitte}, \citenamefont {Pozzoli}, \citenamefont {Pratten},
  \citenamefont {Quiros}, \citenamefont {Ramos-Buades}, \citenamefont
  {Reinhardt}, \citenamefont {Rosati}, \citenamefont {Santini}, \citenamefont
  {Servignat}, \citenamefont {Staab}, \citenamefont {Thompson}, \citenamefont
  {Toubiana}, \citenamefont {Tran}, \citenamefont {Valencia}, \citenamefont
  {Weir},\ and\ \citenamefont {Woan}}]{babak_lisa_2026}%
  \BibitemOpen
  \bibfield  {author} {\bibinfo {author} {\bibfnamefont {S.}~\bibnamefont
  {Babak}}, \bibinfo {author} {\bibfnamefont {Q.}~\bibnamefont {Baghi}},
  \bibinfo {author} {\bibfnamefont {D.}~\bibnamefont {Bandopadhyay}}, \bibinfo
  {author} {\bibfnamefont {L.}~\bibnamefont {Barack}}, \bibinfo {author}
  {\bibfnamefont {B.}~\bibnamefont {Barthet}}, \bibinfo {author} {\bibfnamefont
  {A.}~\bibnamefont {Basset}}, \bibinfo {author} {\bibfnamefont {J.-B.}\
  \bibnamefont {Bayle}}, \bibinfo {author} {\bibfnamefont {J.}~\bibnamefont
  {Bayley}}, \bibinfo {author} {\bibfnamefont {M.}~\bibnamefont {Bonetti}},
  \bibinfo {author} {\bibfnamefont {T.}~\bibnamefont {Bouvard}}, \bibinfo
  {author} {\bibfnamefont {A.}~\bibnamefont {Burke}}, \bibinfo {author}
  {\bibfnamefont {R.}~\bibnamefont {Buscicchio}}, \bibinfo {author}
  {\bibfnamefont {A.}~\bibnamefont {Caramete}}, \bibinfo {author}
  {\bibfnamefont {L.}~\bibnamefont {Caramete}}, \bibinfo {author}
  {\bibfnamefont {E.}~\bibnamefont {Castelli}}, \bibinfo {author}
  {\bibfnamefont {C.}~\bibnamefont {Cavet}}, \bibinfo {author} {\bibfnamefont
  {R.}~\bibnamefont {Costa~Barroso}}, \bibinfo {author} {\bibfnamefont
  {C.}~\bibnamefont {Crowley}}, \bibinfo {author} {\bibfnamefont {Q.~N.}\
  \bibnamefont {Dam}}, \bibinfo {author} {\bibfnamefont {A.}~\bibnamefont
  {Deich}}, \bibinfo {author} {\bibfnamefont {B.}~\bibnamefont {Depoorter}},
  \bibinfo {author} {\bibfnamefont {C.}~\bibnamefont {Feller}}, \bibinfo
  {author} {\bibfnamefont {S.}~\bibnamefont {Ghosh}}, \bibinfo {author}
  {\bibfnamefont {M.}~\bibnamefont {Haney}}, \bibinfo {author} {\bibfnamefont
  {O.}~\bibnamefont {Hartwig}}, \bibinfo {author} {\bibfnamefont
  {A.}~\bibnamefont {Hees}}, \bibinfo {author} {\bibfnamefont {D.}~\bibnamefont
  {Hooper}}, \bibinfo {author} {\bibfnamefont {N.}~\bibnamefont {Houba}},
  \bibinfo {author} {\bibfnamefont {B.}~\bibnamefont {Huynh}}, \bibinfo
  {author} {\bibfnamefont {H.}~\bibnamefont {Inchauspé}}, \bibinfo {author}
  {\bibfnamefont {W.}~\bibnamefont {Kastaun}}, \bibinfo {author} {\bibfnamefont
  {M.}~\bibnamefont {Le~Jeune}}, \bibinfo {author} {\bibfnamefont
  {Y.}~\bibnamefont {Lemière}}, \bibinfo {author} {\bibfnamefont
  {M.}~\bibnamefont {Lilley}}, \bibinfo {author} {\bibfnamefont
  {S.}~\bibnamefont {Marsat}}, \bibinfo {author} {\bibfnamefont
  {W.}~\bibnamefont {Martens}}, \bibinfo {author} {\bibfnamefont
  {G.}~\bibnamefont {Mentasti}}, \bibinfo {author} {\bibfnamefont
  {J.}~\bibnamefont {Menu}}, \bibinfo {author} {\bibfnamefont {T.}~\bibnamefont
  {Minkkinen}}, \bibinfo {author} {\bibfnamefont {G.}~\bibnamefont {Morras}},
  \bibinfo {author} {\bibfnamefont {G.}~\bibnamefont {Nardini}}, \bibinfo
  {author} {\bibfnamefont {S.}~\bibnamefont {Paczkowski}}, \bibinfo {author}
  {\bibfnamefont {H.}~\bibnamefont {Palacin}}, \bibinfo {author} {\bibfnamefont
  {J.}~\bibnamefont {Perret}}, \bibinfo {author} {\bibfnamefont
  {A.}~\bibnamefont {Petiteau}}, \bibinfo {author} {\bibfnamefont
  {M.}~\bibnamefont {Piarulli}}, \bibinfo {author} {\bibfnamefont
  {C.}~\bibnamefont {Pitte}}, \bibinfo {author} {\bibfnamefont
  {F.}~\bibnamefont {Pozzoli}}, \bibinfo {author} {\bibfnamefont
  {G.}~\bibnamefont {Pratten}}, \bibinfo {author} {\bibfnamefont {C.~G.}\
  \bibnamefont {Quiros}}, \bibinfo {author} {\bibfnamefont {A.}~\bibnamefont
  {Ramos-Buades}}, \bibinfo {author} {\bibfnamefont {J.~N.~H.}\ \bibnamefont
  {Reinhardt}}, \bibinfo {author} {\bibfnamefont {R.}~\bibnamefont {Rosati}},
  \bibinfo {author} {\bibfnamefont {A.}~\bibnamefont {Santini}}, \bibinfo
  {author} {\bibfnamefont {G.}~\bibnamefont {Servignat}}, \bibinfo {author}
  {\bibfnamefont {M.}~\bibnamefont {Staab}}, \bibinfo {author} {\bibfnamefont
  {J.}~\bibnamefont {Thompson}}, \bibinfo {author} {\bibfnamefont
  {A.}~\bibnamefont {Toubiana}}, \bibinfo {author} {\bibfnamefont
  {A.}~\bibnamefont {Tran}}, \bibinfo {author} {\bibfnamefont {J.}~\bibnamefont
  {Valencia}}, \bibinfo {author} {\bibfnamefont {D.}~\bibnamefont {Weir}},\
  and\ \bibinfo {author} {\bibfnamefont {G.}~\bibnamefont {Woan}},\ }\href
  {https://doi.org/10.5281/ZENODO.24786783} {\bibinfo {title} {{LISA} {DDPC}
  {Common} {Dataset} 1 "{Mojito}" {Light}}} (\bibinfo {year}
  {2026})\BibitemShut {NoStop}%
\bibitem [{\citenamefont {Chapman-Bird}\ \emph {et~al.}(2025)\citenamefont
  {Chapman-Bird}, \citenamefont {Speri}, \citenamefont {Nasipak}, \citenamefont
  {Burke}, \citenamefont {Katz}, \citenamefont {Santini}, \citenamefont
  {Kejriwal}, \citenamefont {Lynch}, \citenamefont {Mathews}, \citenamefont
  {Khalvati}, \citenamefont {Thompson}, \citenamefont {Isoyama}, \citenamefont
  {Hughes}, \citenamefont {Warburton}, \citenamefont {Chua},\ and\
  \citenamefont {Pigou}}]{Chapman_Bird_2025}%
  \BibitemOpen
  \bibfield  {author} {\bibinfo {author} {\bibfnamefont {C.~E.}\ \bibnamefont
  {Chapman-Bird}}, \bibinfo {author} {\bibfnamefont {L.}~\bibnamefont {Speri}},
  \bibinfo {author} {\bibfnamefont {Z.}~\bibnamefont {Nasipak}}, \bibinfo
  {author} {\bibfnamefont {O.}~\bibnamefont {Burke}}, \bibinfo {author}
  {\bibfnamefont {M.~L.}\ \bibnamefont {Katz}}, \bibinfo {author}
  {\bibfnamefont {A.}~\bibnamefont {Santini}}, \bibinfo {author} {\bibfnamefont
  {S.}~\bibnamefont {Kejriwal}}, \bibinfo {author} {\bibfnamefont
  {P.}~\bibnamefont {Lynch}}, \bibinfo {author} {\bibfnamefont
  {J.}~\bibnamefont {Mathews}}, \bibinfo {author} {\bibfnamefont
  {H.}~\bibnamefont {Khalvati}}, \bibinfo {author} {\bibfnamefont {J.~E.}\
  \bibnamefont {Thompson}}, \bibinfo {author} {\bibfnamefont {S.}~\bibnamefont
  {Isoyama}}, \bibinfo {author} {\bibfnamefont {S.~A.}\ \bibnamefont {Hughes}},
  \bibinfo {author} {\bibfnamefont {N.}~\bibnamefont {Warburton}}, \bibinfo
  {author} {\bibfnamefont {A.~J.~K.}\ \bibnamefont {Chua}},\ and\ \bibinfo
  {author} {\bibfnamefont {M.}~\bibnamefont {Pigou}},\ }\bibfield  {title}
  {\bibinfo {title} {Efficient waveforms for asymmetric-mass eccentric
  equatorial inspirals into rapidly spinning black holes},\ }\bibfield
  {journal} {\bibinfo  {journal} {Physical Review D}\ }\textbf {\bibinfo
  {volume} {112}},\ \href {https://doi.org/10.1103/scbp-75pf}
  {10.1103/scbp-75pf} (\bibinfo {year} {2025}),\ \Eprint
  {https://arxiv.org/abs/2506.09470v3} {arXiv:2506.09470v3 [gr-qc]}
  \BibitemShut {NoStop}%
\bibitem [{\citenamefont {Katz}\ \emph {et~al.}(2021)\citenamefont {Katz},
  \citenamefont {Chua}, \citenamefont {Speri}, \citenamefont {Warburton},\ and\
  \citenamefont {Hughes}}]{PhysRevD.104.064047}%
  \BibitemOpen
  \bibfield  {author} {\bibinfo {author} {\bibfnamefont {M.~L.}\ \bibnamefont
  {Katz}}, \bibinfo {author} {\bibfnamefont {A.~J.~K.}\ \bibnamefont {Chua}},
  \bibinfo {author} {\bibfnamefont {L.}~\bibnamefont {Speri}}, \bibinfo
  {author} {\bibfnamefont {N.}~\bibnamefont {Warburton}},\ and\ \bibinfo
  {author} {\bibfnamefont {S.~A.}\ \bibnamefont {Hughes}},\ }\bibfield  {title}
  {\bibinfo {title} {Fast extreme-mass-ratio-inspiral waveforms: New tools for
  millihertz gravitational-wave data analysis},\ }\href
  {https://doi.org/10.1103/PhysRevD.104.064047} {\bibfield  {journal} {\bibinfo
   {journal} {Phys. Rev. D}\ }\textbf {\bibinfo {volume} {104}},\ \bibinfo
  {pages} {064047} (\bibinfo {year} {2021})},\ \Eprint
  {https://arxiv.org/abs/2104.04582v2} {arXiv:2104.04582v2 [gr-qc]}
  \BibitemShut {NoStop}%
\bibitem [{\citenamefont {Chua}\ \emph {et~al.}(2021)\citenamefont {Chua},
  \citenamefont {Katz}, \citenamefont {Warburton},\ and\ \citenamefont
  {Hughes}}]{Chua_2021}%
  \BibitemOpen
  \bibfield  {author} {\bibinfo {author} {\bibfnamefont {A.~J.}\ \bibnamefont
  {Chua}}, \bibinfo {author} {\bibfnamefont {M.~L.}\ \bibnamefont {Katz}},
  \bibinfo {author} {\bibfnamefont {N.}~\bibnamefont {Warburton}},\ and\
  \bibinfo {author} {\bibfnamefont {S.~A.}\ \bibnamefont {Hughes}},\ }\bibfield
   {title} {\bibinfo {title} {Rapid generation of fully relativistic
  extreme-mass-ratio-inspiral waveform templates for lisa data analysis},\
  }\bibfield  {journal} {\bibinfo  {journal} {Physical Review Letters}\
  }\textbf {\bibinfo {volume} {126}},\ \href
  {https://doi.org/10.1103/physrevlett.126.051102}
  {10.1103/physrevlett.126.051102} (\bibinfo {year} {2021}),\ \Eprint
  {https://arxiv.org/abs/2008.06071v1} {arXiv:2008.06071v1 [gr-qc]}
  \BibitemShut {NoStop}%
\bibitem [{\citenamefont {Speri}\ \emph {et~al.}(2024)\citenamefont {Speri},
  \citenamefont {Katz}, \citenamefont {Chua}, \citenamefont {Hughes},
  \citenamefont {Warburton}, \citenamefont {Thompson}, \citenamefont
  {Chapman-Bird},\ and\ \citenamefont {Gair}}]{speri_fast_2024}%
  \BibitemOpen
  \bibfield  {author} {\bibinfo {author} {\bibfnamefont {L.}~\bibnamefont
  {Speri}}, \bibinfo {author} {\bibfnamefont {M.~L.}\ \bibnamefont {Katz}},
  \bibinfo {author} {\bibfnamefont {A.~J.~K.}\ \bibnamefont {Chua}}, \bibinfo
  {author} {\bibfnamefont {S.~A.}\ \bibnamefont {Hughes}}, \bibinfo {author}
  {\bibfnamefont {N.}~\bibnamefont {Warburton}}, \bibinfo {author}
  {\bibfnamefont {J.~E.}\ \bibnamefont {Thompson}}, \bibinfo {author}
  {\bibfnamefont {C.~E.~A.}\ \bibnamefont {Chapman-Bird}},\ and\ \bibinfo
  {author} {\bibfnamefont {J.~R.}\ \bibnamefont {Gair}},\ }\bibfield  {title}
  {\bibinfo {title} {Fast and {Fourier}: extreme mass ratio inspiral waveforms
  in the frequency domain},\ }\bibfield  {journal} {\bibinfo  {journal}
  {Frontiers in Applied Mathematics and Statistics}\ }\textbf {\bibinfo
  {volume} {Volume 9 - 2023}},\ \href
  {https://doi.org/10.3389/fams.2023.1266739} {10.3389/fams.2023.1266739}
  (\bibinfo {year} {2024}),\ \Eprint {https://arxiv.org/abs/2307.12585v2}
  {arXiv:2307.12585v2 [gr-qc]} \BibitemShut {NoStop}%
\bibitem [{\citenamefont {Drasco}\ and\ \citenamefont
  {Hughes}(2006)}]{Drasco_2006}%
  \BibitemOpen
  \bibfield  {author} {\bibinfo {author} {\bibfnamefont {S.}~\bibnamefont
  {Drasco}}\ and\ \bibinfo {author} {\bibfnamefont {S.~A.}\ \bibnamefont
  {Hughes}},\ }\bibfield  {title} {\bibinfo {title} {Gravitational wave
  snapshots of generic extreme mass ratio inspirals},\ }\bibfield  {journal}
  {\bibinfo  {journal} {Physical Review D}\ }\textbf {\bibinfo {volume} {73}},\
  \href {https://doi.org/10.1103/physrevd.73.024027}
  {10.1103/physrevd.73.024027} (\bibinfo {year} {2006}),\ \Eprint
  {https://arxiv.org/abs/0711.4644v2} {arXiv:0711.4644v2 [gr-qc]} \BibitemShut
  {NoStop}%
\bibitem [{\citenamefont {Hughes}\ \emph {et~al.}(2021)\citenamefont {Hughes},
  \citenamefont {Warburton}, \citenamefont {Khanna}, \citenamefont {Chua},\
  and\ \citenamefont {Katz}}]{Hughes_2021}%
  \BibitemOpen
  \bibfield  {author} {\bibinfo {author} {\bibfnamefont {S.~A.}\ \bibnamefont
  {Hughes}}, \bibinfo {author} {\bibfnamefont {N.}~\bibnamefont {Warburton}},
  \bibinfo {author} {\bibfnamefont {G.}~\bibnamefont {Khanna}}, \bibinfo
  {author} {\bibfnamefont {A.~J.~K.}\ \bibnamefont {Chua}},\ and\ \bibinfo
  {author} {\bibfnamefont {M.~L.}\ \bibnamefont {Katz}},\ }\bibfield  {title}
  {\bibinfo {title} {Adiabatic waveforms for extreme mass-ratio inspirals via
  multivoice decomposition in time and frequency},\ }\bibfield  {journal}
  {\bibinfo  {journal} {Physical Review D}\ }\textbf {\bibinfo {volume}
  {103}},\ \href {https://doi.org/10.1103/physrevd.103.104014}
  {10.1103/physrevd.103.104014} (\bibinfo {year} {2021}),\ \Eprint
  {https://arxiv.org/abs/2102.02713v5} {arXiv:2102.02713v5 [gr-qc]}
  \BibitemShut {NoStop}%
\bibitem [{\citenamefont {Teukolsky}(1973)}]{Teukolsky:1973ha}%
  \BibitemOpen
  \bibfield  {author} {\bibinfo {author} {\bibfnamefont {S.~A.}\ \bibnamefont
  {Teukolsky}},\ }\bibfield  {title} {\bibinfo {title} {{Perturbations of a
  rotating black hole. 1. Fundamental equations for gravitational
  electromagnetic and neutrino field perturbations}},\ }\href
  {https://doi.org/10.1086/152444} {\bibfield  {journal} {\bibinfo  {journal}
  {Astrophys. J.}\ }\textbf {\bibinfo {volume} {185}},\ \bibinfo {pages} {635}
  (\bibinfo {year} {1973})}\BibitemShut {NoStop}%
\bibitem [{\citenamefont {Cutler}(1998)}]{PhysRevD.57.7089}%
  \BibitemOpen
  \bibfield  {author} {\bibinfo {author} {\bibfnamefont {C.}~\bibnamefont
  {Cutler}},\ }\bibfield  {title} {\bibinfo {title} {Angular resolution of the
  lisa gravitational wave detector},\ }\href
  {https://doi.org/10.1103/PhysRevD.57.7089} {\bibfield  {journal} {\bibinfo
  {journal} {Phys. Rev. D}\ }\textbf {\bibinfo {volume} {57}},\ \bibinfo
  {pages} {7089} (\bibinfo {year} {1998})},\ \Eprint
  {https://arxiv.org/abs/arXiv:gr-qc/9703068v1} {arXiv:arXiv:gr-qc/9703068v1
  [gr-qc]} \BibitemShut {NoStop}%
\bibitem [{\citenamefont {Cornish}\ and\ \citenamefont
  {Rubbo}(2003)}]{PhysRevD.67.029905}%
  \BibitemOpen
  \bibfield  {author} {\bibinfo {author} {\bibfnamefont {N.~J.}\ \bibnamefont
  {Cornish}}\ and\ \bibinfo {author} {\bibfnamefont {L.~J.}\ \bibnamefont
  {Rubbo}},\ }\bibfield  {title} {\bibinfo {title} {Publisher's note: Lisa
  response function [phys. rev. d 67, 022001 (2003)]},\ }\href
  {https://doi.org/10.1103/PhysRevD.67.029905} {\bibfield  {journal} {\bibinfo
  {journal} {Phys. Rev. D}\ }\textbf {\bibinfo {volume} {67}},\ \bibinfo
  {pages} {029905} (\bibinfo {year} {2003})},\ \Eprint
  {https://arxiv.org/abs/arXiv:gr-qc/0209011v4} {arXiv:arXiv:gr-qc/0209011v4
  [gr-qc]} \BibitemShut {NoStop}%
\bibitem [{\citenamefont {Baghi}\ \emph {et~al.}(2023)\citenamefont {Baghi},
  \citenamefont {Karnesis}, \citenamefont {Bayle}, \citenamefont {Besançon},\
  and\ \citenamefont {Inchauspé}}]{baghi_uncovering_2023}%
  \BibitemOpen
  \bibfield  {author} {\bibinfo {author} {\bibfnamefont {Q.}~\bibnamefont
  {Baghi}}, \bibinfo {author} {\bibfnamefont {N.}~\bibnamefont {Karnesis}},
  \bibinfo {author} {\bibfnamefont {J.-B.}\ \bibnamefont {Bayle}}, \bibinfo
  {author} {\bibfnamefont {M.}~\bibnamefont {Besançon}},\ and\ \bibinfo
  {author} {\bibfnamefont {H.}~\bibnamefont {Inchauspé}},\ }\bibfield  {title}
  {\bibinfo {title} {Uncovering gravitational-wave backgrounds from noises of
  unknown shape with {LISA}},\ }\href
  {https://doi.org/10.1088/1475-7516/2023/04/066} {\bibfield  {journal}
  {\bibinfo  {journal} {Journal of Cosmology and Astroparticle Physics}\
  }\textbf {\bibinfo {volume} {2023}}\bibfield  {number} {\bibinfo  {number} {
  (04)},\ \bibinfo {pages} {066}},\ }\Eprint
  {https://arxiv.org/abs/2302.12573v2} {arXiv:2302.12573v2 [gr-qc]}
  \BibitemShut {NoStop}%
\bibitem [{\citenamefont {Speri}\ \emph
  {et~al.}(2026{\natexlab{d}})\citenamefont {Speri}, \citenamefont {Hartwig},
  \citenamefont {Martens}, \citenamefont {Jennrich}, \citenamefont {Joffre},
  \citenamefont {Armano}, \citenamefont {Hewitson},\ and\ \citenamefont
  {L{\"u}tzgendorf}}]{Speri:2026itd}%
  \BibitemOpen
  \bibfield  {author} {\bibinfo {author} {\bibfnamefont {L.}~\bibnamefont
  {Speri}}, \bibinfo {author} {\bibfnamefont {O.}~\bibnamefont {Hartwig}},
  \bibinfo {author} {\bibfnamefont {W.}~\bibnamefont {Martens}}, \bibinfo
  {author} {\bibfnamefont {O.}~\bibnamefont {Jennrich}}, \bibinfo {author}
  {\bibfnamefont {E.}~\bibnamefont {Joffre}}, \bibinfo {author} {\bibfnamefont
  {M.}~\bibnamefont {Armano}}, \bibinfo {author} {\bibfnamefont
  {M.}~\bibnamefont {Hewitson}},\ and\ \bibinfo {author} {\bibfnamefont
  {N.}~\bibnamefont {L{\"u}tzgendorf}},\ }\href
  {https://doi.org/https://doi.org/10.48550/arXiv.2607.01318} {\bibinfo {title}
  {Impact of spacecraft orbit uncertainties and velocity mismodeling on the
  lisa gravitational-wave response}} (\bibinfo {year} {2026}{\natexlab{d}}),\
  \Eprint {https://arxiv.org/abs/2607.01318} {arXiv:2607.01318 [gr-qc]}
  \BibitemShut {NoStop}%
\bibitem [{\citenamefont {Plates}\ \emph {et~al.}(2027)\citenamefont {Plates},
  \citenamefont {Maenaut}, \citenamefont {G.~F.~Li}, \citenamefont {Chua},\
  and\ \citenamefont {Baghi}}]{Karel2027}%
  \BibitemOpen
  \bibfield  {author} {\bibinfo {author} {\bibfnamefont {K.}~\bibnamefont
  {Plates}}, \bibinfo {author} {\bibfnamefont {S.}~\bibnamefont {Maenaut}},
  \bibinfo {author} {\bibfnamefont {T.}~\bibnamefont {G.~F.~Li}}, \bibinfo
  {author} {\bibfnamefont {A.}~\bibnamefont {Chua}},\ and\ \bibinfo {author}
  {\bibfnamefont {Q.}~\bibnamefont {Baghi}},\ }\bibfield  {title} {\bibinfo
  {title} {Analysing with(out) lisa's noise asymmetries},\ }\href@noop {}
  {\bibfield  {journal} {\bibinfo  {journal} {in prep.}\ } (\bibinfo {year}
  {2027})}\BibitemShut {NoStop}%
\bibitem [{\citenamefont {Bandopadhyay}\ and\ \citenamefont
  {Moore}(2023)}]{Bandopadhyay2023}%
  \BibitemOpen
  \bibfield  {author} {\bibinfo {author} {\bibfnamefont {D.}~\bibnamefont
  {Bandopadhyay}}\ and\ \bibinfo {author} {\bibfnamefont {C.~J.}\ \bibnamefont
  {Moore}},\ }\bibfield  {title} {\bibinfo {title} {{LISA} stellar-mass black
  hole searches with semicoherent and particle-swarm methods},\ }\href
  {https://doi.org/10.1103/PhysRevD.108.084014} {\bibfield  {journal} {\bibinfo
   {journal} {Phys.\ Rev.\ D}\ }\textbf {\bibinfo {volume} {108}},\ \bibinfo
  {pages} {084014} (\bibinfo {year} {2023})},\ \Eprint
  {https://arxiv.org/abs/2305.18048} {arXiv:2305.18048 [gr-qc]} \BibitemShut
  {NoStop}%
\bibitem [{\citenamefont {Bandopadhyay}\ and\ \citenamefont
  {Moore}(2025)}]{Bandopadhyay2024}%
  \BibitemOpen
  \bibfield  {author} {\bibinfo {author} {\bibfnamefont {D.}~\bibnamefont
  {Bandopadhyay}}\ and\ \bibinfo {author} {\bibfnamefont {C.~J.}\ \bibnamefont
  {Moore}},\ }\bibfield  {title} {\bibinfo {title} {Searching for
  stellar-origin binary black holes in {LISA} {D}ata {C}hallenge 1b: {Y}orsh},\
  }\href {https://doi.org/10.1103/PhysRevD.111.044039} {\bibfield  {journal}
  {\bibinfo  {journal} {Phys.\ Rev.\ D}\ }\textbf {\bibinfo {volume} {111}},\
  \bibinfo {pages} {044039} (\bibinfo {year} {2025})},\ \Eprint
  {https://arxiv.org/abs/2412.10501} {arXiv:2412.10501 [gr-qc]} \BibitemShut
  {NoStop}%
\bibitem [{\citenamefont {Katz}\ \emph {et~al.}(2022)\citenamefont {Katz},
  \citenamefont {Bayle}, \citenamefont {Chua},\ and\ \citenamefont
  {Vallisneri}}]{Katz_2022}%
  \BibitemOpen
  \bibfield  {author} {\bibinfo {author} {\bibfnamefont {M.~L.}\ \bibnamefont
  {Katz}}, \bibinfo {author} {\bibfnamefont {J.-B.}\ \bibnamefont {Bayle}},
  \bibinfo {author} {\bibfnamefont {A.~J.}\ \bibnamefont {Chua}},\ and\
  \bibinfo {author} {\bibfnamefont {M.}~\bibnamefont {Vallisneri}},\ }\bibfield
   {title} {\bibinfo {title} {Assessing the data-analysis impact of lisa orbit
  approximations using a gpu-accelerated response model},\ }\bibfield
  {journal} {\bibinfo  {journal} {Physical Review D}\ }\textbf {\bibinfo
  {volume} {106}},\ \href {https://doi.org/10.1103/physrevd.106.103001}
  {10.1103/physrevd.106.103001} (\bibinfo {year} {2022})\BibitemShut {NoStop}%
\bibitem [{\citenamefont {Karnesis}\ \emph {et~al.}(2023)\citenamefont
  {Karnesis}, \citenamefont {Katz}, \citenamefont {Korsakova}, \citenamefont
  {Gair},\ and\ \citenamefont {Stergioulas}}]{Karnesis:2023ras}%
  \BibitemOpen
  \bibfield  {author} {\bibinfo {author} {\bibfnamefont {N.}~\bibnamefont
  {Karnesis}}, \bibinfo {author} {\bibfnamefont {M.~L.}\ \bibnamefont {Katz}},
  \bibinfo {author} {\bibfnamefont {N.}~\bibnamefont {Korsakova}}, \bibinfo
  {author} {\bibfnamefont {J.~R.}\ \bibnamefont {Gair}},\ and\ \bibinfo
  {author} {\bibfnamefont {N.}~\bibnamefont {Stergioulas}},\ }\bibfield
  {title} {\bibinfo {title} {Eryn : A multi-purpose sampler for bayesian
  inference},\ }\href@noop {} {\bibfield  {journal} {\bibinfo  {journal}
  {Monthly Notices of the Royal Astronomical Society}\ } (\bibinfo {year}
  {2023})},\ \Eprint {https://arxiv.org/abs/2303.02164} {arXiv:2303.02164
  [astro-ph.IM]} \BibitemShut {NoStop}%
\bibitem [{\citenamefont {Katz}\ \emph {et~al.}(2023)\citenamefont {Katz},
  \citenamefont {Karnesis},\ and\ \citenamefont
  {Korsakova}}]{michael_katz_2023_7705496}%
  \BibitemOpen
  \bibfield  {author} {\bibinfo {author} {\bibfnamefont {M.}~\bibnamefont
  {Katz}}, \bibinfo {author} {\bibfnamefont {N.}~\bibnamefont {Karnesis}},\
  and\ \bibinfo {author} {\bibfnamefont {N.}~\bibnamefont {Korsakova}},\ }\href
  {https://doi.org/10.5281/zenodo.7705496} {\bibinfo {title} {mikekatz04/eryn:
  first full release}} (\bibinfo {year} {2023})\BibitemShut {NoStop}%
\bibitem [{\citenamefont {{Foreman-Mackey}}\ \emph {et~al.}(2013)\citenamefont
  {{Foreman-Mackey}}, \citenamefont {{Hogg}}, \citenamefont {{Lang}},\ and\
  \citenamefont {{Goodman}}}]{2013PASP..125..306F}%
  \BibitemOpen
  \bibfield  {author} {\bibinfo {author} {\bibfnamefont {D.}~\bibnamefont
  {{Foreman-Mackey}}}, \bibinfo {author} {\bibfnamefont {D.~W.}\ \bibnamefont
  {{Hogg}}}, \bibinfo {author} {\bibfnamefont {D.}~\bibnamefont {{Lang}}},\
  and\ \bibinfo {author} {\bibfnamefont {J.}~\bibnamefont {{Goodman}}},\
  }\bibfield  {title} {\bibinfo {title} {{emcee: The MCMC Hammer}},\ }\href
  {https://doi.org/10.1086/670067} {\bibfield  {journal} {\bibinfo  {journal}
  {pasp}\ }\textbf {\bibinfo {volume} {125}},\ \bibinfo {pages} {306} (\bibinfo
  {year} {2013})},\ \Eprint {https://arxiv.org/abs/1202.3665} {arXiv:1202.3665
  [astro-ph.IM]} \BibitemShut {NoStop}%
\bibitem [{\citenamefont {Garc{\'{\i}}a-Quir{\'o}s}\ \emph
  {et~al.}(2025)\citenamefont {Garc{\'{\i}}a-Quir{\'o}s}, \citenamefont
  {Tiwari},\ and\ \citenamefont {Babak}}]{garcia_quiros_gpu_2025}%
  \BibitemOpen
  \bibfield  {author} {\bibinfo {author} {\bibfnamefont {C.}~\bibnamefont
  {Garc{\'{\i}}a-Quir{\'o}s}}, \bibinfo {author} {\bibfnamefont
  {S.}~\bibnamefont {Tiwari}},\ and\ \bibinfo {author} {\bibfnamefont
  {S.}~\bibnamefont {Babak}},\ }\bibfield  {title} {\bibinfo {title}
  {Gpu-accelerated lisa parameter estimation with full time-domain response},\
  }\href {https://doi.org/10.1103/79kn-53nt} {\bibfield  {journal} {\bibinfo
  {journal} {Phys. Rev. D}\ }\textbf {\bibinfo {volume} {112}},\ \bibinfo
  {pages} {064017} (\bibinfo {year} {2025})}\BibitemShut {NoStop}%
\bibitem [{\citenamefont {Deng}\ \emph {et~al.}(2025)\citenamefont {Deng},
  \citenamefont {Babak}, \citenamefont {Le~Jeune}, \citenamefont {Marsat},
  \citenamefont {Plagnol},\ and\ \citenamefont {Sartirana}}]{Deng2025}%
  \BibitemOpen
  \bibfield  {author} {\bibinfo {author} {\bibfnamefont {S.}~\bibnamefont
  {Deng}}, \bibinfo {author} {\bibfnamefont {S.}~\bibnamefont {Babak}},
  \bibinfo {author} {\bibfnamefont {M.}~\bibnamefont {Le~Jeune}}, \bibinfo
  {author} {\bibfnamefont {S.}~\bibnamefont {Marsat}}, \bibinfo {author}
  {\bibfnamefont {E.}~\bibnamefont {Plagnol}},\ and\ \bibinfo {author}
  {\bibfnamefont {A.}~\bibnamefont {Sartirana}},\ }\bibfield  {title} {\bibinfo
  {title} {Modular global-fit pipeline for {LISA} data analysis},\ }\href
  {https://doi.org/10.1103/PhysRevD.111.103014} {\bibfield  {journal} {\bibinfo
   {journal} {Physical Review D}\ }\textbf {\bibinfo {volume} {111}},\ \bibinfo
  {pages} {103014} (\bibinfo {year} {2025})}\BibitemShut {NoStop}%
\end{thebibliography}%

\end{document}